\ifdefined\pdfminorversion\pdfminorversion=7\relax\fi
\documentclass[10pt,a4paper,onecolumn]{article}
\usepackage[T1]{fontenc}
\usepackage{lmodern}
\usepackage[hmargin=18mm,vmargin=22mm]{geometry}
\usepackage{amsmath,amssymb,bm,graphicx,booktabs}
\usepackage{microtype}
\usepackage[font=small,labelfont=bf]{caption}
\usepackage{cite}
\usepackage{xcolor}
\usepackage[unicode,colorlinks=true,linkcolor=blue!45!black,citecolor=blue!45!black,urlcolor=blue!55!black]{hyperref}
\hypersetup{pdftitle={Generating and Protecting Higher-Order Quantum Multicriticality in Finite-Component Light-Matter Systems},pdfauthor={Yuan Jiang, Maoxin Liu},bookmarksnumbered=true,bookmarksdepth=2}
\allowdisplaybreaks[2]
\newcommand{\wc}{\omega_c}
\newcommand{\bo}{\mathrm{BO}}
\newcommand{\sm}{Supplemental Material}

\title{\Large\bfseries Generating and Protecting Higher-Order Quantum Multicriticality\\[2pt]in Finite-Component Light-Matter Systems}
\author{Yuan Jiang and Maoxin Liu\thanks{\href{mailto:mxliu@bnu.edu.cn}{mxliu@bnu.edu.cn}}\\[3pt]
\small\itshape School of Systems Science, Beijing Normal University, Beijing 100875, China}
\date{\small December 30, 2026}

\begin{document}
\maketitle
\pdfbookmark[0]{Main text}{paper}
\pdfbookmark[1]{Abstract}{abstract}
\begin{abstract}
We derive an exact operator factorization of the Hamiltonian in an interacting Rabi model, yielding globally stable $\phi^{2N+2}$ multicritical points for $N$ qubits. Employing the same factorization, we propose a collective relaxation mechanism to protect dissipative multicriticality against cavity loss. For $N=3$, the $\phi^8$ point organizes a rich phase diagram with tricritical, critical end-point, and two-step transitions. At this point, the critical photon-number scaling with the frequency ratio $\eta$ shifts from $\eta^{3/5}$ in the closed system to $\eta^{3/4}$ in the protected open system.
\end{abstract}

\section{Introduction}
Multicritical points arise where different phase boundaries meet~\cite{griffiths1970,kovacs2022}. They are characterized in Landau theory by the vanishing of successive low-order terms in the effective potential, giving rise to $\phi^6$, $\phi^8$, and higher-order criticality~\cite{chang1974,krinsky1975,zhu2020,xu2021}. In statistical physics, multicritical points govern the topology of the surrounding phase diagram~\cite{prasad2019} and define universality classes with scaling distinct from that of ordinary critical points~\cite{riedel1972,zhu2020}. In quantum many-body and interacting light-matter systems, multicritical points amplify quantum fluctuations and critical entanglement~\cite{xu2021} and can offer opportunities for quantum-enhanced metrology~\cite{mondal2025}. Experimental signatures of tricriticality have been reported in magnetic materials~\cite{kim2002,tokunaga2015,friedemann2018} and programmable quantum simulators~\cite{wu2024,sun2026spectra}. Yet accessing and characterizing multicritical points beyond $\phi^6$ remains challenging.

Finite-component light-matter models, exemplified by the quantum Rabi model~\cite{braak2011}, offer a tractable platform for studying quantum criticality. Rapid progress in the ultrastrong- and deep-strong-coupling regimes has brought them within experimental reach~\cite{niemczyk2010,forndiaz2010,yoshihara2017,langford2017,zheng2023cats}. The Rabi model family has been theoretically shown to exhibit superradiant phase transitions in the limit of a large qubit-to-cavity frequency ratio $\eta$~\cite{bakemeier2012,hwang2015,hwang2016,felicetti2020,zhang2021,liu2017,chen2020squeezed}. These transitions have been realized in trapped-ion and nuclear magnetic resonance quantum simulations~\cite{wu2024,lv2018,cai2021,chen2021nmr}, laying the foundation for exploring multicriticality. Tricritical ($\phi^6$) points have been predicted by introducing extra atomic levels~\cite{lu2024}, staggered biases~\cite{xu2019,wang2025}, or nonlinear couplings~\cite{ying2021}. Octic ($\phi^8$) and higher-order multicritical points have further been proposed in multilevel atomic ensembles~\cite{xu2021} and multigroup qubit systems with independent biases~\cite{zhu2020}. These advances establish versatile routes to arbitrary-order multicriticality through engineered level structures or independently addressed qubit groups. A first key challenge is therefore whether uniform interactions among identical qubits can instead generate such a hierarchy with a fixed number of independently tunable parameters.

A second challenge is clarifying the role of dissipation, which can shift phase boundaries~\cite{kirton2017,fallaspadilla2023}, alter critical exponents~\cite{nagy2011,hwang2018}, and reshape multicritical structures~\cite{wu2024,soriente2018}. In particular, dissipation drives transitions between different energy branches and mixes their steady-state populations~\cite{li2024spin}. It is therefore unclear whether multicriticality can survive such dissipation-induced mixing.

In this work, we address both challenges in a uniform interacting $N$-qubit Rabi model. In the adiabatic (large-$\eta$) regime, the system's criticality is governed by a Born--Oppenheimer (BO) potential. We show that at a specific parameter point, this BO potential admits an exact positive-semidefinite operator factorization, generating a globally stable $\phi^{2N+2}$ multicritical structure in its lowest eigenvalue. Focusing on the minimal three-qubit ($N=3$) system that hosts $\phi^8$ multicriticality, we map out its surrounding phase diagram and analyze its finite-$\eta$ critical scaling. Under cavity photon loss, the steady-state distribution within the lowest adiabatic branch is described by an effective one-dimensional Fokker--Planck equation; this dissipative dynamics shifts the multicritical exponents relative to their closed-system values, changing the photon-number scaling at the $\phi^8$ point from $\eta^{3/5}$ to $\eta^{3/4}$. We further propose a dissipative protection mechanism based on collective qubit relaxation. It suppresses branch mixing, confines the steady state to the lowest branch, and preserves this multicritical scaling.

\section{Model and exact operator factorization}
We consider $N$ identical qubits of transition frequency $\Omega$ coupled uniformly to a single cavity mode of frequency $\omega_c$ ($\hbar=1$) with pairwise longitudinal interactions:
\begin{equation}
\hat H_N = \omega_c\hat a^\dagger\hat a + \frac{\Omega}{2}\sum_{i=1}^N\hat\sigma_i^z + \Gamma(\hat a+\hat a^\dagger)\sum_{i=1}^N\hat\sigma_i^x + \Lambda_2\sum_{i<j}\hat\sigma_i^z\hat\sigma_j^z,
\label{eq:1}
\end{equation}
where $\hat a$ annihilates a cavity photon, $\hat\sigma_i^{x,z}$ are Pauli operators, $\Gamma$ is the Rabi coupling, and $\Lambda_2$ is the uniform two-body coupling. With dimensionless couplings $\gamma=\Gamma/\sqrt{\omega_c\Omega}$ and $\lambda_2=\Lambda_2/\Omega$, frequency ratio $\eta=\Omega/\omega_c$, and canonical quadratures $\hat x=\gamma(\hat a+\hat a^\dagger)/\sqrt{\eta}$ and $\hat p=i\sqrt{\eta}(\hat a^\dagger-\hat a)/(2\gamma)$ ($[\hat x,\hat p]=i$), Eq.~\eqref{eq:1} becomes, up to an additive constant, $\hat H_N/\Omega=\gamma^2\hat p^2/\eta^2+\hat{\mathcal V}_N(\hat x)$, where
\begin{equation}
\hat{\mathcal V}_N(\hat x)=\frac{\hat x^2}{4\gamma^2}\hat{\mathbb I}+\frac{1}{2}\sum_{i=1}^N\hat\sigma_i^z+\hat x\sum_{i=1}^N\hat\sigma_i^x+\lambda_2\sum_{i<j}\hat\sigma_i^z\hat\sigma_j^z.
\label{eq:2}
\end{equation}
For $\eta\to\infty$, the coefficient of the cavity kinetic term decreases as $\eta^{-2}$ and $\hat x$ reduces to a $c$-number $x$, so the BO potential $V_N(x)$ governs the ground state. We measure the lowest eigenvalue of $\hat{\mathcal V}_N(x)$ relative to its value at $x=0$, so that $V_N(0)=0$.

Introducing the total spin $\hat{\mathbf S}=\frac{1}{2}\sum_{i=1}^N\hat{\boldsymbol\sigma}_i$ and collective ladder operators $\hat S_\pm=\sum_{i=1}^N\hat\sigma_i^\pm$, the identity $\hat S_+\hat S_-=\hat{\mathbf S}^2-\frac{N}{4}+\frac{1}{2}\sum_{i=1}^N\hat\sigma_i^z-\frac{1}{2}\sum_{i<j}\hat\sigma_i^z\hat\sigma_j^z$ yields, at the $N$-independent point $(\gamma,\lambda_2)=(1/2,-1/2)$ and shifted by the zero-field ground-state energy $E_0=-N(N+1)/4$, an exact factorization on the full $2^N$-dimensional spin Hilbert space:
\begin{equation}
\begin{aligned}
\hat B_N(x)&\equiv\hat{\mathcal V}_N(x)-E_0\hat{\mathbb I}\\
&=(\hat S_-+x\hat{\mathbb I})^\dagger(\hat S_-+x\hat{\mathbb I})+\left[\frac{N}{2}\left(\frac{N}{2}+1\right)-\hat{\mathbf S}^2\right].
\end{aligned}
\label{eq:3}
\end{equation}
Both terms are positive semidefinite, and the second imposes a strictly positive gap in every sector with $S<N/2$. The global ground state therefore lies in the symmetric $S=N/2$ Dicke subspace, where $\hat B_N(x)=(\hat S_-+x\hat{\mathbb I})^\dagger(\hat S_-+x\hat{\mathbb I})\geq0$. In the Dicke basis $\{|k\rangle\}_{k=0}^N$, where $k$ counts spin excitations, $\hat S_-$ is nilpotent of order $N+1$ ($\hat S_-^{N+1}=0$), so $\hat S_-+x\hat{\mathbb I}$ is triangular with diagonal entries $x$. Hence $\det\hat B_N(x)=|\det(\hat S_-+x\hat{\mathbb I})|^2=x^{2N+2}$, ensuring that $V_N(x)$ vanishes only at $x=0$. Since the remaining $N$ zero-field eigenvalues $E_k(0)=k(N-k+1)>0$ for $k=1,\ldots,N$ have product $(N!)^2$, the determinant fixes the leading small-$x$ expansion of the potential $R_N(x)$ at $(\gamma,\lambda_2)=(1/2,-1/2)$,
\begin{equation}
R_N(x)\equiv V_N(x)=\frac{x^{2N+2}}{(N!)^2}+O(x^{2N+4}).
\label{eq:4}
\end{equation}
Whereas realizing a $\phi^{2N+2}$ point generically requires fine-tuning $N$ independent parameters, this model generates the globally stable $\phi^{2N+2}$ hierarchy at the fixed codimension-2 point $(\gamma,\lambda_2)=(1/2,-1/2)$ simply as $N$ increases ($N=1,2,3,\cdots\mapsto\phi^4,\phi^6,\phi^8,\ldots$).

Below we focus on the minimal octic realization at $N=3$, where $V(x)=R_3(x)=x^8/36+O(x^{10})$. For general couplings, total-spin conservation $[\hat{\mathcal V}_3(x),\hat{\mathbf S}^2]=0$, permutation symmetry, and the Perron-Frobenius theorem restrict $V(x)$ to the $S=3/2$ subspace~\cite{dicke1954} (see the \sm~\cite{SM} for details), while parity $\hat\Pi=(-1)^{\hat a^\dagger\hat a}\prod_{i=1}^3\hat\sigma_i^z$ enforces the even Landau expansion $V(x)=\alpha_2x^2+\alpha_4x^4+\alpha_6x^6+\alpha_8x^8+\cdots$ for a nondegenerate zero-field ground state.

\begin{figure}[htbp]
\centering
\includegraphics[width=0.66\linewidth]{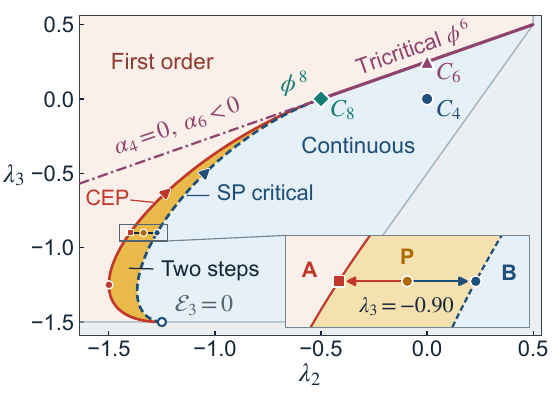}
\caption{Equilibrium phase diagram of the three-qubit model $\hat H$ in the $(\lambda_2,\lambda_3)$ plane, showing direct first-order jump (peach), continuous onset (blue), and two-step transition (yellow) regimes. The blue circle, purple triangle, and green diamond mark $C_4=(0,0)$, $C_6=(0,1/4)$, and $C_8=(-1/2,0)$, respectively. The $\phi^6$ tricritical line terminates at the $\phi^8$ point on the purely two-body line $\lambda_3=0$; the dash-dotted curve marks its continuation ($\alpha_4=0,\alpha_6<0$) into the first-order region, the open circle marks the vanishing three-excitation zero-field gap $\mathcal E_3=3+2\lambda_3=0$, and the horizontal arrow at $\lambda_3=-0.90$ indicates points $A$, $P$, and $B$ analyzed in Appendix~\ref{app:wells}.}
\label{fig:phase}
\end{figure}

\section{Equilibrium phase diagram}
To unfold the full local phase structure around the $\phi^8$ point at $(\gamma,\lambda_2)=(1/2,-1/2)$, we add an auxiliary uniform three-body coupling to $\hat H_3$, defining $\hat H=\hat H_3+\Lambda_3\hat\sigma_1^z\hat\sigma_2^z\hat\sigma_3^z$ ($\lambda_3=\Lambda_3/\Omega$), so that the $\phi^8$ point lies on the purely two-body line $\lambda_3=0$. Figure~\ref{fig:phase} displays three transition regimes as $\gamma$ increases at fixed $(\lambda_2,\lambda_3)$: continuous transitions (blue), direct first-order transitions (peach), and two-step transitions (yellow). The continuous and first-order regimes are separated by the $\phi^6$ tricritical line $\lambda_3=1/4+\lambda_2/2$, which terminates at the $\phi^8$ point. For $\lambda_2<-1/2$, two critical boundaries open to enclose a crescent-shaped two-step regime.

The equilibrium photon density $n_\eta\equiv\langle\hat a^\dagger\hat a\rangle/\eta$ approaches $x_{\min}^2/(4\gamma^2)$ as $\eta\to\infty$. In this limit, $n_\eta$ at point $P$ inside the crescent rises continuously from the normal phase (NP) into a weak superradiant phase ($\mathrm{SP}_1$) and then jumps discontinuously to a strong superradiant phase ($\mathrm{SP}_2$) without further symmetry breaking. Approaching the left boundary at $A$, the two transitions merge at a finite photon-density jump, forming a critical end point (CEP); approaching the right boundary at $B$, the jump vanishes with a diverging susceptibility $\partial n_\eta/\partial\gamma$, yielding an intra-superradiant critical point. As detailed in Appendix~\ref{app:wells} (Fig.~\ref{fig:wells}), these transitions reflect the coalescence of up to four coexisting minima of the eighth-order Landau potential into the single $\phi^8$ minimum. Moreover, the Jacobian at the $\phi^8$ point satisfies $\det[\partial(\alpha_2,\alpha_4,\alpha_6)/\partial(\gamma,\lambda_2,\lambda_3)]=-8/81\neq0$~\cite{SM}, confirming that $(\alpha_2,\alpha_4,\alpha_6)$ are independently tunable by $(\gamma,\lambda_2,\lambda_3)$ and establishing $\hat H$ (with $\alpha_8=1/36>0$) as a microscopic quantum realization of the full local eighth-order Landau phase diagram.

\section{Critical scaling and quantum tunneling at finite \texorpdfstring{$\eta$}{eta}}
At finite $\eta$, the cavity kinetic term drives distinct quantum critical behaviors across Fig.~\ref{fig:phase}. Near the $\phi^8$ point, where $V(x)\simeq\alpha_2x^2+\alpha_4x^4+\alpha_6x^6+\alpha_8x^8$, balancing kinetic energy $\sim\omega_c/(\eta \ell^2)$ against octic potential energy $\sim\omega_c\eta \ell^8$ yields a characteristic ground-state width $\ell\sim\eta^{-1/5}$. Rescaling $\tilde x=\eta^{1/5}x$ produces the effective Hamiltonian
\begin{equation}
\frac{\hat H_{\bo}}{\omega_c}\simeq\eta^{-3/5}\bigl[-\gamma^2\partial_{\tilde x}^2+\alpha_8\tilde x^8+\tilde{\alpha}_6\tilde x^6+\tilde{\alpha}_4\tilde x^4+\tilde{\alpha}_2\tilde x^2\bigr],
\label{eq:5}
\end{equation}
with scaling fields $\tilde{\alpha}_2=\alpha_2\eta^{6/5}$, $\tilde{\alpha}_4=\alpha_4\eta^{4/5}$, and $\tilde{\alpha}_6=\alpha_6\eta^{2/5}$.

\begin{figure}[htbp]
\centering
\includegraphics[width=0.61\linewidth]{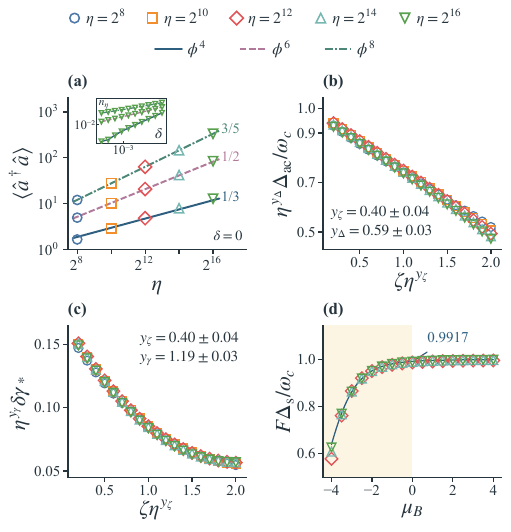}
\caption{Closed-system finite-$\eta$ scaling across Fig.~\ref{fig:phase}. (a) Critical photon number $\langle\hat a^\dagger\hat a\rangle$ versus $\eta$ at $\delta=0$ for the representative points $C_4$ ($\phi^4$), $C_6$ ($\phi^6$), and $C_8$ ($\phi^8$); lines show theoretical slopes $s_m$. Inset: photon density $n_\eta=\langle\hat n\rangle/\eta$ versus $\delta$ at $\eta=2^{16}$ in the superradiant phase with power laws $\delta^{1/(m-1)}$. (b), (c) Scaling collapse of the avoided-crossing gap $\Delta_{\mathrm{ac}}$ and coupling shift $\delta\gamma_*$ along the CEP boundary ($\eta=2^8$--$2^{16}$), with the exponents $(y_\zeta,y_\Delta,y_\gamma)$ and their estimated ranges. (d) Fluctuation-gap product $F\Delta_s/\wc$ versus scaled tuning parameter $\mu_B$ across point $B$ ($\lambda_3=-0.90$) for $\eta=2^{12},2^{14},2^{16}$. The solid line shows the universal quartic-oscillator curve, which takes the value $0.9917$ at $\mu_B=0$. Shading marks the double-well coexistence regime ($\mu_B<0$).}
\label{fig:scaling}
\end{figure}

More generally, the blue region, the tricritical line, and the $\phi^8$ point correspond to $\phi^{2m}$ criticality with $m=2,3,4$, respectively. At criticality, balancing the kinetic and $2m$th-order potential terms gives field fluctuations $x\sim\eta^{-1/(m+1)}$. The quadratic coefficient $\alpha_2$ vanishes at $\gamma_c=\sqrt{(1-4\lambda_2+2\lambda_3)/12}$. Since the coordinate term dominates the photon-number operator $\hat n=\eta\hat x^2/(4\gamma^2)+\gamma^2\hat p^2/\eta-1/2$ at large $\eta$, the critical photon number scales as
\begin{equation}
\langle\hat n\rangle\simeq\frac{\eta\langle \hat x^2\rangle}{4\gamma_c^2}\propto\eta^{s_m},\qquad s_m=\frac{m-1}{m+1},
\label{eq:6}
\end{equation}
yielding $\eta^{1/3}$, $\eta^{1/2}$~\cite{lu2024}, and $\eta^{3/5}$ at $\phi^4$, $\phi^6$, and $\phi^8$, respectively, with excitation gaps $\Delta/\wc\propto\eta^{-s_m}$, recovering the standard Rabi result at $m=2$~\cite{hwang2015,liu2017}. Away from criticality at fixed $(\lambda_2,\lambda_3)$, a nonzero quadratic coefficient $\alpha_2\simeq-\delta/(2\gamma_c^2)$ with $\delta=(\gamma-\gamma_c)/\gamma_c$ competes with the kinetic and $2m$th-order terms at $\delta\eta^{2s_m}\sim1$, giving $\langle\hat n\rangle\simeq\eta^{s_m}\mathcal N_m(\mu)$ with $\mu=\delta\eta^{2s_m}$. For $\mu\gg1$, minimizing the potential yields the superradiant photon-density scaling $n_\eta=\langle\hat n\rangle/\eta\propto\delta^{1/(m-1)}$~\cite{SM}. Exact diagonalization (ED) at representative points $C_4$ ($\phi^4$), $C_6$ ($\phi^6$), and $C_8$ ($\phi^8$) confirms both laws [Fig.~\ref{fig:scaling}(a)].

Along the CEP boundary near $\phi^8$, three-well coexistence imposes $\tilde{\alpha}_4=(\zeta\eta^{2/5})^2/9$ and $\tilde{\alpha}_6=-\zeta\eta^{2/5}/9$ to leading order, where $\zeta=-\lambda_2-1/2$ measures the distance from $\phi^8$. Varying $\tilde{\alpha}_2$ at finite $\eta$ drives an avoided crossing due to interwell tunneling; Eq.~\eqref{eq:5} predicts that both the minimum same-parity gap $\Delta_{\mathrm{ac}}$ and the finite-$\eta$ avoided-crossing coupling shift $\delta\gamma_*$ obey octic scaling~\cite{SM},
\begin{equation}
\frac{\Delta_{\mathrm{ac}}}{\wc}\simeq\eta^{-3/5}f_\Delta(\zeta\eta^{2/5}),\qquad
\delta\gamma_*\simeq\eta^{-6/5}f_\gamma(\zeta\eta^{2/5}).
\label{eq:7}
\end{equation}
The ED data collapse for $y_\zeta=0.40\pm0.04$, $y_\Delta=0.59\pm0.03$, and $y_\gamma=1.19\pm0.03$ [Figs.~\ref{fig:scaling}(b) and~\ref{fig:scaling}(c)] (see the \sm~\cite{SM} for the fitting procedure). The predicted octic exponents $2/5$, $3/5$, and $6/5$ lie within these ranges.

At the intra-superradiant critical point $B$, local quartic minima sit at $x=\pm x^*\ne0$. Although local field fluctuations retain quartic scaling $\delta x\sim\eta^{-1/3}$, photon-number fluctuations depend linearly on $\delta x$, giving $\operatorname{Var}(\hat n)\sim\eta^{4/3}$ instead of $\eta^{2/3}$ at an ordinary $\phi^4$ point. Consequently, the Fano factor $F=\operatorname{Var}(\hat n)/\langle\hat n\rangle$ and the same-parity gap $\Delta_s$ satisfy the universal relation at $B$~\cite{SM},
\begin{equation}
\frac{F\Delta_s}{\wc}\longrightarrow 0.9917\qquad(\eta\to\infty).
\label{eq:8}
\end{equation}
Away from $B$, the data collapse onto the universal quartic-oscillator curve as a function of the scaled tuning parameter $\mu_B$ [Fig.~\ref{fig:scaling}(d)].

\section{Dissipative effective potential and critical scaling}
With cavity photon loss at rate $\kappa_c$, the three-qubit system obeys the Lindblad master equation~\cite{hwang2018}
\begin{equation}
\dot{\hat\rho}=-i[\hat H,\hat\rho]+\kappa_c\hat{\mathcal D}[\hat a]\hat\rho,
\label{eq:9}
\end{equation}
where $\hat{\mathcal D}[\hat a]\hat\rho=\hat a\hat\rho\hat a^\dagger-\{\hat a^\dagger\hat a,\hat\rho\}/2$. We first isolate the lowest adiabatic branch, whose reduced density matrix obeys $\dot{\hat\rho}_0=-i[\hat H_{\bo},\hat\rho_0]+\kappa_c\hat{\mathcal D}[\hat a]\hat\rho_0$. Eliminating the fast momentum quadrature at large $\eta$ and fixed nonzero $\kappa_c$ yields a one-dimensional Fokker-Planck equation for $P(x,t)=\langle x|\hat\rho_0(t)|x\rangle$~\cite{SM}:
\begin{equation}
\frac{\partial P}{\partial t}=\frac{\wc\gamma^2}{b}\frac{\partial}{\partial x}\left[\frac{\partial\Phi_0(x)}{\partial x}P+\frac{1+b^2}{4\eta}\frac{\partial P}{\partial x}\right],
\label{eq:10}
\end{equation}
with dimensionless damping $b=\kappa_c/(2\wc)$ and dissipative effective potential
\begin{equation}
\Phi_0(x)=V(x)+\frac{b^2}{4\gamma^2}x^2.
\label{eq:11}
\end{equation}
The two terms in Eq.~\eqref{eq:10} represent drift down $\Phi_0(x)$ and vacuum-noise diffusion.

As $\eta\to\infty$, diffusion vanishes and drift drives the field to the stable minima of $\Phi_0(x)$. Because Eq.~\eqref{eq:11} shifts only the quadratic coefficient, rescaling the critical coupling from $\gamma_c$ to $\gamma_b=\sqrt{1+b^2}\gamma_c$ compensates cavity loss exactly, preserving the $\phi^8$ point and its entire surrounding phase diagram on the lowest branch.

\begin{figure}[htbp]
\centering
\includegraphics[width=0.72\linewidth]{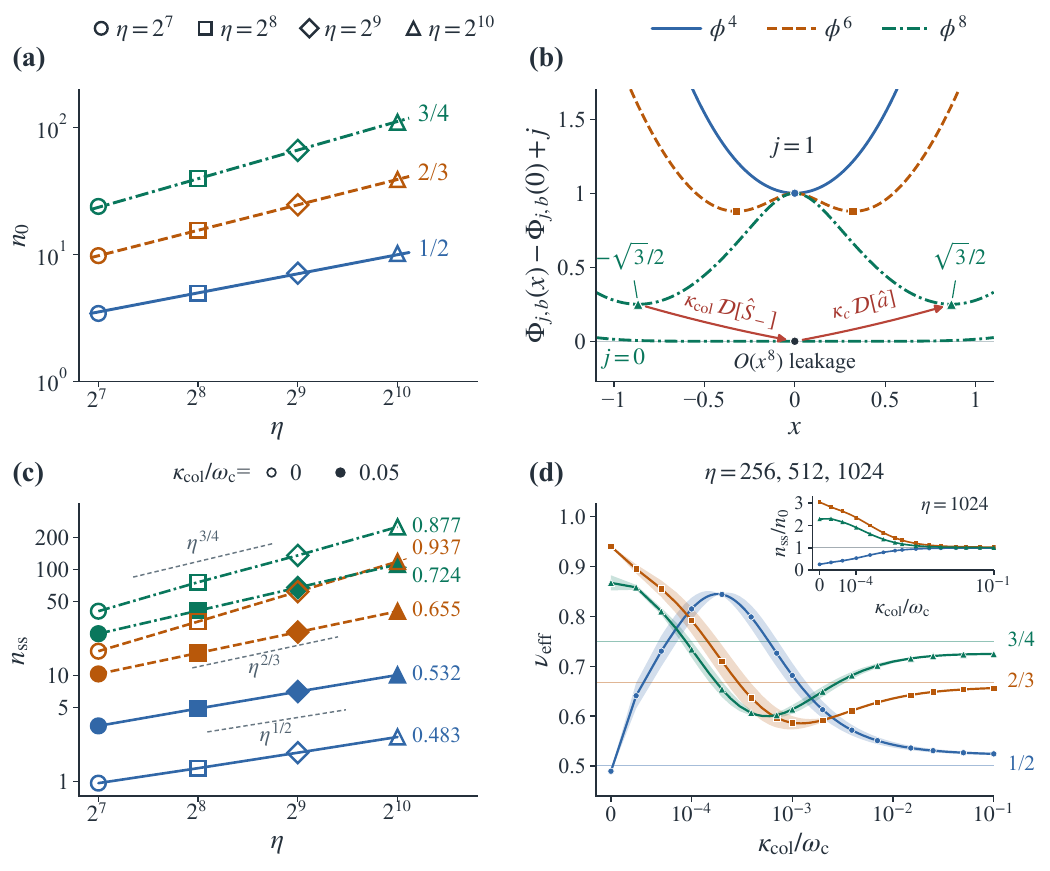}
\caption{Steady-state photon number and collective qubit relaxation at $C_4$ ($\phi^4$), $C_6$ ($\phi^6$), and $C_8$ ($\phi^8$), with $\gamma=\gamma_b$ and $b=1/2$. In (a)--(c), line styles distinguish $C_4$, $C_6$, and $C_8$; symbol shapes in (a) and (c) indicate $\eta$. (a) Single-branch steady-state photon number $n_0$ versus $\eta$ (symbols) compared with Eq.~\eqref{eq:13} (lines). (b) Shifted dissipative effective potentials $\Phi_{j,b}(x)-\Phi_{j,b}(0)+j$ for $j=0$ at $C_8$ and $j=1$ at $C_4$, $C_6$, and $C_8$. (c) Full symmetric-sector steady-state photon number $n_{\mathrm{ss}}$ versus $\eta$ for $\kappa_{\mathrm{col}}/\wc=0$ (open) and $0.05$ (filled), with dashed guides showing Eq.~\eqref{eq:13} and right-hand labels giving fitted slopes over $\eta=128$--$1024$. (d) Effective exponent $\nu_{\mathrm{eff}}$ versus $\kappa_{\mathrm{col}}/\wc$ from fits of $n_{\rm ss}\propto\eta^{\nu_{\rm eff}}$ over $\eta=256,512,1024$. Shading indicates $\pm1$ standard error, and horizontal lines mark the single-branch exponents. Inset: $n_{\mathrm{ss}}/n_0$ at $\eta=1024$.}
\label{fig:dissipation}
\end{figure}

At finite $\eta$, setting $\partial P/\partial t=0$ with zero probability current gives the stationary distribution
\begin{equation}
P_{\mathrm{ss}}(x)\propto\exp\left[-\frac{4\eta}{1+b^2}\Phi_0(x)\right].
\label{eq:12}
\end{equation}
At a $\phi^{2m}$ critical point, where $\Phi_0(x)\simeq\alpha_{2m}x^{2m}$, drift-diffusion balance sets $\eta x^{2m}\sim1$, or $x\sim\eta^{-1/(2m)}$. Including both field quadratures, the steady-state photon number at $\gamma=\gamma_b$ scales as~\cite{SM}
\begin{equation}
n_0\simeq\frac{\eta}{4\gamma_c^2}\int x^2P_{\mathrm{ss}}(x)\,dx\propto\eta^{1-1/m}.
\label{eq:13}
\end{equation}
Cavity loss thus shifts the $\phi^4$, $\phi^6$, and $\phi^8$ photon-number exponents from $1/3$, $1/2$, and $3/5$ in the closed system to $1/2$, $2/3$, and $3/4$, respectively, as confirmed by single-branch master-equation solutions [Fig.~\ref{fig:dissipation}(a)].

\section{Dissipative confinement and protection of critical scaling}
In the full open system, cavity photon loss drives upward and downward interbranch transitions at rates $O(\kappa_c/\eta)$, leaving $O(1)$ steady-state populations in excited adiabatic branches~\cite{li2024spin}. Whether this mixing destroys the scaling of Eq.~\eqref{eq:13} depends on the critical order. We denote the $j$th-branch dissipative effective potential by $\Phi_{j,b}(x)$, with $\Phi_{0,b}\equiv\Phi_0$. At $C_4$ ($\phi^4$) the first excited branch ($j=1$) retains a single minimum at $x=0$ [Fig.~\ref{fig:dissipation}(b)], so its finite population leaves the fitted slope of $0.483$ close to $1/2$ [Fig.~\ref{fig:dissipation}(c)]. At $C_6$ ($\phi^6$) and $C_8$ ($\phi^8$), however, $\Phi_{1,b}(x)$ develops displaced minima at finite $x$ ($x=\pm\sqrt{3}/2$ for $C_8$) [Fig.~\ref{fig:dissipation}(b)] supporting $O(\eta)$ photon numbers. Without spin relaxation ($\kappa_{\mathrm{col}}=0$), excited-branch contributions overwhelm the steady-state photon number $n_{\mathrm{ss}}$, inflating the fitted slopes to $0.937$ at $C_6$ and $0.877$ at $C_8$---well above $2/3$ and $3/4$ [Fig.~\ref{fig:dissipation}(c)].

Protecting higher-order scaling requires suppressing transitions out of the lowest adiabatic state $|\chi_0(x)\rangle$ while returning excited-branch populations at an $O(1)$ rate. Because jump-induced transition rates scale as $|\langle\chi_j(x)|\hat L|\chi_i(x)\rangle|^2$, leakage is suppressed when $|\chi_0(x)\rangle$ is an approximate eigenstate of $\hat L$. The factorization in Eq.~\eqref{eq:3} supplies this operator for any $N$. Shifting $\gamma_c=1/2$ to $\gamma_b=\sqrt{1+b^2}/2$ adds only a scalar multiple of the identity to $\hat{\mathcal V}_N(x)$, leaving $|\chi_j(x)\rangle$ unchanged and setting $\Phi_0(x)=R_N(x)$ at the $\phi^{2N+2}$ point. Equation~\eqref{eq:3} then gives
\begin{equation}
\begin{aligned}
\|(\hat S_-+x\hat{\mathbb I})|\chi_0(x)\rangle\|^2&=R_N(x)=\Phi_0(x)\\
&=\frac{x^{2N+2}}{(N!)^2}+O(x^{2N+4}),
\end{aligned}
\label{eq:14}
\end{equation}
so $\hat S_-|\chi_0(x)\rangle=-x|\chi_0(x)\rangle+O(x^{N+1})$. We therefore add collective qubit relaxation to the master equation:
\begin{equation}
\dot{\hat\rho}=-i[\hat H,\hat\rho]+\kappa_c\hat{\mathcal D}[\hat a]\hat\rho+\kappa_{\mathrm{col}}\hat{\mathcal D}[\hat S_-]\hat\rho,
\label{eq:15}
\end{equation}
with rate $\kappa_{\mathrm{col}}$.

Since $\langle\chi_j(x)|\chi_0(x)\rangle=0$ for $j>0$, Eq.~\eqref{eq:14} gives the exact bound on the total ground-branch leakage rate from collective relaxation
\begin{align}
\Gamma_{\mathrm{out}}^{\mathrm{col}}(x)&=\kappa_{\mathrm{col}}\sum_{j>0}|\langle\chi_j(x)|\hat S_-|\chi_0(x)\rangle|^2\notag\\
&\le\kappa_{\mathrm{col}}\|(\hat S_-+x\hat{\mathbb I})|\chi_0(x)\rangle\|^2=\kappa_{\mathrm{col}}\Phi_0(x).
\label{eq:16}
\end{align}
Although critical fluctuations $x\sim\eta^{-1/(2N+2)}$ decay more slowly at larger $N$, Eq.~\eqref{eq:12} always enforces $\Phi_0(x)\sim O(\eta^{-1})$, keeping $\Gamma_{\mathrm{out}}^{\mathrm{col}}=O(\kappa_{\mathrm{col}}/\eta)$ for arbitrary $N$, on par with cavity-induced leakage $O(\kappa_c/\eta)$. In contrast, for $N=3$, direct evaluation of the relaxation matrix elements confirms that downward return rates from the relevant excited branches---including the displaced minima at $x=\pm\sqrt{3}/2$---remain $O(1)$ as $\eta\to\infty$~\cite{SM}. This rate asymmetry suppresses steady-state excited-branch populations to $O(\eta^{-1})$, capping their photon-number contribution at $O(1)$ and leaving $n_0\propto\eta^{3/4}$ intact.

Full symmetric-sector calculations for $N=3$ confirm this protection [Figs.~\ref{fig:dissipation}(c) and \ref{fig:dissipation}(d)]. At $\kappa_{\rm col}/\omega_c=0.05$, the fitted slopes recover the ground-branch predictions: $0.532$ at $C_4$, $0.655$ at $C_6$, and $0.724$ at $C_8$ [Fig.~\ref{fig:dissipation}(c)]. At $C_6$ on the tricritical line, $\alpha_4=0$ independently cancels $O(x^4)$ leakage, leaving $O(x^6)\sim O(\eta^{-1})$ suppression~\cite{SM}. Across $\kappa_{\rm col}/\omega_c$, beyond an intermediate crossover, $n_{\rm ss}/n_0\to1$ and the effective exponent $\nu_{\rm eff}$ converges to $1/2$, $2/3$, and $3/4$ [Fig.~\ref{fig:dissipation}(d)]. Near $\phi^8$, protection persists on both sides: normal-side fluctuations are further suppressed, while on the superradiant side, despite rapid growth $|x_{\rm SP}|\propto(\gamma-\gamma_b)^{1/6}$, Eq.~\eqref{eq:16} bounds leakage to $\Gamma_{\rm out}^{\rm col}\propto\kappa_{\rm col}(\gamma-\gamma_b)^{4/3}$.

\section{Conclusion}
We have demonstrated that higher-order quantum multicritical points can be realized in simple interacting Rabi models and protected through engineered dissipation. Both the emergence and dissipative protection of multicriticality originate from an exact operator factorization enabled by light-matter interactions, highlighting their distinctive role in exploring quantum multicritical phenomena. For the three-qubit realization, we uncover a rich phase diagram organized by the $\phi^8$ point, illustrating the central role of higher-order multicriticality in governing diverse phase-transition behaviors. Our results further reveal how the order of multicriticality determines distinct universality classes and how dissipation shifts critical scaling, contributing to a broader understanding of universality in equilibrium and nonequilibrium phase transitions. These findings open avenues for exploring higher-order critical phenomena in other quantum systems and for their experimental realization in controllable light-matter platforms.

\section*{Acknowledgments}
This work was supported by the National Natural Science Foundation of China under Grant No.~12475033.

\section*{Data availability}
The data and code will be deposited in a public repository upon acceptance.

\appendix
\section{Potential-well merging around the \texorpdfstring{$\phi^8$}{phi8} point}
\label{app:wells}
The local phase structure around the $\phi^8$ multicritical point in Fig.~\ref{fig:phase} follows directly from the eighth-order Landau potential $V(x)=\alpha_2x^2+\alpha_4x^4+\alpha_6x^6+\alpha_8x^8+O(x^{10})$ with $\alpha_8>0$.

\begin{figure}[htbp]
\centering
\includegraphics[width=0.68\linewidth]{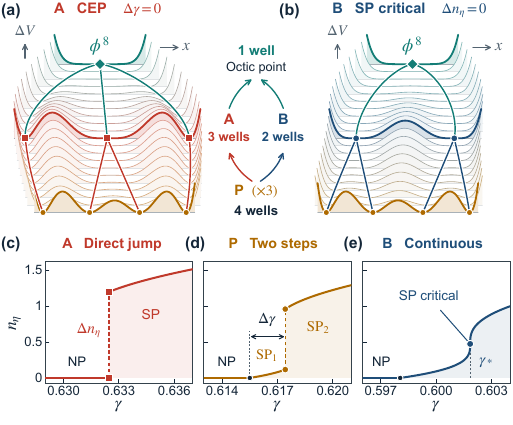}
\caption{Two routes to the $\phi^8$ point in Fig.~\ref{fig:phase}. (a), (b) BO potentials along $P\to A\to\phi^8$ and $P\to B\to\phi^8$, respectively. (c)--(e) Photon density versus $\gamma$ at $A$, $P$, and $B$, respectively, for $\lambda_3=-0.90$.}
\label{fig:wells}
\end{figure}

Figures~\ref{fig:wells}(a) and \ref{fig:wells}(b) show $\Delta V=V(x)-V_{\min}$ with $\gamma$ tuned to coexistence or criticality. The profiles are stacked from $P$ at the bottom to $\phi^8$ at the top, with $\Delta V$ magnified threefold only at $P$.

At $P$ inside the crescent-shaped two-step region, four degenerate minima at $\pm x_1$ and $\pm x_2$ ($0<x_1<x_2$) describe coexistence of the weak (SP$_1$) and strong (SP$_2$) superradiant phases. The equilibrium photon density obeys $\lim_{\eta\to\infty}n_\eta=x_{\min}^2/(4\gamma^2)$, where $x_{\min}$ minimizes $V(x)$. As $\gamma$ increases at $P$, $n_\eta$ rises continuously from zero at the transition from the normal phase (NP) to SP$_1$. The SP$_1$ phase persists over a coupling interval $\Delta\gamma$ before $n_\eta$ jumps by $\Delta n_\eta$ at the transition to SP$_2$ [Fig.~\ref{fig:wells}(d)].

Along $P\to A\to\phi^8$, the SP$_1$ interval shrinks to zero at the critical end point $A$. The two inner minima merge into a quartic minimum at $x=0$ that coexists with the two outer minima. The transition from NP to SP is therefore first order, with a finite jump $\Delta n_\eta$ [Fig.~\ref{fig:wells}(c)]. Approaching $\phi^8$ along the CEP line merges all three remaining minima at the origin.

Along $P\to B\to\phi^8$, the inner and outer minima on each side coalesce at $B$ into a quartic minimum at finite $x$. The photon-density jump vanishes ($\Delta n_\eta=0$) at the intra-superradiant critical coupling $\gamma_*$ [Fig.~\ref{fig:wells}(e)]. The system undergoes two successive continuous transitions, first at the onset of superradiance and then at $\gamma_*$ within SP. The two displaced minima finally merge at $x=0$ upon reaching $\phi^8$.

\clearpage
\pdfbookmark[1]{References}{paperrefs}

\clearpage
\phantomsection
\pdfbookmark[0]{Supplemental Material}{supplement}
\begin{center}
{\Large\bfseries Supplemental Material}
\end{center}
\setcounter{section}{0}
\setcounter{subsection}{0}
\setcounter{equation}{0}
\setcounter{figure}{0}
\setcounter{table}{0}
\renewcommand{\thesection}{\Roman{section}}
\renewcommand{\thesubsection}{\thesection.\Alph{subsection}}
\renewcommand{\theequation}{S\arabic{equation}}
\renewcommand{\thefigure}{S\arabic{figure}}
\renewcommand{\thetable}{S\arabic{table}}
\renewcommand{\theHsection}{supp.\arabic{section}}
\renewcommand{\theHsubsection}{supp.\arabic{section}.\arabic{subsection}}
\renewcommand{\theHequation}{supp.\arabic{equation}}
\renewcommand{\theHfigure}{supp.\arabic{figure}}
\renewcommand{\theHtable}{supp.\arabic{table}}
\newcommand{\E}{\mathcal E}
\newcommand{\id}{\hat{\mathbb I}}
\newcommand{\ket}[1]{\lvert #1\rangle}
\newcommand{\bra}[1]{\langle #1\rvert}
\newcommand{\tr}{\operatorname{Tr}}
\newcommand{\dd}{\mathrm d}
\newcommand{\D}{\hat{\mathcal D}}
\newcommand{\Sm}{\hat S_-}
\newcommand{\Sp}{\hat S_+}
\newcommand{\kc}{\kappa_c}
\newcommand{\kr}{\kappa_{\rm col}}
\newcommand{\av}[1]{\langle #1\rangle}

\section{Model and exact operator factorization}
\label{sec:sm_model}
\label{subsec:sm_factor}

We consider $N$ identical qubits of splitting $\Omega$, each coupled with strength $\Gamma$ to a cavity of frequency $\wc$ ($\hbar=1$). A longitudinal interaction $\Lambda_2$ between all pairs makes the spin-flip energy depend on the other spins. The Hamiltonian is
\begin{equation}
\hat H_N=\wc\hat a^\dagger\hat a+\frac{\Omega}{2}\sum_i\hat\sigma_i^z+\Gamma(\hat a+\hat a^\dagger)\sum_i\hat\sigma_i^x+\Lambda_2\sum_{i<j}\hat\sigma_i^z\hat\sigma_j^z .\label{eq:sm_HN}
\end{equation}
Here $\hat a$ annihilates a photon, $[\hat a,\hat a^\dagger]=\hat{\mathbb I}$, and $\hat\sigma_i^{x,y,z}$ are the Pauli operators of qubit $i$. In units of $\Omega$, the transverse field on each qubit is $\hat x=\gamma(\hat a+\hat a^\dagger)/\sqrt\eta$, where $\eta=\Omega/\wc$ and $\gamma=\Gamma/\sqrt{\wc\Omega}>0$. Its conjugate momentum $\hat p=i\sqrt\eta(\hat a^\dagger-\hat a)/(2\gamma)$ obeys $[\hat x,\hat p]=i\hat{\mathbb I}$. Thus
\begin{equation}
\hat a=\frac{\sqrt\eta}{2\gamma}\hat x+\frac{i\gamma}{\sqrt\eta}\hat p,\qquad
\hat n=\hat a^\dagger\hat a=\frac{\eta}{4\gamma^2}\hat x^2+\frac{\gamma^2}{\eta}\hat p^2-\frac12\hat{\mathbb I} .\label{n}
\end{equation}
At fixed displacement $x$, the cavity energy increases by $x^2/(4\gamma^2)$ in units of $\Omega$. The same displacement lowers the spin ground energy by mixing configurations that differ by one flip. With $\lambda_2=\Lambda_2/\Omega$, the two contributions form $\hat{\mathcal V}_N(x)=x^2\hat{\mathbb I}/(4\gamma^2)+\sum_i(\hat\sigma_i^z/2+x\hat\sigma_i^x)+\lambda_2\sum_{i<j}\hat\sigma_i^z\hat\sigma_j^z$. Equation~\eqref{eq:sm_HN} then reads $\hat H_N/\Omega=\gamma^2\hat p^2/\eta^2+\hat{\mathcal V}_N(\hat x)-\hat{\mathbb I}/(2\eta)$. Relative to the zero-field energy $E_0=\lambda_{\min}[\hat{\mathcal V}_N(0)]$, the lowest eigenvalue defines the Born--Oppenheimer (BO) potential $V_N(x)=\lambda_{\min}[\hat{\mathcal V}_N(x)]-E_0$.

At $x=0$, flipping $\beta$ spins up from $\ket0=\ket{\downarrow\cdots\downarrow}$ costs $\beta$ in single-qubit energy. Each of the $\beta(N-\beta)$ antiparallel pairs contributes $-2\lambda_2$, giving $\E_\beta=\beta-2\lambda_2\beta(N-\beta)$. At $\lambda_2=-1/2$, $\E_\beta=\beta(N-\beta+1)>0$ for $1\le\beta\le N$, so $\ket0$ is the unique ground state with $E_0=-N(N+1)/4$.
One flip costs $N$. All $N$ single-flip states couple to $\ket0$ with amplitude $x$, so their second-order shift $-Nx^2/\E_1=-x^2$ cancels the cavity cost at $\gamma=1/2$. Higher orders depend on how many spins can flip in each direction after each step.

The field couples to the collective spin $\hat S_\mu=\sum_i\hat\sigma_i^\mu/2$ ($\mu=x,y,z$) through $x(\Sp+\Sm)$, where $\hat S_\pm=\hat S_x\pm i\hat S_y$. The pair term follows from $\hat S_z^2=N\hat{\mathbb I}/4+\sum_{i<j}\hat\sigma_i^z\hat\sigma_j^z/2$. At $\lambda_2=-1/2$ the quadratic term and splitting give $\hat S_z-\hat S_z^2=\Sp\Sm-\hat{\mathbf S}^2$, with $\hat{\mathbf S}^2=\sum_\mu\hat S_\mu^2$. At $\gamma=1/2$ the field term and $x^2$ complete the square in $\hat B_N(x)=\hat{\mathcal V}_N(x)-E_0\hat{\mathbb I}$,
\begin{equation}
\hat{B}_N(x)
= (\Sm+x\hat{\mathbb I})^\dagger(\Sm+x\hat{\mathbb I})
+ \left[\frac{N}{2}\left(\frac{N}{2}+1\right)\hat{\mathbb I} - \hat{\mathbf S}^2\right].
\label{eq:sm_BN_full}
\end{equation}
Both terms are positive semidefinite. For $S<N/2$, the second alone bounds the energy from below by $E_0+N$ since $N(N+2)/4-S(S+1)\ge N$. The energy can therefore approach $E_0$ only in the fully symmetric sector $S=N/2$.

At $x\ne0$ the lowest spin state remains symmetric even away from this point. In the $\hat\sigma_i^z$ basis each flip has amplitude $x$ and changes $\beta$ by one. A flip thus connects an even and an odd value of $\beta$. For $x>0$, reversing the sign of every basis vector with an odd number of up spins makes all flip amplitudes negative. For $x<0$ they already are.
For $c$ above all diagonal entries of $\hat{\mathcal V}_N(x)$, $c\hat{\mathbb I}-\hat{\mathcal V}_N(x)$ is now nonnegative and irreducible since flips connect all $2^N$ configurations. Its largest eigenvalue corresponds to the lowest spin energy. By the Perron--Frobenius theorem its positive normalized eigenvector is unique. Qubit permutations preserve the matrix and positivity, so they leave this vector unchanged. Restoring the signs preserves this symmetry since they depend only on $\beta$.

The $\binom N\beta$ configurations with $\beta$ up spins thus enter with equal amplitudes. Their normalized sum is the Dicke state $\ket\beta$. A final configuration with $\beta-1$ up spins has $N-\beta+1$ possible precursors, one for each down spin. Normalization gives $\Sm\ket\beta=(N-\beta+1)\sqrt{\binom N{\beta-1}/\binom N\beta}\ket{\beta-1}=\sqrt{\beta(N-\beta+1)}\ket{\beta-1}$ and $\Sm\ket0=0$.
The identity $|\bra{\beta-1}\Sm\ket\beta|^2=\E_\beta$ at $\lambda_2=-1/2$ extends the single-flip cancellation to the entire sequence. For $\gamma=1/2$, Eq.~\eqref{eq:sm_BN_full} assigns a normalized symmetric trial state $\ket\psi=\sum_{\beta=0}^N c_\beta\ket\beta$ the energy $\|(\Sm+x\hat{\mathbb I})\ket\psi\|^2$ relative to $E_0$. On $\ket{\beta-1}$ the displacement contributes $xc_{\beta-1}$ and the spin lowered from $\ket\beta$ contributes $\sqrt{\E_\beta}c_\beta$. Choosing $\sqrt{\E_\beta}c_\beta=-xc_{\beta-1}$ cancels these amplitudes at each step. Once all spins are up, no higher state remains to cancel $xc_N=(-1)^N x^{N+1}c_0/N!$.

The squared residual bounds $R_N(x)\equiv V_N(x)$ from above at $(\gamma,\lambda_2)=(1/2,-1/2)$. Only one eigenvalue vanishes at the origin, so the product fixes its order. In the Dicke basis $\Sm+x\hat{\mathbb I}$ is triangular with diagonal $x$. Squaring its determinant gives the product of the $N+1$ symmetric-sector eigenvalues,
\begin{equation}
\det(\Sm+x\hat{\mathbb I}) = x^{N+1}, \qquad
\det\bigl[\hat{B}_N(x)|_{S=N/2}\bigr]
= \bigl|\det(\Sm+x\hat{\mathbb I})\bigr|^2 = x^{2N+2}.
\label{eq:sm_detBN}
\end{equation}
At $x\ne0$ this product is positive. By Eq.~\eqref{eq:sm_BN_full}, $x=0$ is the unique global minimum. Only the lowest eigenvalue vanishes there. The remaining $N$ have product $\prod_{\beta=1}^N\E_\beta=(N!)^2$ at $x=0$.
Despite the degeneracies $\E_\beta=\E_{N+1-\beta}$, this product fixes the coefficient of $-E$ in $\mathcal P_N(E,x)=\det[\hat B_N(x)|_{S=N/2}-E\hat{\mathbb I}]$ at zero field. Parity $\hat U\ket\beta=(-1)^\beta\ket\beta$ reverses $\hat S_\pm$, making $\mathcal P_N$ even in $x$. Combining $\mathcal P_N(E,0)=(-E)\prod_{\beta=1}^N(\E_\beta-E)$ with Eq.~\eqref{eq:sm_detBN} gives $\mathcal P_N(E,x)=x^{2N+2}-E[(N!)^2+O(x^2)]+O(E^2)$. Since $0\le R_N(x)\le\bra0\hat B_N(x)\ket0=x^2$, the last term at $E=R_N(x)$ is $R_N(x)O(x^2)$. Thus
\begin{equation}
R_N(x) = \frac{x^{2N+2}}{(N!)^2} + O(x^{2N+4}) \qquad (x\to 0).
\label{eq:sm_RN_lead}
\end{equation}
For a critical minimum with leading term $x^{2m}$ we write $\phi^{2m}$, where $m\ge2$ is an integer. Each additional qubit allows one more cancellation and increases $m=N+1$ by one. At $N=3$ the first surviving term is $R_3(x)=x^8/36+O(x^{10})$. Reducing $\gamma$ below $1/2$ at fixed $\lambda_2=-1/2$ adds $[1/(4\gamma^2)-1]x^2$ to $R_N(x)$, so the origin remains the unique minimum.

The order $2N+2$ is maximal for identical linear couplings to a harmonic cavity and permutation-symmetric diagonal spin energies. Let $\ket0$ be the unique zero-field ground state with finite gaps $\E_\beta>0$. Only the flip count sets these energies, so symmetry persists at $x\ne0$. The determinant of $\operatorname{diag}(0,\E_1,\ldots,\E_N)+x(\Sp+\Sm)+x^2\hat{\mathbb I}/(4\gamma^2)$ has highest term $[x^2/(4\gamma^2)]^{N+1}$. Its zero at the origin has order at most $2N+2$ and comes entirely from the lowest eigenvalue.
For one qubit the lower spin energy before including the cavity term is $\varepsilon_0(x)=(\E_1-\sqrt{\E_1^2+4x^2})/2=-x^2/\E_1+x^4/\E_1^3+O(x^6)$. Its quartic coefficient is positive. For two qubits the spin eigenvalues $\varepsilon$ satisfy $\varepsilon(\varepsilon-\E_1)(\varepsilon-\E_2)-4x^2\varepsilon+2\E_2x^2=0$. The quartic coefficient of the lowest root, $4(\E_2-\E_1)/(\E_1^3\E_2)$, vanishes only at $\E_2=\E_1$, where the sextic coefficient is $8/\E_1^5>0$. Together with Eq.~\eqref{eq:sm_RN_lead}, these results establish three as the minimum number of qubits for a globally stable $\phi^8$ point in this family.

In an $x^8$ well a narrower field distribution lowers the potential energy but increases the momentum variance. At finite $\eta$ this kinetic cost limits localization. For any global minimum $V_{N,\min}=V_N(x_{\min})$, the operator inequality $\hat{\mathcal V}_N(x)\ge [E_0+V_N(x)]\hat{\mathbb I}$ holds pointwise. Since the kinetic energy is nonnegative, $\hat H_N/\Omega+\hat{\mathbb I}/(2\eta)$ is bounded below by $E_0+V_{N,\min}$.
A Gaussian centered at $x_{\min}$ with width $\eta^{-1/2}$ has momentum variance of order $\eta$. Its kinetic cost is only $O(\eta^{-1})$ since the coefficient of $\hat p^2$ scales as $\eta^{-2}$. With the spin fixed in its lowest state at $x_{\min}$, all spin terms vary at most linearly. Symmetry cancels the linear terms on averaging, leaving the cavity cost proportional to the displacement variance, also of order $\eta^{-1}$. The ground energy $\E_{\mathrm{gs}}(\eta)$ of $\hat H_N$ thus obeys $0\le\E_{\mathrm{gs}}(\eta)/\Omega+1/(2\eta)-E_0-V_{N,\min}=O(\eta^{-1})$.

This excess bounds the sum of $\gamma^2\av{\hat p^2}/\eta^2$ and $\av{V_N(\hat x)-V_{N,\min}\hat{\mathbb I}}$, where $\av{\cdot}$ denotes a ground-state average. Both are nonnegative. Outside any neighborhood of the global minima the potential rises by a finite amount, so the probability there vanishes as $\eta\to\infty$. At large $|x|$, $V_N(x)=x^2/(4\gamma^2)+O(|x|)$ since the spin energy grows at most linearly. The tails then contribute negligibly to $\av{\hat x^2}$, and confinement persists under small coupling changes.
The kinetic contribution in Eq.~\eqref{n} is $O(\eta^{-1})$ in the photon density, $n_\eta=\av{\hat n}/\eta=\av{\hat x^2}/(4\gamma^2)+O(\eta^{-1})$. A unique minimum at zero gives $n_\eta\to0$. Two minima at $\pm x_{\min}$ give $n_\eta\to x_{\min}^2/(4\gamma^2)$ regardless of their relative weights.

At first-order coexistence, equally deep wells have different $|x|$. The density can vanish in a central well yet approach $x_2^2/(4\gamma^2)$ in the wells at $\pm x_2$ with $x_2>0$. The mean photon number then depends on the well weights, set at finite $\eta$ by zero-point energies and tunneling. On either side only one $|x|$ minimizes the potential. The jump $\Delta n_\eta$ compares the two densities obtained by taking $\eta\to\infty$ at fixed coupling on each side before approaching coexistence.

\section{Equilibrium phase diagram}
\label{sec:sm_phase}

\subsection{Spin flips and the Landau coefficients}
\label{subsec:sm_cf}

Near the eighth-order minimum the phase diagram depends on the quadratic, quartic and sextic terms. To tune them independently we add a longitudinal three-body coupling $\Lambda_3$, with $\lambda_3=\Lambda_3/\Omega$:
\begin{equation}
\hat H=\hat H_3+\Lambda_3\hat\sigma_1^z\hat\sigma_2^z\hat\sigma_3^z.\label{eq:sm_H}
\end{equation}
A single flip reverses the permutation-symmetric three-body term. In the $S=3/2$ sector the pair sum and triple product on $\ket\beta$ are $[(2\beta-3)^2-3]/2$ and $(-1)^{3-\beta}$. Relative to $\Omega(-3/2+3\lambda_2-\lambda_3)$ for $\ket0$, the spin energies form $\hat D=\operatorname{diag}(0,\E_1,\E_2,\E_3)$. With $\hat F=\Sm+\Sp$ the spin Hamiltonian in units of $\Omega$ is
\begin{equation}
\hat h_{\mathrm{mat}}(x) = \hat{D} + x\hat{F}
= \begin{pmatrix}
0 & \sqrt{3}x & 0 & 0 \\
\sqrt{3}x & \E_1 & 2x & 0 \\
0 & 2x & \E_2 & \sqrt{3}x \\
0 & 0 & \sqrt{3}x & \E_3
\end{pmatrix}, \quad
\E_1 = 1 - 4\lambda_2 + 2\lambda_3, \quad
\E_2 = 2 - 4\lambda_2, \quad
\E_3 = 3 + 2\lambda_3.
\label{eq:sm_hmat}
\end{equation}
Thus $\lambda_3$ shifts the one- and three-flip levels equally, leaving the two-flip level unchanged. The energies obey $\E_2+\E_3-\E_1=4$. We assume $\E_{1,2,3}>0$ except in the specified boundary limit. Of the ordered eigenvalues $\varepsilon_j(x)$, $0\le j\le3$, the lowest determines $V(x)=x^2/(4\gamma^2)+\varepsilon_0(x)$ with $V(0)=0$.

Each flip contributes a factor of $x$. A path from $\ket0$ through $\ket\beta$ and back to $\ket0$ takes at least $2\beta$ flips, so $\E_3$ first enters at sixth order. At spin energy $\varepsilon$ the Dicke amplitudes $\psi_\beta$ obey
\begin{equation}
\varepsilon\psi_0=\sqrt3 x\psi_1, \quad
(\varepsilon-\E_1)\psi_1=\sqrt3 x\psi_0+2x\psi_2, \quad
(\varepsilon-\E_2)\psi_2=2x\psi_1+\sqrt3 x\psi_3, \quad
(\varepsilon-\E_3)\psi_3=\sqrt3 x\psi_2.
\label{eq:sm_four_rows}
\end{equation}
On the lowest branch, set $u=x^2$. The last equation gives $\psi_3=-\sqrt3 x\psi_2/(\E_3-\varepsilon)$, and the third gives $\psi_2=-2x\psi_1/[\E_2-\varepsilon-3u/(\E_3-\varepsilon)]$. The second then fixes $\psi_1/\psi_0$ and the first gives the continued fraction
\begin{equation}
\varepsilon=\sqrt3 x\frac{\psi_1}{\psi_0}=
\frac{-3u}{\E_1-\varepsilon-4u/[\E_2-\varepsilon-3u/(\E_3-\varepsilon)]}.\label{eq:sm_cf}
\end{equation}
The isolated ground level and parity give $V=\sum_{k\ge1}\alpha_{2k}u^k$. The first iteration yields $\varepsilon_0=-3u/\E_1+O(u^2)$. With this shift the inner bracket becomes $\E_2+3(1/\E_1-1/\E_3)u+O(u^2)$. The outer denominator is then $\E_1+(3/\E_1-4/\E_2)u+[-\alpha_4+12(\E_3-\E_1)/(\E_1\E_2^2\E_3)]u^2+O(u^3)$. Expansion of its reciprocal gives
\begin{equation}
\alpha_2 = \frac{1}{4\gamma^2} - \frac{3}{\E_1}, \qquad
\alpha_4 = \frac{3(3\E_2-4\E_1)}{\E_1^3\E_2}, \qquad
\alpha_6 = -\frac{6\bigl(6\E_1^3+2\E_1^2\E_3-18\E_1\E_2\E_3+9\E_2^2\E_3\bigr)}{\E_1^5\E_2^2\E_3}.
\label{eq:sm_landau_coeffs}
\end{equation}
The curvature at the origin vanishes at $\gamma_c=\sqrt{\E_1/12}$. A positive quartic term then stabilizes an ordinary critical minimum ($C_4$). At $3\E_2=4\E_1$ the quartic term vanishes and $\alpha_6|_{\alpha_4=0}=81(\E_3-\E_1)/(4\E_1^5\E_3)$. Hence $\E_3>\E_1$ gives a tricritical minimum ($C_6$). For $\E_3=\E_1$ the sextic term also vanishes. The energy identity fixes $(\E_1,\E_2,\E_3)=(3,4,3)$, so the only octic point $C_8$ lies at $(\gamma,\lambda_2,\lambda_3)=(1/2,-1/2,0)$. The degeneracy involves only the excited states $\ket1$ and $\ket3$.

The first correction at $C_8$ comes from the same continued fraction. With $\varepsilon_0=-u+V$ and $V=O(u^4)$, the innermost fraction $3u/(3+u-V)=u-u^2/3+u^3/9+O(u^4)$ cancels the term linear in $u$ in the next denominator, leaving $4+u^2/3-u^3/9+O(u^4)$. The next fraction is $u-u^3/12+u^4/36+O(u^5)$, so the outer denominator becomes $3+u^3/12-u^4/36-V+O(u^5)$. Equation~\eqref{eq:sm_cf} reduces to $V=u^4/36-u^5/108-uV/3+O(u^6)$. Inserting $V=u^4/36+O(u^5)$ into $-uV/3$ gives $V(x)=x^8/36-x^{10}/54+O(x^{12})$.

The small-$u$ series alone can miss a displaced well below $V(0)=0$ even for positive $\alpha_2$. The full spectrum of $\hat h_{\rm mat}(x)$ allows a global comparison. With scalar shift $w$, the leading principal minors $D_k$ of $\hat h_{\rm mat}(x)+w\hat{\mathbb I}$ obey $D_0=1$, $D_1=w$, and $D_{k+1}=(w+\E_k)D_k-k(4-k)uD_{k-1}$ ($1\le k\le3$), so $D_4(w,u)=\det[\hat h_{\mathrm{mat}}(\sqrt{u})+w\hat{\mathbb I}]$ reads
\begin{equation}
\begin{gathered}
D_4(w,u) = D(w) - uC(w) + 9u^2, \qquad
D(w) = w(w+\E_1)(w+\E_2)(w+\E_3), \\
C(w) = 3(w+\E_2)(w+\E_3) + 4w(w+\E_3) + 3w(w+\E_1).
\end{gathered}
\label{eq:sm_P4}
\end{equation}
Evaluating Eq.~\eqref{eq:sm_P4} at $C_8$ gives $D_4(u,u)=u^4$ and $\partial_w D_4(0,0)=36$, confirming $\alpha_8=1/36$.

\subsection{Global minima and phase boundaries}
\label{subsec:sm_boundaries}

Since $n=u/(4\gamma^2)$, opposite signs of $x$ give the same limiting density $n$. The normal phase has $n=0$. Distinct positive densities $n_1<n_2$ mark weak and strong superradiance ($\mathrm{SP}_1$ and $\mathrm{SP}_2$). The ground state minimizes energy over $n\ge0$.

For a trial lower bound $\varepsilon\le0$, all four shifted energies must be nonnegative. In Eq.~\eqref{eq:sm_P4} set $w=n-\varepsilon$ and $u=4\gamma^2 n$. The product of the shifted energies is $H_\varepsilon(n)=D_4(n-\varepsilon,4\gamma^2 n)=n^4+a_3 n^3+a_2 n^2+a_1 n+a_0$ with
\[
a_3 = \frac{1}{6}D'''(-\varepsilon)-40\gamma^2, \quad
a_2 = \frac{1}{2}D''(-\varepsilon)-4\gamma^2 C'(-\varepsilon)+144\gamma^4, \quad
a_1 = D'(-\varepsilon)-4\gamma^2 C(-\varepsilon), \quad
a_0 = D(-\varepsilon).
\]
At large $n$ the cavity cost makes all four factors positive. For $n>0$ the nonzero adjacent couplings keep the spectrum simple. If any branch falls below $\varepsilon$ as $n$ decreases, the lowest crosses first and the product turns negative. Thus $\varepsilon=\min_x V$ exactly when $H_\varepsilon\ge0$ on $n\ge0$ with at least one zero. Each zero gives a minimizing density. Since the other three factors remain positive, a zero of multiplicity $k$ gives a minimum of order $k$ at nonzero displacement and $2k$ at the origin, where $n\propto x^2$. At $\varepsilon=0$ and $\gamma=\gamma_c$, $a_0=a_1=0$. With $\E_2=4+\E_1-\E_3$ this gives
\begin{equation}
H_0(n) = n^2\left[n^2 - \frac{4}{3}(\E_1-3)n + \frac{\E_3}{3}(12-3\E_3-\E_1)\right].
\label{eq:sm_H0}
\end{equation}
The sign of the bracket decides whether the origin remains a global minimum until its curvature vanishes. On $\alpha_4=0$, $\lambda_3=1/4+\lambda_2/2$ and $\E_1+3\E_3=12$. Positive gaps and $\alpha_6>0$ require $-1/2<\lambda_2<1/2$. Here the bracket is $n[n+4(3-\E_1)/3]$, positive for $n>0$, so the tricritical minimum is global. A negative bracket anywhere implies an earlier first-order transition at $\gamma_c'<\gamma_c$, where $H_0=n(n-n_2)^2(n+a_1/n_2^2)$ with $a_1,n_2>0$.

After continuous onset at $\gamma_c$, a second transition can occur at $\gamma_c'>\gamma_c$. At coexistence the outer well drops relative to the inner one at rate $\partial_\gamma[V(x_2)-V(x_1)]=-2(n_2-n_1)/\gamma_c'<0$, since the well positions are stationary. Each $x_i=2\gamma\sqrt{n_i}>0$ gives a double root. When $n_1\to0$ the inner pair meets at the origin, while the bracket in Eq.~\eqref{eq:sm_H0} retains a double root $n_2=2(\E_1-3)/3$. The coexistence condition and its critical end point (CEP) are therefore
\begin{equation}
H_\varepsilon=(n-n_1)^2(n-n_2)^2,\qquad
\E_{1,\rm CEP}=3+\frac{-3\E_3+\sqrt{9\E_3^2+144\E_3(3-\E_3)}}8\quad(0<\E_3<3).\label{eq:sm_coex}
\end{equation}
The CEP line follows the ellipse $32\lambda_3^2+(14-44\lambda_2)\lambda_3+32\lambda_2^2+14\lambda_2-1=0$.
The opposite crescent boundary is the intra-superradiant critical line (hereafter the SP critical boundary), where $\mathrm{SP}_1$ and $\mathrm{SP}_2$ merge via the fourfold root $H_\varepsilon(n)=(n-n_*)^4$ ($n_1=n_2=n_*>0$) at coupling $\gamma_*$ and quartic minima $\pm x^*=\pm 2\gamma_*\sqrt{n_*}$.
Let $\delta\gamma=\gamma-\gamma_*$. The linear bias $-x^*\delta\gamma(x-x^*)/\gamma_*^3$ competes with quartic confinement, giving $x-x^*\propto(\delta\gamma)^{1/3}$. In the limit $\eta\to\infty$ the density derivative thus diverges as $\partial n_\eta/\partial\gamma\propto|\delta\gamma|^{-2/3}$.

The two boundaries enclose a crescent in the $(\lambda_2,\lambda_3)$ plane. On the cut $\lambda_3=-0.90$ ($\E_3=1.2$) the density ratio $r=n_1/n_2$ runs from zero at the CEP $\mathrm A$ to unity at the merger $\mathrm B$. The barrier between the two positive minima has height $1.29\times10^{-5}\Omega$ at $r=1/2$ and vanishes at $\mathrm B$.
At $\mathrm P$, midway between $\mathrm A$ and $\mathrm B$ in $\lambda_2$ ($r\simeq0.122$), $\alpha_4>0$ gives a quartic minimum at the onset $\gamma_c$. At the subsequent jump, Eq.~\eqref{eq:sm_coex} gives $H_\varepsilon''(n_i)=2(n_2-n_1)^2>0$. The three upper shifted eigenvalues are positive and $\dd n/\dd x\ne0$ at each displaced minimum. Both wells therefore retain finite curvature as their energies cross.

\subsection{Generalized Square Factorization on the Coexistence Surface and Its Boundaries}
\label{subsec:sm_gen_factor}

At $C_8$, Eq.~\eqref{eq:sm_BN_full} makes the spin ground state at the minimum an eigenstate of $\Sm$. At coexistence a single operator must preserve a different spin state in each well. On the surface and its CEP and SP critical boundaries ($x_2>0$), set $d=-\min_x V(x)$ and $\alpha=1/(2\gamma)$. A field-independent $\hat L$, generally distinct from $\Sm$, has this property if
\begin{equation}
\hat h_{\rm mat}(x)+(\alpha^2x^2+d)\hat{\mathbb I}=(\hat L+\alpha x\hat{\mathbb I})^\dagger(\hat L+\alpha x\hat{\mathbb I})\label{eq:sm_gen_fac}
\end{equation}
for all real $x$. Take the normalized real ground state $g(x)$ with $g_0=\langle0|g\rangle>0$, so $g(-x)=\operatorname{diag}(1,-1,1,-1)g(x)$. Equation~\eqref{eq:sm_gen_fac} implies $\|(\hat L+\alpha x\hat{\mathbb I})g(x)\|^2=V(x)+d$, which vanishes at each minimum $x_i$ and fixes $\hat Lg(x_i)=-\alpha x_i g(x_i)$.
In the interior $g(\pm x_1)$ and $g(\pm x_2)$ impose four conditions on $\hat L$. When two states coincide the merged well is quartic at $x_i$ ($0$ on the CEP or $\pm x^*$ on the SP critical boundary). Since $V(x)+d=O((x-x_i)^4)$, the vector vanishes at least quadratically. Its first derivative must vanish too, giving $(\hat L+\alpha x_i\hat{\mathbb I})g'(x_i)=-\alpha g(x_i)$.

The four conditions determine an operator only if their vectors span the spin space. Parity separates the even and odd components of $g(\pm x_i)$. With $u=x^2$, $u_i=x_i^2$ and $g_\beta=\langle\beta|g\rangle$, Eq.~\eqref{eq:sm_four_rows} gives $2\sqrt3\,g_2/g_0=\varepsilon_0(\varepsilon_0-\E_1)/u-3$ and $2\sqrt3\,g_1/g_3=(\E_2-\varepsilon_0)(\E_3-\varepsilon_0)/u-3$. At a minimum $-\varepsilon_0=\alpha^2u+d$, so each ratio has the form $\alpha^4u+C/u+\mathrm{const}$ with $C_{\rm e}=d(d+\E_1)$ or $C_{\rm o}=(d+\E_2)(d+\E_3)$. Equation~\eqref{eq:sm_coex} implies $\alpha^4u_1u_2=\sqrt{C_{\rm e}C_{\rm o}}$ and $C_{\rm o}-C_{\rm e}=4d+\E_2\E_3>0$.
For $d>0$, both divided differences $\alpha^4-C/(u_1u_2)$ are nonzero, so $g(\pm x_i)$ span both parity sectors. At $x_1=x_2>0$, stationarity enforces $-\dd\varepsilon_0/\dd u=\alpha^2$, turning those differences into nonzero derivatives and completing the basis with $g'(\pm x^*)$. At the CEP, $g(0)=\ket0$, $g'(0)=-\sqrt3\ket1/\E_1$, and sign-gauge positivity gives $g_2(x_2)g_3(x_2)\ne0$.

Extending this factorization from the minima to all fields requires $\hat L$ to satisfy $\hat F=\alpha(\hat L+\hat L^\dagger)$ at linear order. Subtracting the spin eigenvalue equations at two fields gives
\begin{equation}
g(y)^{\mathsf T}[\hat F+\alpha^2(x+y)\hat{\mathbb I}]g(x)=\frac{V(x)-V(y)}{x-y}\,g(y)^{\mathsf T}g(x).\label{eq:sm_div_diff}
\end{equation}
The divided difference vanishes at equal-depth minima. At a coincident quartic minimum its first and mixed derivatives are $V''/2=0$ and $V'''/6=0$. At distinct minima these derivatives vanish by stationarity. The basis and constraints are real, so $\hat L^\dagger=\hat L^{\mathsf T}$. Take $k_i=0$ for a quadratic minimum $x_i$ or $k_i\in\{0,1\}$ for a quartic one, and likewise $k_j$ at $x_j$. Differentiating Eq.~\eqref{eq:sm_div_diff} and using the constraints on $\hat L$ gives
\[
 g^{(k_j)}(x_j)^{\mathsf T}[\hat F-\alpha(\hat L+\hat L^\dagger)]g^{(k_i)}(x_i)
 =\left.\partial_y^{k_j}\partial_x^{k_i}\bigl\{g(y)^{\mathsf T}[\hat F+\alpha^2(x+y)\hat{\mathbb I}]g(x)\bigr\}\right|_{x_i,x_j}=0 .
\]
Every basis matrix element vanishes, proving $\hat F=\alpha(\hat L+\hat L^\dagger)$. The spin eigenvalue equation then gives
\[
 (\hat D+d\hat{\mathbb I}-\hat L^\dagger\hat L)g(x)=[V(x)+d]g(x)-(\hat L+\alpha x\hat{\mathbb I})^\dagger(\hat L+\alpha x\hat{\mathbb I})g(x).
\]
The right side vanishes at every minimum, and at a merger its derivative vanishes as well because $(\hat L+\alpha x_i\hat{\mathbb I})g'(x_i)+\alpha g(x_i)=0$. Thus $\hat D+d\hat{\mathbb I}=\hat L^\dagger\hat L$ on the same basis, proving Eq.~\eqref{eq:sm_gen_fac}.

For a jump $\hat L$ of rate $\kappa_L$, the leakage rate $\Upsilon_{0\to\perp}^{(L)}$ is $\kappa_L$ times the squared norm perpendicular to $g$. The parallel amplitude $g^{\mathsf T}(\hat L+\alpha x\hat{\mathbb I})g=\gamma V'(x)$ follows from $g^{\mathsf T}\hat Fg=\varepsilon_0'(x)$. Thus
\begin{equation}
\Upsilon_{0\to\perp}^{(L)}/\kappa_L=V(x)+d-\gamma^2[V'(x)]^2.\label{eq:sm_leak_L}
\end{equation}
At each minimum $\hat L g(x_i)$ has no orthogonal component, so leakage vanishes. At $C_8$ ($d=0$, $\gamma=1/2$), $\hat L=\Sm$ is the physical jump of Sec.~\ref{subsec:sm_col_leak}. A $25\times25$ grid over $0.3\le\E_3\le2.7$ and $0\le r\le1$ checks coexistence, both matrix identities, and Eq.~\eqref{eq:sm_leak_L} at $x=0.7$. The two mergers lead to $C_8$.

\subsection{Merging of minima and width of the two-step region}
\label{subsec:sm_unfolding}
\label{subsec:sm_crescent}

Near $C_8$ the local eighth-order expansion of $V(x)$~\cite{zhu} ($\alpha_8>0$, $V(0)=0$) describes both mergers. Writing $V(x)-V_{\min}=\alpha_8(u-x_1^2)^2(u-x_2^2)^2$ for degenerate minima $\pm x_1,\pm x_2$ ($0<x_1<x_2$) and matching powers of $u=x^2$ gives
\begin{equation}
x_1^2 + x_2^2 = -\frac{\alpha_6}{2\alpha_8}, \qquad
x_1^2 x_2^2 = \frac{\alpha_4}{2\alpha_8} - \frac{\alpha_6^2}{8\alpha_8^2}, \qquad
\alpha_2 = -2\alpha_8 x_1^2 x_2^2(x_1^2+x_2^2), \qquad
\frac{\alpha_6^2}{4\alpha_8} < \alpha_4 < \frac{3\alpha_6^2}{8\alpha_8},
\label{eq:sm_landau_coex}
\end{equation}
where the coexistence window for fixed $\alpha_6<0$ follows from $0<x_1^2 x_2^2<(x_1^2+x_2^2)^2/4$.

The lower edge has $x_1=0$ and the upper edge $x_1=x_2$. Both mergers persist on the cut $\lambda_3=-0.90$, where the full BO potential and Eq.~\eqref{eq:sm_coex} locate $\mathrm A$, $\mathrm P$, and $\mathrm B$. From $\mathrm P$ to $\mathrm A$ the two inner wells merge at the origin. The $\mathrm{SP}_1$ interval $\Delta\gamma=\gamma_c'-\gamma_c$ shrinks to zero, but $\Delta n_\eta=n_2-n_1$ remains finite. Along the CEP toward $C_8$, $\alpha_4=\alpha_6^2/(4\alpha_8)$ to leading order. The outer wells reach the origin as $\alpha_6\uparrow0$.
From $\mathrm P$ to $\mathrm B$, the two minima on each side coalesce into a quartic minimum at $\pm x^*$. The density jump vanishes at $\gamma_*$ while $\gamma_*-\gamma_c$ remains finite. On the SP critical line approaching $C_8$, $x_1=x_2$ gives $\alpha_4=3\alpha_6^2/(8\alpha_8)$ to leading order. The two remaining minima merge at $x=0$ as $\alpha_6\uparrow0$.

Beyond $C_8$ ($\lambda_2<-1/2$, $\E_1>3$), the line $\lambda_3=1/4+\lambda_2/2$ has $\alpha_2=\alpha_4=0$ and $\alpha_6<0$ at $\gamma_c$, so $V(x)\simeq -|\alpha_6|x^6<0$ near $x=0$ and a deeper well already exists at $n>0$. Just below $\gamma_c$, a barrier at $x^4\sim\alpha_2/(3|\alpha_6|)$ separates the metastable origin from this well. It vanishes at $\gamma_c$. Both edges in Eq.~\eqref{eq:sm_landau_coex} obey $\alpha_4\propto\alpha_6^2$ and share slope $1/2$ at $C_8$.

The width of the crescent measures a separation in spin couplings. Within it the interval $\Delta\gamma=\gamma_c'-\gamma_c$ measures a separation in cavity coupling ($\gamma_*-\gamma_c$ at $r=1$). Near $C_8$ write $\zeta=-\lambda_2-1/2>0$ and fix $r=n_1/n_2\in[0,1]$. For $0<r\le1$, the constant term $a_0=36d[1+o(1)]=r^2n_2^4$ in Eq.~\eqref{eq:sm_coex} fixes the depth $d=-\varepsilon=O(n_2^4)$. The linear coefficient $a_1=-144\Delta\gamma[1+o(1)]+O(d)=-2r(1+r)n_2^3$ gives $\Delta\gamma\sim r(1+r)n_2^3/72$. At $r=0$, $D(d)=0$ forces $d=0$ for positive excitation energies and $a_1=0$ then requires $\Delta\gamma=0$ exactly.
The $n^2$ coefficient obeys $a_2=-4(2\lambda_3+\zeta)[1+o(1)]+O(n_2^3)=(1+4r+r^2)n_2^2$. Thus $2\lambda_3+\zeta=O(n_2^2)$, and $a_3=-4\zeta+O(n_2^2)=-2(1+r)n_2$ gives $n_2=2\zeta/(1+r)+O(\zeta^2)$. Substitution yields $2\lambda_3+\zeta=-[1+2r/(1+r)^2]\zeta^2+O(\zeta^3)$. The boundaries at $r=0,1$ are $\lambda_{3,\mathrm{CEP}}$ and $\lambda_{3,\mathrm{SP}}$. Denoting their separation by $W$ and the fractional distance from the CEP by $f=(\lambda_{3,\mathrm{CEP}}-\lambda_3)/W$, we obtain
\begin{equation}
\begin{aligned}
\lambda_{3,\mathrm{CEP}}(\zeta) &= -\frac{\zeta}{2} - \frac{\zeta^2}{2} + O(\zeta^3), \quad
\lambda_{3,\mathrm{SP}}(\zeta) = -\frac{\zeta}{2} - \frac{3\zeta^2}{4} + O(\zeta^3), \\
W &= \lambda_{3,\mathrm{CEP}} - \lambda_{3,\mathrm{SP}} = \frac{\zeta^2}{4} + O(\zeta^3), \quad
\Delta\gamma = \frac{f}{36}\zeta^3 + O(\zeta^4).
\end{aligned}
\label{eq:sm_width}
\end{equation}
At fixed $r$, $f=4r/(1+r)^2+O(\zeta)$, $n_{1,2}=(1\mp\sqrt{1-f})\zeta+O(\zeta^2)$, and $\Delta n_\eta=2\sqrt{1-f}\,\zeta+O(\zeta^2)$, with $\Delta\gamma=0$ at $f=0$ and $\Delta\gamma=\gamma_*-\gamma_c$ at $f=1$.

The crescent also closes at $(-5/4,-3/2)$ because $\E_3=0$ makes the zero-field states $\ket0$ and $\ket3$ degenerate at $(\E_1,\E_2)=(3,7)$ and $\gamma=1/2$. They mix only at third order in $x$, so the shifts $-x^2$ and $-3x^2/7$ combine with the cavity term $x^2$ to give $0$ and $4x^2/7$. The upper three eigenvalues have product $12x^2+O(x^4)$, and dividing the determinant $x^8$ by this product leaves a sextic minimum $V(x)=x^6/12+O(x^8)$ instead of an octic one.

On the CEP ($r=0$), $d=\Delta\gamma=0$ and Eq.~\eqref{eq:sm_coex} gives $\E_{1,\mathrm{CEP}}-3\sim(3\sqrt3/2)\sqrt{\E_3}$ and $n_2\sim\sqrt{3\E_3}$ as $\E_3\to0^+$. For fixed $0<r\le1$ both densities are positive. Near $(\E_1,\E_2,\E_3)=(3,7,0)$, $\gamma=\gamma_c+\Delta\gamma\to1/2$ and $n_2\to0$. To leading order $a_0,a_1,a_2,a_3$ are $21d(\E_3+d)$, $12d-84\E_3\Delta\gamma$, $3\E_3-48\Delta\gamma+10d$ and $-4(\E_1-3)/3+4d-40\Delta\gamma$, respectively.
The constraints $a_1<0$ and $a_2>0$ require, respectively, $d=O(\E_3\Delta\gamma)=o(\E_3)$ and $\Delta\gamma=O(\E_3)$, hence $d=O(\E_3^2)$. Now $r^2n_2^4=a_0\sim21\E_3d$ gives $n_2=O(\E_3^{3/4})$. The small coefficients $a_2=O(\E_3^{3/2})$ and $a_1=O(\E_3^{9/4})$ require cancellation of the leading terms, $48\Delta\gamma\sim3\E_3$ and $12d\sim84\E_3\Delta\gamma$. Substitution in $a_0$ and $a_3=-2(1+r)n_2$ yields
\begin{equation}
\frac{\Delta\gamma}{\E_3} \to \frac{1}{16}, \qquad
\frac{-\varepsilon}{\E_3^2} \to \frac{7}{16}, \qquad
\frac{n_2}{\E_3^{3/4}} \to \left(\frac{147}{16r^2}\right)^{1/4}, \qquad
\frac{\E_1-3}{n_2} \to \frac{3}{2}(1+r).
\label{eq:sm_e3_close}
\end{equation}
The jump $(1-r)n_2$ therefore vanishes as $\E_3^{3/4}$ for fixed $0<r<1$, while at $r=1$ the densities coincide but the transitions remain separated by $\gamma_*-\gamma_c\sim\E_3/16$. Table~\ref{tab:sm_asymp} checks both limits.

\subsection{Independent control of Landau coefficients and location of phase boundaries}
\label{subsec:sm_jacobian}
\label{subsec:sm_num12}

Because $\lambda_2$ and $\lambda_3$ shift several gaps together, verifying independent control over $(\alpha_2,\alpha_4,\alpha_6)$ requires their first variations about $C_8$. Differentiating Eq.~\eqref{eq:sm_landau_coeffs} gives $\delta\alpha_2=-4\delta\gamma+\delta\E_1/3$, $\delta\alpha_4=(3\delta\E_2-4\delta\E_1)/36$, and $36\delta\alpha_6=\delta\E_1/3-\delta\E_2+\delta\E_3$.
Using $\delta\E_1=-4\delta\lambda_2+2\delta\lambda_3$, $\delta\E_2=-4\delta\lambda_2$, and $\delta\E_3=2\delta\lambda_3$ gives the control Jacobian $\mathcal J$,
\begin{equation}
\mathcal{J} = \left.\frac{\partial(\alpha_2,\alpha_4,\alpha_6)}{\partial(\gamma,\lambda_2,\lambda_3)}\right|_{C_8}
= \begin{pmatrix}
-4 & -4/3 & 2/3 \\
0 & 1/9 & -2/9 \\
0 & 2/27 & 2/27
\end{pmatrix},
\qquad
\det\mathcal{J} = -\frac{8}{81} \neq 0.
\label{eq:sm_jacobian}
\end{equation}
The nonzero determinant means any small change in $(\alpha_2,\alpha_4,\alpha_6)$ near $C_8$ can be realized by a unique nearby change in $(\gamma,\lambda_2,\lambda_3)$. The excitation gaps and $\alpha_8$ remain positive. Together with large-field confinement (Sec.~\ref{subsec:sm_factor}), this yields the full local parity-preserving unfolding. Perturbations that break parity also introduce odd powers.

Near either tip a scan can miss a transition or follow a metastable well. The determinant distinguishes both cases. At $\gamma_c$ a negative minimum of $H_0(n)/n^2$ in Eq.~\eqref{eq:sm_H0}, continued to $n=0$, signals a direct jump. At $\gamma_c'<\gamma_c$ the minimum of $H_0(n)/n$ at positive density reaches zero. For a positive minimum of the bracket we instead solve Eq.~\eqref{eq:sm_coex} above threshold. The CEP follows analytically and the SP critical boundary follows by continuation of the fourfold root.
For scans of the limiting $n_\eta$, the candidates are $n=\varepsilon=0$ and the positive roots of $H_\varepsilon=\partial_nH_\varepsilon=0$ with $\varepsilon\le0$. A minimum requires $H_\varepsilon\ge0$ at zero and every positive stationary point. Each route from $\mathrm P$ through $\mathrm A$ or $\mathrm B$ to $C_8$ uses 21 four-level potential profiles. The scans in Table~\ref{tab:sm_apb} use 323, 644 and 644 points, respectively, checked on a 5,001-point field grid.

\begin{table}[htbp]
\centering
\caption{Dimensionless couplings, excitation energy $\mathcal{E}_1$, normal-phase threshold $\gamma_c$, coexistence or intra-superradiant critical coupling ($\gamma_c'$ or $\gamma_*$), and coexisting equilibrium photon densities $n_1,n_2$ (all dimensionless) at points $\mathrm{A}$, $\mathrm{P}$, and $\mathrm{B}$ along $\mathcal{E}_3=1.2$ ($\lambda_3=-0.90$). Point $\mathrm{P}$ lies at the midpoint in $\lambda_2$ between $\mathrm{A}$ and $\mathrm{B}$ ($r=n_1/n_2\simeq 0.122$).}
\label{tab:sm_apb}
\begin{tabular}{crrrrrr}\toprule
Point & $\lambda_2$ & $\mathcal{E}_1$ & $\gamma_c$ & $\gamma_c'$ or $\gamma_*$ & $n_1$ & $n_2$\\\midrule
A & $-1.40000000$ & 4.80000000 & 0.63245553 & 0.63245553 & 0 & 1.20000\\
P & $-1.33648619$ & 4.54594476 & 0.61549064 & 0.61741563 & 0.11702 & 0.96045\\
B & $-1.27297238$ & 4.29188952 & 0.59804470 & 0.60183936 & 0.47477 & 0.47477\\\bottomrule
\end{tabular}
\end{table}

Resolving the nearly tangent boundaries requires high precision. We solve the rescaled coexistence equations at 81 values each of $\zeta$ and $\E_3^{1/4}$ across $[10^{-8},10^{-1}]$. The boundaries approach their common tangent more slowly than $W/\zeta^2\to 1/4$ (Table~\ref{tab:sm_asymp}), and all entries are identical at 95 and 130 digits. Full eight-dimensional diagonalization independently confirms the well positions and depths.

\begin{table}[htbp]
\centering
\caption{Convergence to the two ends of the crescent. Each entry is the indicated ratio divided by its limiting value minus one. The column headings give $\zeta$ in the first four rows and $\E_3^{1/4}$ in the last two. At $r=1$, $\Delta\gamma=\gamma_*-\gamma_c$.}
\label{tab:sm_asymp}
\begin{tabular}{lcrrr}\toprule
& & \multicolumn{3}{c}{Signed relative deviation at $\zeta$ or $\E_3^{1/4}$}\\\cmidrule(lr){3-5}
Ratio & Limit & $10^{-1}$ & $10^{-4}$ & $10^{-8}$\\\midrule
$-\lambda_{3,\rm CEP}/\zeta$ & $1/2$ & $9.72\times10^{-2}$ & $1.00\times10^{-4}$ & $1.00\times10^{-8}$\\
$-\lambda_{3,\rm SP}/\zeta$ & $1/2$ & $1.47\times10^{-1}$ & $1.50\times10^{-4}$ & $1.50\times10^{-8}$\\
$W/\zeta^2$ & $1/4$ & $2.43\times10^{-3}$ & $2.22\times10^{-9}$ & $2.22\times10^{-17}$\\
$\Delta\gamma/(f\zeta^3)$, $f=1/2$ & $1/36$ & $-2.07\times10^{-1}$ & $-2.50\times10^{-4}$ & $-2.50\times10^{-8}$\\
$\Delta\gamma/\E_3$, $r=1/2$ & $1/16$ & $-5.39\times10^{-2}$ & $-6.57\times10^{-8}$ & $-6.57\times10^{-16}$\\
$\Delta\gamma/\E_3$, $r=1$ & $1/16$ & $-5.03\times10^{-2}$ & $-6.06\times10^{-8}$ & $-6.06\times10^{-16}$\\
\bottomrule
\end{tabular}
\end{table}

\section{Critical scaling and quantum tunneling at finite \texorpdfstring{$\eta$}{eta}}
\label{sec:sm_scaling}

\subsection{Wave-packet width, low-energy spectrum, and scaling functions}
\label{subsec:sm_bo_scale}
\label{subsec:sm_scal_func}

At finite $\eta$ the kinetic term differentiates both field amplitudes $\psi_j(x)$ and spin states in $\Psi(x)=\sum_j\psi_j(x)\ket{\chi_j(x)}$. For real orthonormal eigenstates of $\hat h_{\rm mat}$ with energies $\varepsilon_j(x)$ and $\ket{\chi_0}=g$, $\hat p=-i\partial_x$ adds $-(\gamma^2/\eta)(2\langle\chi_i|\chi_j'\rangle\partial_x+\langle\chi_i|\chi_j''\rangle)$ in cavity units~\cite{malhado}.
Normalization gives $\langle\chi_0|\chi_0'\rangle=0$ and $\langle\chi_0|\chi_0''\rangle=-\|\chi_0'\|^2$. For a packet of width $\ell\ll1$ the diagonal shift is $O(\eta^{-1})$. Off-diagonal couplings of order $1/(\eta\ell)$ across the $O(\eta)$ spin gap give $O(\eta^{-3}\ell^{-2})$. Only the ground branch needs to be isolated.

Dropping the zero-field energy of $\ket0$ and $-\wc/2$ gives the leading projection $\hat H_{\rm BO}$. At $C_8$ the restoring potential starts at $x^8/36$; nearby, lower powers compete with it:
\[
\frac{\hat H_{\rm BO}}{\wc}=-\frac{\gamma^2}{\eta}\partial_x^2+\eta V(x),\qquad
V(x)=\alpha_2 x^2+\alpha_4 x^4+\alpha_6 x^6+\alpha_8 x^8+O(x^{10}).
\]
At $C_8$ narrowing the packet lowers its potential energy but steepens its gradients. The normalized ground state $\psi_0$ of $\hat H_{\rm BO}$ has energy $E$ given by
\[
\frac{E}{\wc}=\frac{\bra{\psi_0}\hat H_{\rm BO}\ket{\psi_0}}{\wc}
=\int\dd x\,\left[\frac{\gamma^2}{\eta}|\partial_x\psi_0(x)|^2+\eta V(x)|\psi_0(x)|^2\right].
\]
For width $\ell$, derivatives scale as $1/\ell$. Balancing $\gamma_c^2/(\eta\ell^2)\sim\eta\alpha_8\ell^8$ at $C_8$ gives $\ell^{10}\sim\gamma_c^2/(\alpha_8\eta^2)$, hence $\ell\sim\eta^{-1/5}$ and an energy scale $\wc\eta^{-3/5}$. With $\tilde x=\eta^{1/5}x$ and $\partial_x=\eta^{1/5}\partial_{\tilde x}$,
\[
-\frac{\gamma^2}{\eta}\partial_x^2=-\eta^{-3/5}\gamma^2\partial_{\tilde x}^2,\qquad
\eta\alpha_{2k}x^{2k}=\alpha_{2k}\eta^{1-2k/5}\tilde x^{2k}=\eta^{-3/5}\bigl(\alpha_{2k}\eta^{(8-2k)/5}\bigr)\tilde x^{2k},\quad k=1,2,3,4.
\]
Lower powers compete with the octic term for rescaled coefficients of order unity. Defining $\tilde{\alpha}_2=\alpha_2\eta^{6/5}$, $\tilde{\alpha}_4=\alpha_4\eta^{4/5}$ and $\tilde{\alpha}_6=\alpha_6\eta^{2/5}$ gives
\begin{equation}
\frac{\hat H_{\rm BO}}{\wc}=\eta^{-3/5}\bigl[-\gamma^2\partial_{\tilde x}^2+\alpha_8\tilde x^8+\tilde{\alpha}_6\tilde x^6+\tilde{\alpha}_4\tilde x^4+\tilde{\alpha}_2\tilde x^2+O(\eta^{-2/5})\bigr].
\label{eq:sm_HBO}
\end{equation}
At fixed $\tilde{\alpha}_2,\tilde{\alpha}_4,\tilde{\alpha}_6$, $\alpha_2,\alpha_4,\alpha_6$ vanish as $\eta\to\infty$. By Eq.~\eqref{eq:sm_jacobian}, $\gamma\to1/2$ and $\alpha_8\to1/36$. At $C_8$ the first omitted term is $-\eta^{-2/5}\tilde x^{10}/54$ at fixed $\tilde x$. The diagonal BO correction $(\gamma^2/\eta)\|\chi_0'(0)\|^2$ in cavity units shifts all levels equally at this order. Its quadratic $x$ dependence enters at relative order $\eta^{-4/5}$.

Conservation of probability~\cite{su} under $\dd x=\eta^{-1/5}\dd\tilde x$ gives $\psi_0(x)=\eta^{1/10}\tilde\psi_0(\tilde x)$. The rescaled wave function obeys
\[
\bigl[-\gamma^2\partial_{\tilde x}^2+\eta^{8/5}V(\eta^{-1/5}\tilde x)\bigr]\tilde\psi_0(\tilde x)=\frac{\eta^{3/5}E}{\wc}\,\tilde\psi_0(\tilde x).
\]
By Eq.~\eqref{eq:sm_HBO}, $\eta^{8/5}V(\eta^{-1/5}\tilde x)\to\tilde x^8/36+\tilde{\alpha}_6\tilde x^6+\tilde{\alpha}_4\tilde x^4+\tilde{\alpha}_2\tilde x^2$. This fixes $\tilde\psi_0$ and the gaps in units of $\wc\eta^{-3/5}$.
Both quadratures enter the photon number. In their matrix elements the two factors $\eta^{1/10}$ cancel $\eta^{-1/5}$ from $\dd x$, leaving only operator powers of $\eta$:
\[
\begin{aligned}
\bra{\psi_0}\hat x^{2k}\ket{\psi_0}
&=\int\dd x\,\psi_0^*(x)\,x^{2k}\psi_0(x)
=\eta^{-2k/5}\int\dd\tilde x\,\tilde\psi_0^*(\tilde x)\,\tilde x^{2k}\tilde\psi_0(\tilde x),\\
\bra{\psi_0}\hat p^{2k}\ket{\psi_0}
&=\int\dd x\,\psi_0^*(x)(-i\partial_x)^{2k}\psi_0(x)
=\eta^{2k/5}\int\dd\tilde x\,\tilde\psi_0^*(\tilde x)(-i\partial_{\tilde x})^{2k}\tilde\psi_0(\tilde x).
\end{aligned}
\]
Substituting the $k=1$ moments into Eq.~\eqref{n} and integrating the momentum term by parts gives
\[
\bra{\psi_0}\hat n\ket{\psi_0}
=\frac{\eta^{3/5}}{4\gamma^2}\int\dd\tilde x\,\tilde x^2|\tilde\psi_0(\tilde x)|^2
+\gamma^2\eta^{-3/5}\int\dd\tilde x\,|\partial_{\tilde x}\tilde\psi_0(\tilde x)|^2-\frac12 .
\]
Both integrals stay finite. Despite the narrowing packet, the position term grows as $\eta^{3/5}$ because Eq.~\eqref{n} weights its variance by $\eta$. The momentum term falls as $\eta^{-3/5}$.

For a single minimum $V(x)\sim\alpha_{2m}x^{2m}$ at the origin ($m\ge2$, $\alpha_{2m}>0$), energy balance gives $\ell$ and $s_m$,
\[
\frac{\gamma_c^2}{\eta\ell^2}=\eta\alpha_{2m}\ell^{2m},\qquad
\ell=\left(\frac{\gamma_c^2}{\alpha_{2m}}\right)^{1/(2m+2)}\eta^{-1/(m+1)},\qquad
\frac{1}{\eta\ell^2}\propto\eta^{-s_m},\quad s_m=1-\frac{2}{m+1}=\frac{m-1}{m+1}.
\]
The energy scale $\wc\gamma_c^2/(\eta\ell^2)$ sets the low-lying gaps $\Delta_j$. In Eq.~\eqref{n} position and momentum contribute $\eta\ell^2\propto\eta^{s_m}$ and $(\eta\ell^2)^{-1}\propto\eta^{-s_m}$, respectively. Their products are $O(1)$ and the squared momentum term is $O(\eta^{-2s_m})$. The constant drops out, so fluctuations of the squared displacement dominate:
\[
\operatorname{Var}(\hat n)=\frac{\eta^2}{16\gamma_c^4}\left(\av{\hat x^4}-\av{\hat x^2}^2\right)+O(1),\qquad
\av{\hat x^4}-\av{\hat x^2}^2\propto\ell^4.
\]
Since $\eta^2\ell^4\propto\eta^{2-4/(m+1)}=\eta^{2s_m}$, the three critical laws are
\begin{equation}
\av{\hat n}\propto\eta^{s_m},\qquad \operatorname{Var}(\hat n)\propto\eta^{2s_m},\qquad \Delta_j/\wc\propto\eta^{-s_m}.\label{eq:sm_crit_obs}
\end{equation}
For $m=2$ the gap has the Rabi exponent~\cite{hpp}. Table~\ref{tab:sm_thresh} gives couplings for $m=2,3,4$ at $C_4,C_6,C_8$. The gap probed by photon fluctuations depends on parity $\hat\Pi=(-1)^{\hat n}\prod_{i=1}^3\hat\sigma_i^z$. Since $\ket0$ has spin parity $-1$, the continuous real ground branch transforms as $\psi(x)\mapsto-\psi(-x)$. The photon number preserves parity. At an origin-centered minimum it connects the even ground state to the next even spatial level in $\Pi=-1$, with gap $\Delta_s=\Delta_2$.

At fixed spin couplings, varying $\gamma$ changes only $\alpha_2$ in Eq.~\eqref{eq:sm_landau_coeffs}. The quadratic energy competes with confinement across the packet. For $\delta=(\gamma-\gamma_c)/\gamma_c$, $\alpha_2=[(1+\delta)^{-2}-1]/(4\gamma_c^2)=-\delta/(2\gamma_c^2)+O(\delta^2)$. In terms of $\tilde x=\eta^{1/(m+1)}x$, its energy in cavity units is
\[
\eta\alpha_2 x^2=\alpha_2\eta^{1-2/(m+1)}\tilde x^2
=\eta^{-s_m}\bigl(\alpha_2\eta^{2s_m}\bigr)\tilde x^2.
\]
It competes with the critical energy at $|\delta|\sim\eta^{-2s_m}$, giving $\eta^{-2/3}$~\cite{liu}, $\eta^{-1}$, and $\eta^{-6/5}$ at $C_4$, $C_6$, and $C_8$, respectively. At fixed $\mu=\delta\eta^{2s_m}$, $\alpha_2\eta^{2s_m}\to-\mu/(2\gamma_c^2)$. In units of $\wc\eta^{-s_m}$ the limiting operator is $-\gamma_c^2\partial_{\tilde x}^2+\alpha_{2m}\tilde x^{2m}-\mu\tilde x^2/(2\gamma_c^2)$. Its ordered eigenvalues $e_j(\mu)$ and ground-state averages $\av{\cdot}_\mu$ determine the photon scaling function $\mathcal N_m$ and the limits
\begin{equation}
\lim_{\eta\to\infty}\eta^{-s_m}\av{\hat{n}} = \mathcal{N}_m(\mu) = \frac{\av{\hat{\tilde{x}}^2}_\mu}{4\gamma_c^2}, \quad
\lim_{\eta\to\infty}\eta^{-2s_m}\operatorname{Var}(\hat{n}) = \frac{\av{\hat{\tilde{x}}^4}_\mu-\av{\hat{\tilde{x}}^2}_\mu^2}{16\gamma_c^4}, \quad
\lim_{\eta\to\infty}\eta^{s_m}\frac{\Delta_j}{\wc} = e_j(\mu)-e_0(\mu).
\label{eq:sm_Nm}
\end{equation}
At $|\delta|\ll\eta^{-2s_m}$ the quadratic term is negligible. Exact diagonalization (ED) at $\eta=2^{16}$ approaches the $\mu=0$ limits (Table~\ref{tab:sm_thresh}). The constant in Eq.~\eqref{n} shifts the scaled mean by $-\eta^{-s_m}/2$ but cancels from the variance.

On the superradiant side ($\eta^{-2s_m}\ll\delta\ll1$), the limiting potential has minima at $\pm\tilde x_{\min}$ satisfying $2m\alpha_{2m}\tilde x_{\min}^{2m-2}=\mu/\gamma_c^2$. The curvature $2(m-1)\mu/\gamma_c^2$ gives a local width $O(\mu^{-1/4})\ll\tilde x_{\min}$. Thus $\av{\hat{\tilde{x}}^2}_\mu\sim\tilde x_{\min}^2$ and $\mathcal N_m(\mu)\propto\mu^{1/(m-1)}$. As $\delta\to0^+$ with $\mu\to\infty$, the powers of $\eta$ cancel by $s_m-1+2s_m/(m-1)=0$, giving the photon density
\[
n_\eta=\frac{\av{\hat n}}{\eta}\sim\eta^{s_m-1}\mathcal N_m(\mu)
\propto\eta^{s_m-1}\bigl(\delta\eta^{2s_m}\bigr)^{1/(m-1)}=\delta^{1/(m-1)}.
\]

\begin{table}[htbp]
\centering
\caption{Critical values at $\mu=0$ from Eq.~\eqref{eq:sm_Nm} and ED at $\eta=2^{16}$ (parentheses). The last columns give $\eta^{-s_m}\langle\hat n\rangle$, $\eta^{-2s_m}\operatorname{Var}(\hat n)$ and $\eta^{s_m}\Delta_s/\wc$ with $\Delta_s$ set by $e_2(0)-e_0(0)$.}
\label{tab:sm_thresh}
\begin{tabular}{ccccccc}\toprule
Point & $(\lambda_2,\lambda_3)$ & $\gamma_c^2$ & $\alpha_{2m}$ & Mean & Variance & Gap\\\midrule
$C_4$ & $(0,0)$ & $1/12$ & $3$ & 0.32892 (0.31672) & 0.18358 (0.18357) & 1.75974 (1.75920)\\
$C_6$ & $(0,1/4)$ & $1/8$ & $32/21$ & 0.32958 (0.32809) & 0.17101 (0.17152) & 1.85180 (1.84896)\\
$C_8$ & $(-1/2,0)$ & $1/4$ & $1/36$ & 0.43005 (0.43114) & 0.27989 (0.28231) & 1.45297 (1.44671)\\\bottomrule
\end{tabular}
\end{table}

\subsection{Tunneling between the central and outer wells on the CEP line}
\label{subsec:sm_cep_scale}

On the CEP the quartic central well and harmonic outer wells have equal depths but unequal zero-point energies. Their separation shrinks toward $C_8$. For $r=0$, $\zeta=-\lambda_2-1/2>0$ and $x=O(\sqrt\zeta)$, Sec.~\ref{subsec:sm_crescent} gives $V(x)=x^4(x^2-2\zeta)^2/36+O(\zeta^5)$. Thus $\alpha_2=0$, $\alpha_4=\zeta^2/9+O(\zeta^3)$ and $\alpha_6=-\zeta/9+O(\zeta^2)$, with outer minima at $\pm x_2$, $x_2\simeq\sqrt{2\zeta}$.
The ratio $x_2^2/\ell^2$ scales with $\tilde\zeta=\zeta\eta^{2/5}$. One packet spans the three wells for $\tilde\zeta\ll1$, whereas separate packets overlap weakly for $\tilde\zeta\gg1$. At fixed $\tilde\zeta$, Eq.~\eqref{eq:sm_HBO} gives $\tilde\alpha_4\to\tilde\zeta^2/9$ and $\tilde\alpha_6\to-\tilde\zeta/9$. For fixed $0<f<1$ inside the crescent, Eq.~\eqref{eq:sm_width} then gives a classical spacing $\Delta\gamma\simeq f\zeta^3/36\sim\eta^{-6/5}$. On the CEP itself $f=0$ and $\Delta\gamma=0$. The finite-$\eta$ shift there comes from zero-point energies and tunneling.

\begin{figure}[htbp]
\centering
\includegraphics[width=0.82\linewidth]{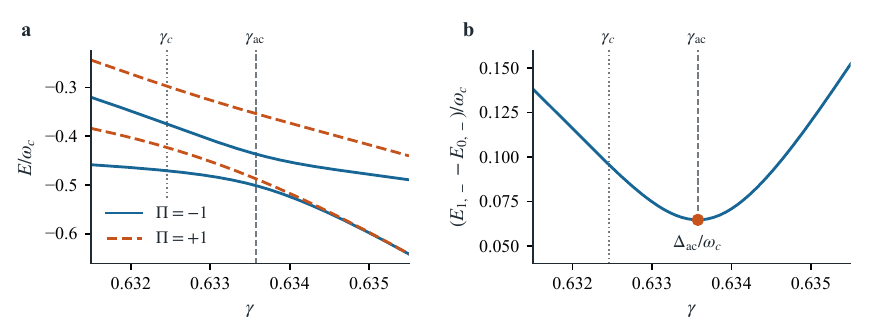}
\caption{Parity selection at $\mathrm{A}$ ($\lambda_2=-1.4$, $\lambda_3=-0.90$, $\eta=24$). (a) The two lowest energies in each sector of Eq.~\eqref{eq:sm_H}, measured from the zero-field spin energy of $\ket0$ in units of $\wc$. Solid and dashed curves correspond to $\Pi=-1$ and $+1$, respectively. (b) The gap $(E_{1,-}-E_{0,-})/\wc$ reaches its minimum $\Delta_{\mathrm{ac}}/\wc$ at the marker. The dotted and dashed vertical lines denote $\gamma_c$ and $\gamma_{\rm ac}$.}
\label{fig:smparity}
\end{figure}

Only the symmetric outer combination mixes with the even central state. Both have $\Pi=-1$ (Sec.~\ref{subsec:sm_bo_scale}); the antisymmetric one has $\Pi=+1$. Ordering energies $E_{j,\pm}$ from $j=0$ within each parity gives the avoided-crossing gap $E_{1,-}-E_{0,-}$. At $\mathrm A$ and $\eta=24$ this gap reaches $\Delta_{\rm ac}=0.064696\wc$ at $\gamma_{\rm ac}=0.633576$. The smaller splitting $E_{0,+}-E_{0,-}=0.013934\wc$ connects opposite parities [Fig.~\ref{fig:smparity}].

For fixed $\tilde{\zeta}$ and $\mu=\delta\eta^{6/5}$ we have $\tilde{\alpha}_2\to-2\mu$. Let $\varphi_j$ and $e_j(\tilde{\zeta},\mu)$ denote the normalized eigenfunctions and ordered energies. The minimum gap $f_\Delta$ between even spatial wave functions occurs at $\mu_*=\operatorname*{arg\,min}_\mu(e_2-e_0)$, where Hellmann--Feynman gives equal expectations of $\hat{\tilde{x}}^2$. The shift $\delta\gamma_*=\gamma_{\rm ac}-\gamma_c$ follows from $\gamma_c\to1/2$,
\begin{equation}
\begin{gathered}
\left[-\frac{1}{4}\partial_{\tilde{x}}^2+\frac{1}{36}\tilde{x}^4(\tilde{x}^2-2\tilde{\zeta})^2-2\mu\tilde{x}^2\right]\varphi_j = e_j\varphi_j, \qquad
\frac{\Delta_{\mathrm{ac}}}{\wc} = \eta^{-3/5}\bigl[f_\Delta(\tilde{\zeta})+o(1)\bigr], \\
f_\Delta(\tilde{\zeta}) = \min_\mu\bigl[e_2(\tilde{\zeta},\mu)-e_0(\tilde{\zeta},\mu)\bigr], \qquad
\eta^{6/5}\delta\gamma_* = \eta^{6/5}(\gamma_{\mathrm{ac}}-\gamma_c) \to f_\gamma(\tilde{\zeta})=\frac{\mu_*}{2}.
\end{gathered}
\label{eq:sm_cep_law}
\end{equation}
Equation~\eqref{eq:sm_cep_law} takes $\eta\to\infty$ at fixed finite $\tilde\zeta$, so $\zeta\sim\eta^{-2/5}$ and tunneling competes with zero-point energies of order $\wc\eta^{-3/5}$. For large $\tilde\zeta$ within this limit, the semiclassical action~\cite{garg} is $(\eta/\gamma_c)\int_0^{x_2}\sqrt V\,\dd x\simeq(\eta/3)\int_0^{\sqrt{2\zeta}}x^2(2\zeta-x^2)\,\dd x=(8\sqrt2/45)\tilde\zeta^{5/2}$. Hence $\ln f_\Delta\sim-(8\sqrt2/45)\tilde\zeta^{5/2}$.
At fixed $\zeta>0$, the outer harmonic zero-point energy $\gamma_c\sqrt{V''(x_2)/2}$ stays finite in cavity units as $\eta\to\infty$. The central energy falls as $\eta^{-1/3}$. A bias $\eta x_2^2\delta\gamma_*/(2\gamma_c^3)$ compensates the difference, so $\delta\gamma_*\propto\eta^{-1}$ even as the tunneling gap closes exponentially.

\subsection{Photon fluctuations at the displaced critical minimum \texorpdfstring{$B$}{B}}
\label{subsec:sm_pointB}

At $\mathrm B$ two wells merge on each side of the origin. Varying $\gamma$ alone tilts the quartic well by $-x^*\delta\gamma(x-x^*)/\gamma_*^3$. To tune curvature without this bias we fix $\lambda_3=-0.90$ and vary $(\lambda_2,\gamma)$ along the continuation of Eq.~\eqref{eq:sm_coex}. There $H_\varepsilon(n)=[(x^2-x_0^2)^2-D_p]^2/(4\gamma^2)^4$ with $x^2=4\gamma^2 n$. On the coexistence side $x_0^2=(x_1^2+x_2^2)/2$ and $D_p=(x_2^2-x_1^2)^2/4>0$. At $\mathrm B$, $x_0=x^*$ and $D_p=0$. Beyond the merger $D_p<0$ and the continued $\varepsilon$ lies below $\min_x V$.
In $H_\varepsilon(n)=D_+(x)[V(x)-\varepsilon]$, $D_+(x)>0$ is the smooth product of the upper three eigenvalues of $\hat h_{\mathrm{mat}}(x)+[x^2/(4\gamma^2)-\varepsilon]\hat{\mathbb I}$. Dividing by $D_+(x)$ and expanding in $\delta x=x-x_0$ fixes the quartic coefficient $C$, length $\ell_B$, scaled displacement $\tilde{x}_B$ and scaled curvature parameter $\mu_B$:
\begin{equation}
\begin{aligned}
V(x)-V(x_0) &= C\left[(\delta x)^4-\frac{D_p}{2x_0^2}(\delta x)^2\right] + O\bigl(D_p^2|\delta x|+|D_p||\delta x|^3+|\delta x|^5\bigr), \\
C &= \frac{16x_0^4}{(4\gamma^2)^4 D_+(x_0)} > 0, \quad
\ell_B = \left(\frac{\gamma^2}{C}\right)^{1/6}\eta^{-1/3}, \quad
\tilde{x}_B = \frac{\delta x}{\ell_B}, \quad
\mu_B = -\frac{D_p}{2x_0^2\ell_B^2},
\end{aligned}
\label{eq:sm_B_defs}
\end{equation}
At $\mathrm B$, $C=0.03323768$ and $x^*=0.82937976$.
In units of $\wc\gamma^2/(\eta\ell_B^2)$, the local Hamiltonian near $x_0$ reduces to the quartic oscillator $-\partial_{\tilde x_B}^2+\tilde{x}_B^4+\mu_B \tilde{x}_B^2$. Here $e_j(\mu_B)$ are the ordered eigenvalues of this local operator and $\operatorname{Var}(\hat{\tilde{x}}_B)$ is its ground-state variance.

At the origin photon fluctuations begin with a quadratic displacement. Near a displaced minimum, $\hat x^2=x_0^2\hat{\mathbb I}+2x_0\ell_B\hat{\tilde{x}}_B+O(\ell_B^2)$ has a linear fluctuation. Thus $\operatorname{Var}(\hat n)\propto\eta^2\ell_B^2\propto\eta^{4/3}$. The factor $x_0^2$ cancels against the mean in the Fano factor $F=\operatorname{Var}(\hat n)/\av{\hat n}\simeq(\eta\ell_B^2/\gamma^2)\operatorname{Var}(\hat{\tilde{x}}_B)$.
The linear term couples levels $0$ and $1$ of opposite local parity. Reflection exchanges the wells near $\pm x^*$. Each local level gives a doublet of opposite total parities. Since $[\hat n,\hat\Pi]=0$, photon-number fluctuations couple states of equal total parity in successive doublets. Their gap is $\Delta_s/\wc\simeq[\gamma^2/(\eta\ell_B^2)]\Delta_B$ with $\Delta_B=e_1(\mu_B)-e_0(\mu_B)$. Its scale cancels that in $F$, leaving $F\Delta_s/\wc\simeq\operatorname{Var}(\hat{\tilde{x}}_B)\Delta_B$.
At $\mathrm{B}$ ($\mu_B=0$), diagonalizing $-\partial_{\tilde x_B}^2+\tilde{x}_B^4$ gives $\operatorname{Var}(\hat{\tilde{x}}_B)=0.36202265$ and $\Delta_B=2.73931094$, yielding the universal product $F\Delta_s/\wc\to0.9916926$.
In the single-well harmonic limit $\mu_B\gg 1$, $\operatorname{Var}(\hat{\tilde{x}}_B)\sim 1/(2\sqrt{\mu_B})$ and $\Delta_B\sim 2\sqrt{\mu_B}$ drive $F\Delta_s/\wc\to 1$ with $O(\mu_B^{-3/2})$ corrections.

\subsection{Basis truncation and extraction of the scaling exponents}
\label{subsec:sm_num3}

The critical variance of $\hat a+\hat a^\dagger$ grows as $\eta^{s_m}$, requiring larger Fock bases at large $\eta$. We use the squeezed mode $\hat a=\cosh r_s\,\hat c+\sinh r_s\,\hat c^\dagger$ with $e^{2r_s}\propto\eta^{s_m}$ and retain $N_{\rm osc}$ oscillator states. Squeezing preserves total parity $-(-1)^{k+\beta}$ for $k$ excitations of $\hat c$ and $\beta$ spin excitations.
We construct $\hat{n}=\cosh(2r_s)\hat{c}^\dagger\hat{c}+\sinh^2 r_s\hat{\mathbb I}+\frac{1}{2}\sinh(2r_s)(\hat{c}^2+\hat{c}^{\dagger 2})$ before truncating to $0\le k<N_{\mathrm{osc}}$, diagonalize each parity block separately, and compute the variance in the normalized ground state $\psi_0$ as $\|(\hat{n}-\av{\hat{n}}\hat{\mathbb I})\psi_0\|^2$.
For Fig.~\ref{fig:smparity}, all eight spin states are retained in the bare basis over 161 equally spaced couplings in $[0.6315,0.6355]$, where increasing $N_{\mathrm{osc}}$ from $112$ to $144$ shifts all four levels by $<2\times 10^{-12}\wc$ and $\gamma_{\mathrm{ac}}$ by $<10^{-10}$.
We solve the three limiting problems in an oscillator basis of length $L$ with $\bra{k+1}\hat{\tilde{x}}\ket{k}=L\sqrt{(k+1)/2}$ and replace $\hat{\tilde{x}}$ by $\hat{\tilde{x}}_B$ at $\mathrm B$. We form powers through degree $2m$ in $N_{\rm osc}+2m$ states before projection. The lengths are $0.25,0.29,0.39$ at $C_4,C_6,C_8$, respectively, $0.39$ on the CEP line and $0.45$ at $\mathrm B$. Increasing $N_{\rm osc}$ from 100 to 160 leaves Tables~\ref{tab:sm_thresh} and \ref{tab:sm_cep} unchanged as displayed and changes $\operatorname{Var}(\hat{\tilde{x}}_B)\Delta_B$ on $\mu_B\in[-4,4]$ by $<2.4\times 10^{-11}$.

Threshold scans at $\eta=2^8,2^{10},2^{12},2^{14},2^{16}$ use $r_s=0.6+(s_m/2)\ln\eta$, where $N_{\mathrm{osc}}=280\to 352$ changes the variance and $\Delta_s$ relatively by $<5\times 10^{-11}$.
For a positive observable $Y$ at $M$ ratios $\eta_i$, let $L_i=\ln\eta_i-\overline{\ln\eta}$ and $Z_i=\ln Y(\eta_i)$, with bars denoting sample means. A linear fit gives the slope $\nu$ and its residual standard error $\sigma_\nu$,
\begin{equation}
\nu = \frac{\sum_{i=1}^{M}L_i(Z_i-\bar{Z})}{\sum_{i=1}^{M}L_i^2}, \qquad
\sigma_\nu^2 = \frac{\sum_{i=1}^{M}\bigl[Z_i-\bar{Z}-\nu L_i\bigr]^2}{(M-2)\sum_{i=1}^{M}L_i^2}.
\label{fit}
\end{equation}
For $C_4$, $C_6$, and $C_8$, the five-point slopes of $\av{\hat n}$ are $0.36924$, $0.51151$, and $0.60056$, shifting to $0.35414$, $0.50489$, and $0.59928$ on the three largest ratios. Positive-detuning scans at $\eta=2^{16}$ sample ten log-spaced $\delta\in[1.15\times 10^{-4},0.046]$ with $r_s=2.94$ and $N_{\mathrm{osc}}=3500\to 4700$ (relative change $<3\times 10^{-11}$).

CEP scans cover five $\eta\in[2^8,2^{16}]$ at 19 values $\tilde{\zeta}=0.2,0.3,\dots,2.0$ (95 pairs), setting $\lambda_2=-1/2-\tilde{\zeta}\eta^{-2/5}$ and obtaining $\lambda_3,\gamma_c$ from Eq.~\eqref{eq:sm_coex}. We locate the minimum of $E_{1,-}-E_{0,-}$ inside $0\le\gamma_c\mu\le 0.28$ via Hellmann--Feynman using $r_s=0.6+0.3\ln\eta$ and $N_{\mathrm{osc}}=256\to 384$ (relative changes $<3.4\times 10^{-9}$).
Table~\ref{tab:sm_cep} compares ED at $\eta=2^{16}$ with Eq.~\eqref{eq:sm_cep_law}.

\begin{table}[htbp]
\centering
\caption{Comparison between the limiting CEP scaling values from Eq.~\eqref{eq:sm_cep_law} and ED results at $\eta=2^{16}$ for three representative values of $\tilde{\zeta}=\zeta\eta^{2/5}$. All entries are dimensionless.}
\label{tab:sm_cep}
\begin{tabular}{ccccc}\toprule
$\tilde{\zeta}$ & $f_\Delta(\tilde{\zeta})$ & $\eta^{3/5}\Delta_{\mathrm{ac}}/\omega_c$ & $f_\gamma(\tilde{\zeta})$ & $\eta^{6/5}\delta\gamma_*$\\\midrule
0.2 & 1.04087 & 1.03471 & 0.16794 & 0.16659\\
1.0 & 0.82821 & 0.82323 & 0.09401 & 0.09358\\
2.0 & 0.52329 & 0.52808 & 0.06469 & 0.06349\\\bottomrule
\end{tabular}
\end{table}

A common scaled separation requires the gap and shift to share the horizontal exponent $y_\zeta$. For the 95 pairs we vary $y_\zeta\in[0.32,0.49]$ in $\zeta\eta^{y_\zeta}$. For each $Y\in\{\Delta_{\mathrm{ac}}/\wc,\delta\gamma_*\}$, we use shape-preserving piecewise cubic Hermite interpolation at 120 common log-spaced points. With $H_{ik}$ the logarithm of this value at ratio $i$ and point $k$, the vertical exponent $y_Y$ minimizes the scatter $E_Y$ across ratios,
\begin{equation}
y_Y(y_\zeta) = -\frac{\sum_{i,k}L_i H_{ik}}{120\sum_i L_i^2}, \qquad
E_Y(y_\zeta) = \frac{1}{120}\sum_k\operatorname{Var}_i\bigl[H_{ik}+y_Y(y_\zeta)L_i\bigr].
\label{eq:sm_collapse}
\end{equation}
Let $y_\Delta$ and $y_\gamma$ denote the exponents of the gap and the shift. Minimizing $\sum_Y E_Y(y_\zeta)/\min_{y_\zeta'}E_Y(y_\zeta')$ gives $(y_\zeta,y_\Delta,y_\gamma)=(0.41276,0.58866,1.18490)$. Omitting $\eta=256$ shifts all three estimates toward $(2/5,3/5,6/5)$, to $(0.40928,0.59200,1.18909)$.
Let $y_{(-i)}$ omit ratio $i$ and $\bar y_{(-)}$ average the five estimates. The sensitivities $\sigma_y=[\frac45\sum_{i=1}^5(y_{(-i)}-\bar y_{(-)})^2]^{1/2}$ are $(0.00422,0.00390,0.00498)$ for $(y_\zeta,y_\Delta,y_\gamma)$. The $\eta^{-2/5}$ correction in Eq.~\eqref{eq:sm_HBO} shifts the slopes even at converged $N_{\rm osc}$. We obtain $y_\zeta=0.40\pm0.04$, $y_\Delta=0.59\pm0.03$ and $y_\gamma=1.19\pm0.03$.

At $\mathrm B$ the displaced minima give $\av{\hat n}\propto\eta$, so the bare basis size grows linearly with $\eta$. Along $\lambda_3=-0.90$, bare-Fock scans over $\mu_B\in[-4,4]$ in steps of $0.5$ at $\eta=2^{12},2^{14},2^{16}$ (truncation $3\eta/2\to 2\eta$ leaving displayed digits unchanged) yield $F\Delta_s/\wc=0.98717$, $0.98990$, and $0.99098$ at $\mu_B=0$, approaching $0.9916926$.

\section{Open-System Model and Adiabatic Branches}
\label{sec:sm_open_model}

In a closed cavity the lowest branch controls the low-energy spectrum. Because its spin state varies with displacement, photon loss at rate $\kc>0$ can change branches. Collective relaxation at rate $\kr\ge0$ allows a return to the lowest branch. Equal complex emission amplitudes into one channel give $\Sm=\sum_{i=1}^3\hat\sigma_i^-$ and the cross terms $\hat\sigma_i^-\hat\rho\hat\sigma_j^+$ for $i\ne j$. Both $\Sm$ and $\hat a$ preserve $S=3/2$. Independent local decays transfer weight to $S=1/2$ even at equal rates. With $\D[\hat O]\hat\rho=\hat O\hat\rho\hat O^\dagger-\{\hat O^\dagger\hat O,\hat\rho\}/2$~\cite{lindblad}, the density operator obeys
\begin{equation}
\partial_t\hat\rho=-i[\hat H,\hat\rho]+\kc\D[\hat a]\hat\rho+\kr\D[\Sm]\hat\rho.\label{eq:sm_master}
\end{equation}
Photon loss damps both quadratures at rate $b=\kc/(2\wc)$ in time $\tau=\wc t$. On branch $j$, the $x$ drift is $p_s-bx$, where $p_s=2\gamma^2p/\eta$. The $p_s$ drift is $-x-2\gamma^2\varepsilon_j'(x)-bp_s$. At a fixed point $p_s=bx$, so damping adds $-b^2x$ to the restoring force. The condition $\Phi_{j,b}'=0$ involves $\Phi_{j,b}=(1+b^2)x^2/(4\gamma^2)+\varepsilon_j(x)$. On the lowest branch $\Phi_0\equiv\Phi_{0,b}$ reduces to $V$ at $b=0$ and has zero curvature at the origin for $\gamma_b=\sqrt{1+b^2}\,\gamma_c$.

We take $t\to\infty$ at fixed $\eta$ before the large-$\eta$ limit. The stationary state $\hat\rho_{\rm ss}$ determines $\av{\hat O}=\tr(\hat O\hat\rho_{\rm ss})$ and $n_{\rm ss}=\av{\hat n}$. In the Dicke basis $\chi_{j,\beta}=\langle\beta|\chi_j\rangle$. Projection of the position-diagonal spin matrix gives $w_j=\int\bra{\chi_j(x)}\hat\rho_{\rm ss}(x,x)\ket{\chi_j(x)}\,\dd x$. For $w_j>0$, $\bar n_j$ is the scalar photon mean in normalized block $j$ (Sec.~\ref{subsec:sm_loss_bounds}).
Transitions affect $\bar n_0$ even after projection. Suppressing them from the outset instead gives the scalar steady state $\hat\rho_0$ under cavity loss alone and its photon number $n_0=\tr(\hat n\hat\rho_0)$. At fixed $b>0$ the velocity relaxes while the critical restoring force vanishes. Its elimination~\cite{bocquet} gives a field distribution of width $\ell_{\rm d}\propto\eta^{-1/(2m)}$ on this branch.
\section{Cavity loss restricted to the ground branch}
\subsection{Wigner equation and separation of time scales}
In this section we derive the open-system critical scaling within the single-branch (scalar) approximation, extending the ordinary critical exponent $1/2$ obtained by Hwang, Rabl, and Plenio for a single open Rabi system~\cite{hwang} to higher-order critical points (note that their dissipator is twice our $\D[\hat{O}]\hat{\rho}=\hat{O}\hat{\rho}\hat{O}^{\dagger}-\frac{1}{2}\{\hat{O}^{\dagger}\hat{O},\hat{\rho}\}$, so their damping coefficient corresponds to $\kc/2$). Specifically, the single-branch (scalar) master equation evolves the ground-branch density operator $\hat{\rho}_0$ under $\hat{H}_0/\Omega=\gamma^2\hat{p}^2/\eta^2+V(\hat{x})$ and the jump $\hat{a}$ of Eq.~\eqref{n}, omitting all interbranch transitions. Define $p_s=2\gamma^2p/\eta$, $\epsilon=2\gamma^2/\eta$, $b=\kc/(2\wc)>0$, and $\tau=\wc t$. The normalized Wigner function of $\hat{\rho}_0$ and its position marginal are
\begin{equation}
 W_s=\frac{1}{2\pi\epsilon}\int\dd y\, e^{-ip_s y/\epsilon}\rho_0(x+y/2,x-y/2),\qquad P(x)=\int\dd p_s\,W_s=\rho_0(x,x).
\end{equation}
Left and right multiplication by $\hat x$ give $x\pm i\epsilon\partial_{p_s}/2$, and by $\hat p_s$ give $p_s\mp i\epsilon\partial_x/2$. The jump $\hat a=\sqrt\eta(\hat x+i\hat p_s)/(2\gamma)$ produces drift $-b(x,p_s)$ and equal diffusion coefficients $D=b\gamma^2/\eta$. Expansion of the potential difference in the commutator yields
\begin{align}
 \partial_\tau W_s&=-\partial_x[(p_s-bx)W_s]+\partial_{p_s}[(2\gamma^2V'+bp_s)W_s]+D(\partial_x^2+\partial_{p_s}^2)W_s+\hat{\mathcal R} W_s,\label{fp}\\
 \hat{\mathcal R} W_s&\sim 2\gamma^2\sum_{k\ge1}\frac{(-1)^k(\epsilon/2)^{2k}}{(2k+1)!}\,V^{(2k+1)}\partial_{p_s}^{2k+1}W_s .
\end{align}
The expansion is local in the critical region. For $x=O(\eta^{-1/(2m)})$ and a fast momentum width of order $\eta^{-1/2}$, the first omitted term scales as $\eta^{-3/2+3/(2m)}W_s$. Its integral and first two momentum moments vanish by parts. The slow evolution derived below is of order $\eta^{-1+1/m}$.

The deterministic velocity $v=p_s-bx$ is damped at rate $2b$. To the order retained in Eq.~\eqref{fp} the equivalent stochastic equations with independent unit Wiener increments are
\begin{align}
 \dd x&=v\,\dd\tau+\sqrt{2D}\,\dd B_x,\\
 \dd v&=(-2bv-2\gamma^2\Phi'_{0,b})\dd\tau+\sqrt{2D}(\dd B_p-b\,\dd B_x),\qquad
 \Phi_{j,b}=\frac{1+b^2}{4\gamma^2}x^2+\varepsilon_j(x).
\end{align}
The noise in $x$ also drives $v$. The combination $X=x+v/(2b)$ eliminates the linear velocity drift and retains this correlation,
\begin{equation}
 \dd X=-\frac{\gamma^2}{b}\Phi_{0,b}'(x)\dd\tau+\frac{\sqrt{2D}}{2b}(b\,\dd B_x+\dd B_p).
\end{equation}
The fast variance at fixed $x$ is $D(1+b^2)/(2b)$. For fixed $b>0$ the displacement $X-x$ is small compared with the critical width $\ell_{\rm d}$ provided $\sqrt{D(1+b^2)/(2b)}\ll2b\ell_{\rm d}$ and $\gamma^2|\Phi''_{0,b}|\ll 2b^2$ on that scale. The slow coordinate then has the same leading marginal as $x$. In physical time its evolution is
\begin{equation}
 \partial_t P=\mu_{\rm d}\partial_x(\Phi'_{0,b}P)+\mu_{\rm d}\Theta\partial_x^2P,\qquad
 \mu_{\rm d}=\wc\gamma^2/b,\qquad \Theta=(1+b^2)/(4\eta).\label{slow}
\end{equation}
The elimination becomes singular if the damping is set to zero before taking the critical limit.

\subsection{Stationary moments and the photon prefactor}
The normalizable stationary solution of Eq.~\eqref{slow} has zero current. At $\gamma_b=\sqrt{1+b^2}\,\gamma_c$ the quadratic coefficient vanishes. For an isolated minimum $\Phi_{0,b}=\alpha_{2m}x^{2m}+O(x^{2m+2})$, the leading adiabatic-elimination stationary density $P_0^{\mathrm{ad}}(x)$ and its moments are
\begin{equation}
 P_0^{\rm ad}(x)\simeq\frac{m\exp[-(x/\ell_{\rm d})^{2m}]}{\ell_{\rm d}\,\Gamma(1/(2m))},\quad
 \ell_{\rm d}=(\Theta/\alpha_{2m})^{1/(2m)},\quad
 \av{|x|^k}\simeq\ell_{\rm d}^k\frac{\Gamma((k+1)/(2m))}{\Gamma(1/(2m))}.\label{moments}
\end{equation}
Here $\Gamma(\cdot)$ is the Euler gamma function. In particular $\av{x^{2m}}\simeq\Theta/(2m\alpha_{2m})$. Since $p_s=bx+v$ and $\av{v^2}=O(\eta^{-1})$, the leading terms of $\av{x^2+p_s^2}$ sum to $(1+b^2)\av{x^2}$. Equation~\eqref{n} therefore gives
\begin{equation}
 n_0\sim A_m\eta^{1-1/m},\qquad A_m=\frac{\Gamma(3/(2m))}{4\gamma_c^2\Gamma(1/(2m))}\left(\frac{1+b^2}{4\alpha_{2m}}\right)^{1/m}.\label{pref}
\end{equation}
At the ordinary critical point $C_4$ ($m=2$), Eq.~\eqref{pref} recovers the $\eta^{1/2}$ scaling of Ref.~\cite{hwang}, whereas $C_6$ ($m=3$) and $C_8$ ($m=4$) yield $\eta^{2/3}$ and $\eta^{3/4}$, respectively. A term $\alpha_{2m+2}x^{2m+2}$ changes a moment by a relative amount of order $|\alpha_{2m+2}/\alpha_{2m}|\ell_{\rm d}^2$. The approach to the limiting prefactor can therefore be slow at $C_8$.
\section{Transitions induced by photon loss}
\label{sec:sm_loss}

\subsection{Off-diagonal matrix elements and population balance}
\label{subsec:sm_loss_balance}

The single-branch projection omits spin-branch changes during photon loss. In the full $S=3/2$ space the derivative in $\hat a$ also acts on spin eigenstates, as for one qubit~\cite{li}. In the smooth real basis $\hat U(x)=(\ket{\chi_0},\ldots,\ket{\chi_3})$, this derivative becomes $\partial_x+\hat{\mathcal A}$ with $\hat{\mathcal A}=\hat U^{\mathsf T}\hat U'$ antisymmetric. Differentiating the spin eigenvalue equation gives $\mathcal A_{ji}=\bra{\chi_j}\hat F\ket{\chi_i}/(\varepsilon_i-\varepsilon_j)$ for $\varepsilon_i\ne\varepsilon_j$. Hence $\widetilde{\hat a}=\hat U^\dagger\hat a\hat U=\hat a\id+(\gamma/\sqrt\eta)\hat{\mathcal A}$. The same derivative enters the kinetic term. With the energy origin of Sec.~\ref{subsec:sm_bo_scale},
\begin{equation}
\frac{\hat{U}^\dagger\hat H \hat{U}-\Omega(-3/2+3\lambda_2-\lambda_3)\id}{\wc}+\frac12\id=-\frac{\gamma^2}{\eta}(\partial_x+\hat{\mathcal A})^2+\eta\operatorname{diag}_j\!\left[\frac{x^2}{4\gamma^2}+\varepsilon_j(x)\right].
\end{equation}
At $C_8$ the denominator vanishes for the two zero-field states with $\E_1=\E_3=3$. A flip from either state can reach $\ket2$, and $\ket1$ also couples to $\ket0$. In the basis $\{\ket1,\ket3\}$ these paths give $3\id+x^2\bigl(\begin{smallmatrix}-3&-2\sqrt3\\-2\sqrt3&-3\end{smallmatrix}\bigr)+O(x^4)$ by degenerate perturbation theory. The limiting states for $j=1,2$ are $(\ket1\pm\ket3)/\sqrt2$. Their splitting $4\sqrt3 x^2+O(x^4)$ vanishes at the origin, so a finite gap cannot suppress their coherence uniformly.

A jump transfers population between branches, and amplitudes from different branches can interfere. For $\widetilde{\hat\rho}=\hat U^\dagger\hat\rho\hat U$, projection by $\hat P_j$ onto $j$ gives $w_j=\tr(\hat P_j\widetilde{\hat\rho})$ and $f_j(x)=\widetilde\rho_{jj}(x,x)/w_j$ for $w_j>0$. The off-diagonal part $\hat\rho_{\rm off}=\widetilde{\hat\rho}-\sum_i\hat P_i\widetilde{\hat\rho}\hat P_i$ contributes a current $I_j=\tr[\hat P_j\widetilde{\hat{\mathcal L}}(\hat\rho_{\rm off})]$, where $\widetilde{\hat{\mathcal L}}$ acts in physical time. With cavity loss alone the rate $K_{ij}$ from $i$ to $j\ne i$ is the local rate averaged over the initial distribution, $\bar\Gamma_{ij}$. At $\gamma=\gamma_b$,
\begin{equation}
\Gamma_{i\to j}(x) = \frac{\kc\gamma_b^2}{\eta}\bigl|\mathcal{A}_{ji}(x)\bigr|^2, \quad
\bar{\Gamma}_{ij} = \int f_i(x)\Gamma_{i\to j}(x)\,\dd x, \quad
\dot{w}_j = \sum_{i\neq j}(w_i K_{ij}-w_j K_{ji}) + I_j, \quad
\sum_{j=0}^{3} I_j = 0.
\label{eq:sm_balance}
\end{equation}
The local rates satisfy $\Gamma_{i\to j}=\Gamma_{j\to i}$, but the initial distributions $f_i$ and $f_j$ generally differ. The factor $\kc/\eta$ cancels in rate ratios, so even slow transfer can sustain finite excited populations. These also depend on $I_j$, which contains jump interference and derivatives from $(\partial_x+\hat{\mathcal A})^2$. Positivity bounds $|\widetilde\rho_{ij}(x,x)|^2\le w_iw_j f_i(x)f_j(x)$ but does not bound these derivatives.

\subsection{Excited-branch minima and bounds on the total photon number}
\label{subsec:sm_loss_minima}
\label{subsec:sm_loss_bounds}

The photon contribution of an excited branch depends on where its packet settles. At $\gamma_b^2=(1+b^2)\E_1/12$, $\Phi_{j,b}=3x^2/\E_1+\varepsilon_j(x)$. For the uncoupled spins at $C_4$ ($\E_1=1$), $\varepsilon_j=3/2+(j-3/2)\sqrt{1+4x^2}$. Each excited potential rises as $2jx^2$ from the origin. Packets of width $O(\eta^{-1/2})$ there carry $O(1)$ photons. At $C_6$ and $C_8$ the quadratic coefficient of $\Phi_{1,b}$ is negative, $-4$ and $-2-2\sqrt3$, respectively. Its minima must lie away from the origin.
A stationary value $y$ at nonzero displacement gives a repeated root of $G_y(x^2)=D_4(3x^2/\E_1-y,x^2)$, since the potential touches $y$ there. From Eq.~\eqref{eq:sm_P4} the discriminants are, up to positive factors,
\begin{equation}
\operatorname{disc}_{x^2} G_y\big|_{C_6}
\propto y^2\bigl(2304y^4-12928y^3+24880y^2-7120y-11907\bigr), \quad
\operatorname{disc}_{x^2} G_y\big|_{C_8}
\propto y^3(y-3)^2(4y-9).
\label{eq:sm_disc}
\end{equation}
At $C_6$, the quartic factor has one positive root $y\simeq 1.3775522$ (while $\Phi_{0,b}\ge 0$ by Eq.~\eqref{eq:sm_H0}), placing the minima of $\Phi_{1,b}$ at $|x|\simeq 0.3232391$.
At $C_8$, $G_{9/4}(x^2)=(4x^2-3)^2(16x^4-120x^2-63)/256$ places the minima of $\Phi_{1,b}$ at $y=9/4$ and $|x|=\sqrt{3}/2$, whereas $G_3(x^2)=x^4(x^4-12x^2+24)$ leaves $j\ge 2$ minima at $x=0$.
At a displaced minimum $x_j>0$, stationary drift fixes $p_s=bx_j$, so a packet concentrated there obeys $\bar n_j/\eta\to(1+b^2)x_j^2/(4\gamma_b^2)=x_j^2/(4\gamma_c^2)$ by Eq.~\eqref{n}. A displaced branch therefore contributes at order $\eta w_j$ and can mask ground-branch scaling at both $C_6$ and $C_8$.

The rotating spin basis changes the photon operator. Relating block means to the total requires a moment bound. In Eq.~\eqref{eq:sm_master}, let $p_n$ be the probability of $n$ photons. Collective decay preserves photon number, and only $n-1\leftrightarrow n$ couples the two sides of this cutoff coherently. Stationarity of the projector onto fewer than $n$ photons and Cauchy--Schwarz give $\kc n p_n\le2\Gamma\|\hat F\|\sqrt{np_np_{n-1}}$. Since $\|\hat F\|=3$ in $S=3/2$, $np_n\le(6\Gamma/\kc)^2p_{n-1}$ ensures finite moments at fixed $\eta$.
Let $M_k=\av{(\hat a^\dagger)^k\hat a^k}$ with $M_0=1$. In the rotated state define $w_j\bar n_j=\tr(\hat a^\dagger\hat a\widetilde{\hat{\rho}}_{jj})$ using the scalar cavity operator, $N_{\rm diag}=\sum_j w_j\bar n_j$, and $\|\hat{\mathcal A}\|_\infty=\sup_x\|\hat{\mathcal A}(x)\|$. Balancing loss against the interaction commutator bounds $M_k$. The triangle inequality for the Hilbert--Schmidt norm of $\widetilde{\hat a}\sqrt{\widetilde{\hat{\rho}}}$ bounds the photon-number correction,
\begin{equation}
k\kc M_k \le 2k\Gamma\|\hat{F}\|\sqrt{M_k M_{k-1}}, \;
M_k \le \left(\frac{6\Gamma}{\kc}\right)^{2k} = O(\eta^k), \;
\bigl|\sqrt{n_{\mathrm{ss}}}-\sqrt{N_{\mathrm{diag}}}\bigr|
\le \frac{\gamma\|\hat{\mathcal{A}}\|_\infty}{\sqrt{\eta}}, \;
n_{\mathrm{ss}} = N_{\mathrm{diag}} + O(1).
\label{eq:sm_bound}
\end{equation}
Smoothness at zero, simple levels elsewhere and the distinct eigenvalues of $\hat F$ at infinity keep $\|\hat{\mathcal A}\|_\infty$ finite. With $n_{\rm ss}=M_1=O(\eta)$ at fixed $b>0$ and $\gamma$, Eq.~\eqref{eq:sm_bound} gives $n_{\rm ss}=\sum_jw_j\bar n_j+O(1)$. A displaced packet on branch $1$ contributes $O(\eta w_1)$ at $C_6$ and $C_8$. At $C_8$ and $\eta=256$ cavity loss also populates branch $2$, centered at the origin [Fig.~\ref{fig:smrates}(a)]. Equal excited weights can therefore give very different photon numbers.

\section{Collective relaxation and dissipative confinement}
\label{sec:sm_confine}

\subsection{Leakage from the lowest spin branch}
\label{subsec:sm_col_leak}

Even a weakly populated displaced well can dominate the photon number. Suppression requires rapid return relative to leakage from the lowest branch. Only the component of $\Sm\ket{\chi_0}$ orthogonal to $\ket{\chi_0}$ leaks out. For real spin states $\bra{\chi_0}\Sm\ket{\chi_0}=\varepsilon_0'/2$ by the Hellmann--Feynman relation. The perpendicular component $\ket\xi=(\Sm-\varepsilon_0'\id/2)\ket{\chi_0}$ therefore gives the local rate $\Gamma_{\rm out}^{\rm col}=\kr\sum_{j>0}|\bra{\chi_j}\Sm\ket{\chi_0}|^2$.
For the pair model in $S=N/2$ at $\lambda_2=-1/2$, the loss-shifted threshold $\gamma_b=\sqrt{1+b^2}/2$ restores $\Phi_0=R_N$ relative to $E_0$. The spin states are unchanged. Adding $x\id$ to the jump changes only the parallel component. Equation~\eqref{eq:sm_BN_full} gives squared norm $R_N$ for the shifted state and the parallel amplitude is $R_N'/2$. Subtracting its square gives
\begin{equation}
\Gamma_{\mathrm{out}}^{\mathrm{col}}(x) = \kr\|\xi(x)\|^2
= \kr\left\{R_N(x)-\frac{1}{4}\bigl[R_N'(x)\bigr]^2\right\}
\le \kr\bigl\|(\Sm+x\id)\ket{\chi_0(x)}\bigr\|^2 = \kr\Phi_0(x).
\label{eq:sm_leak_N}
\end{equation}
For any $N$, averaging the local bound over a lowest-branch packet with $\av{R_N}=O(\eta^{-1})$, as on the critical scale $x=O(\eta^{-1/(2N+2)})$ of Eq.~\eqref{eq:sm_RN_lead}, gives mean leakage $O(\kr/\eta)$. For $N=3$, Eqs.~\eqref{eq:sm_gen_fac} and \eqref{eq:sm_leak_L} reduce to Eq.~\eqref{eq:sm_leak_N} with $\hat L=\Sm$, $d=0$, $\gamma_c=1/2$. Globally $\|\xi\|^2\le\|\Sm\|^2=4$. Return and interference also set the populations.

For three qubits at general couplings, squared Dicke amplitudes $3,4,3$ yield $\|\xi\|^2=3\chi_{0,1}^2+4\chi_{0,2}^2+3\chi_{0,3}^2-(\varepsilon_0'/2)^2$, and Eq.~\eqref{eq:sm_hmat} fixes $\chi_{0,1}/\chi_{0,0}=-\sqrt{3}x/\E_1+O(x^3)$, $\chi_{0,2}/\chi_{0,0}=2\sqrt{3}x^2/(\E_1\E_2)+O(x^4)$, and $\chi_{0,3}/\chi_{0,0}=-6x^3/(\E_1\E_2\E_3)+O(x^5)$.
The leading leakage can be read from these ratios. Subtracting $\sqrt3(\chi_{0,1}/\chi_{0,0})\ket{\chi_0}$ from $\Sm\ket{\chi_0}$ removes the $\ket0$ component. The amplitude left on $\ket1$ begins with $\sqrt3[4/(\E_1\E_2)-3/\E_1^2]x^2$. At $C_6$ the same relation $3\E_2=4\E_1$ that removes the quartic energy cancels this amplitude. The leading term on $\ket2$ is then $6\sqrt3(1/\E_1-1/\E_3)x^3/(\E_1\E_2)$. It too vanishes at $C_8$. Projection perpendicular to $\ket{\chi_0}$ gives $\|\xi\|^2=L_mx^{2m}+O(x^{2m+2})$ with $(L_2,L_3,L_4)=(3,256/147,1/36)$ at $C_4,C_6,C_8$. The width in Eq.~\eqref{moments} then gives $O(\eta^{-1})$ mean leakage at fixed rate.
At fixed $(\lambda_2,\lambda_3)=(-1/2,0)$, varying $\gamma$ changes only the scalar cavity term. It leaves $\ket{\chi_j(x)}$ and the leakage function $\kr[R_3(x)-R_3'(x)^2/4]\le\kr R_3(x)$ unchanged. The potential becomes $\Phi_{0,b}(x)=R_3(x)+r_b x^2\simeq r_b x^2+x^8/36$ with $r_b=(1+b^2)/(4\gamma^2)-1$. In Eq.~\eqref{slow}, both terms compete with $\Theta=(1+b^2)/(4\eta)$ across the critical window $|r_b|=O(\Theta^{3/4})$, where mean collective leakage is $O(\kr\Theta)=O(\kr/\eta)$.

On the normal side ($\Theta^{3/4}\ll r_b\ll1$ and $\gamma^2r_b\ll b^2$), the Gaussian of variance $\Theta/(2r_b)$ has eighth moment $105[\Theta/(2r_b)]^4$, giving mean leakage $(105\kr/36)[\Theta/(2r_b)]^4\ll\kr\Theta$ while cavity transfer stays $O(\kc/\eta)$. On the superradiant side ($\Theta^{3/4}\ll-r_b\ll1$), the minima satisfy $x_{\rm SP}^6\simeq-9r_b$ and $\Phi_{0,b}(x_{\rm SP})\simeq-3|r_b|x_{\rm SP}^2/4<0$. Thus $\Phi_{0,b}$ no longer bounds leakage. Evaluating $\kr[R_3(x_{\rm SP})-R_3'(x_{\rm SP})^2/4]$ gives a leading rate of $\kr(9|r_b|)^{4/3}/36$, which stays $O(1)$ at fixed $r_b<0$ as $\eta\to\infty$ and decreases as $(\gamma-\gamma_b)^{4/3}$ toward the critical window.

\subsection{Return to the lowest branch and coherence between spin branches}
\label{subsec:sm_col_return}
\label{subsec:sm_col_coh}

Collective relaxation adds $\kr\int f_i(x)|\bra{\chi_j(x)}\Sm\ket{\chi_i(x)}|^2\,\dd x$ to $K_{ij}$ in Eq.~\eqref{eq:sm_balance}. At the displaced branch-$1$ minima (Sec.~\ref{subsec:sm_loss_minima}), Eq.~\eqref{eq:sm_hmat} gives $|\bra{\chi_0}\Sm\ket{\chi_1}|^2=2.4650$ at $C_6$ and $1.6008$ at $C_8$. At $C_8$ the zero-field vectors $(\ket1\pm\ket3)/\sqrt2$ each give $|\bra0\Sm\ket{\chi_{1,2}}|^2=3/2$, and $\Sm\ket2=2\ket1$, so all relevant return matrix elements remain $O(1)$ as $\eta\to\infty$.
In a two-branch model without coherence, stationarity requires $w_1/w_0=K_{01}/K_{10}$. Upward transfer of order $\eta^{-1}$ and finite return imply $w_1=O(\eta^{-1})$, leaving only $O(1)$ photons from the displaced well. This balance explains the sign of the slope changes in Sec.~\ref{subsec:sm_open_full}. In the full model a return to the same final state can proceed from more than one branch. At $C_8$ the two degenerate branches have equal direct return amplitudes at zero field. Their difference can therefore have zero direct return even when both branches are occupied.

Interference in $I_0$ depends on $\widetilde\rho_{12}$ [Eq.~\eqref{eq:sm_cross}, physical time]. A finite gap makes the relative phase evolve rapidly. In the adjoint equation for a matrix-valued Weyl symbol $Y(x,p_s)$ this motion enters through the spin commutator. The quadratic cavity and linear spin coupling leave at most second derivatives in the Dicke basis. In time $\tau=\wc t$, with $p_s=2\gamma^2p/\eta$, $D=b\gamma^2/\eta$ and $\D^*[\hat O]Y=\hat O^\dagger Y\hat O-\{\hat O^\dagger\hat O,Y\}/2$, the adjoint generator and the interference contribution are
\begin{gather}
\begin{aligned}
\hat{\mathcal{L}}^*Y &= i\eta\bigl[\hat{h}_{\mathrm{mat}}(x),Y\bigr] + \hat{\mathcal{B}}Y, \qquad
\hat{\mathcal{B}}Y = (p_s-bx)\partial_x Y - (x+bp_s)\partial_{p_s}Y \\
&\quad - \gamma^2\{\hat{F},\partial_{p_s}Y\} + D(\partial_x^2+\partial_{p_s}^2)Y + \frac{\kr}{\wc}\D^*[\Sm]Y,
\end{aligned} \label{eq:sm_adj}\\
2\kr\operatorname{Re}\int\dd x\,\bra{\chi_0(x)}\Sm\ket{\chi_1(x)}\bra{\chi_2(x)}\Sp\ket{\chi_0(x)}\,\widetilde{\rho}_{12}(x,x). \label{eq:sm_cross}
\end{gather}

The commutator multiplies each off-diagonal spin element by its energy difference. For $Z$ supported on pairs with $\inf_x|\varepsilon_i-\varepsilon_j|>0$, the choice $Y_{ij}=Z_{ij}/[i(\varepsilon_i-\varepsilon_j)]$ gives $i[\hat h_{\rm mat},Y]=Z$. For stationary averages $\av{\cdot}_{\rm W}$ after Weyl quantization, $\av{\hat{\mathcal L}^*Y}_{\rm W}=0$ implies $\av Z_{\rm W}=-\eta^{-1}\av{\hat{\mathcal B}Y}_{\rm W}$. Current symbols grow at most linearly in $(x,p_s)$ with bounded derivatives. Hence $\hat{\mathcal B}Y$ grows at most quadratically and Eq.~\eqref{eq:sm_bound} bounds its mean.
For the local projector $\hat{\mathsf{P}}_j(x)=\chi_j(x)\chi_j^{\mathsf{T}}(x)$, the drift $(p_s-bx)\hat{\mathsf{P}}_j'(x)$ is off-diagonal, diffusion is $O(\eta^{-1})$, rotated-frame $p_s$ adds $O(\epsilon\hat{\mathcal{A}})$ terms, and collective decay acts by multiplication. Thus coherences between uniformly separated branches contribute $O(\wc/\eta)$ to the current.
This covers all pairs at $C_4$ and $C_6$ and all but $(1,2)$ at $C_8$, matching Eq.~\eqref{eq:sm_balance} at $\kr=0$.

\subsection{Four-branch confinement at the octic point \texorpdfstring{$C_8$}{C8}}
\label{subsec:sm_Wproof}

At $C_8$ the $(1,2)$ splitting vanishes as $x^2$, precluding division by the gap at the origin. There $\ket3$ has no direct return but decays through $\ket3\to\ket2\to\ket1\to\ket0$. Bounding the excited population under coherent mixing thus requires all four branches. We work in $S=3/2$ at $b=1/2$, $\gamma=\gamma_b=\sqrt5/4$ and $d_{\rm col}=\kr/\wc=1/20$. The limit $\eta\to\infty$ follows stationarity.
Let $\hat h=\hat h_{\rm mat}=\hat D+x\hat F$ with $\hat D=\operatorname{diag}(0,3,4,3)$, and let $\hat P=\hat{\mathsf P}_0$, $\hat Q=\id-\hat P$ and $\hat\Pi_3=\hat{\mathsf P}_3$. The direct return rate divided by $\kr$ is the mean of $\hat G=\hat Q\Sp\hat P\Sm\hat Q$. In $\D^*[\Sm]\hat P$ the excited block is $\hat G$ and the ground block is $-\|\xi\|^2\hat P$. The cross blocks and projector drift connect states across the finite ground gap. Their means and diffusion are $O(\eta^{-1})$ by Eq.~\eqref{eq:sm_adj}. With $R_3=x^2+\varepsilon_0$ and $\|\xi\|^2\le R_3$ from Eq.~\eqref{eq:sm_leak_N}, stationarity gives
\begin{equation}
\av{\hat{G}} = \int\|\xi(x)\|^2 w_0 f_0(x)\,\dd x + O(\eta^{-1}) \le \av{R_3\hat{P}} + O(\eta^{-1}),
\label{eq:sm_Wground}
\end{equation}
including interference between $1$ and $2$. This bounds direct return but leaves $\ket3$ unconstrained at zero field.

Away from the origin the displaced packets also dissipate cavity energy. With $\epsilon=2\gamma_b^2/\eta$, $[\hat x,\hat p_s]=i\epsilon\id$, $\hat v=\hat p_s-b\hat x$ and $\|\hat A\|_\rho^2=\av{\hat A^\dagger\hat A}$, Eq.~\eqref{eq:sm_adj} gives $\hat{\mathcal L}^*\hat v=-2b\hat v-2\gamma_b^2(2\hat x+\hat F)$. The stationary balance of $\hat h+\hat x^2+(\hat p_s^2+b^2\hat x^2)/(4\gamma_b^2)$ is $b\av{\hat v^2}/(2\gamma_b^2)+\av{\hat Z}=2b\epsilon$, with $\hat Z=bx(2x\id+\hat F)-d_{\rm col}\D^*[\Sm]\hat h$.
At zero field $\ket3\to\ket2$ costs one energy unit. Subtracting $\hat\Pi_3$ offsets this cost since $\ket2$ lies on branch $3$. Adding $6\hat Q$ weights returns positively. Both projectors have derivatives connecting only gapped pairs, hence mean drift $O(\eta^{-1})$. With $\hat U_8=\hat h+x^2\id$, the balance and operators bounding its diagonal entries are
\begin{equation}
\begin{aligned}
\frac{b}{2\gamma_b^2}\av{\hat{v}^2} + \av{\hat{Z}_{C_8}} &= O(\eta^{-1}), \qquad
\hat{Z}_{C_8} = \hat{Z} - d_{\mathrm{col}}\D^*[\Sm](6\hat{Q}-\hat{\Pi}_3), \\
\hat{B}_0 = \hat{Z} - \frac{3}{10}\hat{U}_8, \qquad
\hat{B}_{12} &= \hat{Z} + \frac{3}{10}\Sp\left(\id-\frac{4}{9}\hat{U}_8\right)\Sm, \qquad
\hat{B}_3 = \hat{Z} - \frac{1}{5}\id,
\end{aligned}
\label{eq:sm_Z_C8}
\end{equation}
Writing $L_{ij}=\bra{\chi_i}\Sm\ket{\chi_j}$, on branch $0$ the inequality $\|\xi\|^2\le R_3$ limits the extra excitation cost to $6d_{\mathrm{col}}R_3=3R_3/10$, so $(\hat{Z}_{C_8})_{00}\ge(\hat{B}_0)_{00}$.
On branches $j=1,2$, the return gain is $d_{\mathrm{col}}(6|L_{0j}|^2+|L_{3j}|^2)$.
Because the first excited eigenvalue of $\hat{U}_8$ has global minimum $9/4$ at $x^2=3/4$ (Sec.~\ref{subsec:sm_loss_minima}), $\hat{U}_8\ge(9/4)\hat{Q}$ and hence $\hat{P}\ge\id-4\hat{U}_8/9$ as an operator, yielding $(\hat{Z}_{C_8})_{jj}\ge(\hat{B}_{12})_{jj}$.
On branch $3$, the extra cost is at most $d_{\mathrm{col}}\|\Sm\|^2=1/5$, giving $(\hat{Z}_{C_8})_{33}\ge(\hat{B}_3)_{33}$.

A negative diagonal term could offset dissipation elsewhere. For $x^2>0$, set $p(e,x^2)=\det(e\id-\hat h)$ and $g_B(e,x^2)=\tr[\operatorname{adj}(e\id-\hat h)\hat B]$. A simple root gives $B_{jj}=g_B(\varepsilon_j,x^2)/\partial_e p(\varepsilon_j,x^2)$. Thus a diagonal zero requires a zero of $\operatorname{Res}_e(p,g_B)=\prod_{j=0}^3g_B(\varepsilon_j,x^2)$. In descending powers its coefficient signs are
\begin{equation}
\begin{array}{c|c|c}
\hat{B} & \text{powers of }x^2 & \text{signs}\\ \hline
\hat{B}_0 & 10,\ldots,6 & +\ -\ +\ -\ - \\
\hat{B}_{12} & 10,\ldots,3 & +\ +\ +\ +\ +\ +\ +\ - \\
\hat{B}_3 & 10,\ldots,3 & +\ -\ -\ -\ -\ +\ -\ -
\end{array}
\label{eq:sm_res_signs}
\end{equation}
Descartes' rule allows at most $3,1,3$ positive roots for $\hat B_0,\hat B_{12},\hat B_3$, respectively. At large $x^2$ all diagonals are positive and grow at least as $x^2$, since the leading coefficient for $\hat B_{12}$ is $\id-2\Sp\Sm/15>0$. Near zero the negative diagonals are on branches $1,2,3$ for $\hat B_0$, $3$ for $\hat B_{12}$ and $0,1,2$ for $\hat B_3$. Their required sign changes exhaust the positive roots, counting multiplicity. The remaining diagonals are strictly positive away from zero. Near the origin $(\hat B_0)_{00}\sim71x^8/720$, $(\hat B_{12})_{11},(\hat B_{12})_{22}\to1/4$ and $(\hat B_3)_{33}\sim8x^2$.
The diagonal bounds alone leave the interference in the $(1,2)$ block. It matters only near the degeneracy. Choose a smooth even function $0\le\chi_\delta\le1$ equal to one for $|x|\le\delta$ and zero for $|x|\ge2\delta$.
At $x=0$, $\hat{h}(0)=\operatorname{diag}(0,3,4,3)$, $\hat{Q}(0)=\id-\ket0\bra0$, and $\hat{\Pi}_3(0)=\ket2\bra2$ give $\hat{h}(0)+6\hat{Q}(0)-\hat{\Pi}_3(0)=9\hat{Q}(0)$. From $\Sm\ket0=0$, $\D^*[\Sm]\id=0$, and squared matrix elements $|\bra{\beta-1}\Sm\ket{\beta}|^2=3,4,3$ ($\beta=1,2,3$), $\D^*[\Sm]\hat{Q}(0)=-\D^*[\Sm]\ket0\bra0=-\Sp\ket0\bra0\Sm=-3\ket1\bra1$. Equation~\eqref{eq:sm_Z_C8} thus yields $\hat{Z}_{C_8}(0)=(27/20)\ket1\bra1$. In $\chi_{1,2}(0)=(\ket1\pm\ket3)/\sqrt2$ (Sec.~\ref{subsec:sm_loss_balance}), all four $(1,2)$ entries equal $27/40$ at $x=0$ with even-$x$ corrections.
For a constant $K>0$, replacing the $(1,2)$ off-diagonal entry by $(27/40)\chi_\delta(x)(1-Kx^2)$ changes $\av{\hat{Z}_{C_8}}$ by $O_\delta(\eta^{-1})$, because the difference is $O(x^2)$ and divides smoothly by the $4\sqrt{3}x^2+O(x^4)$ splitting derived in Sec.~\ref{subsec:sm_loss_balance}, while all other off-diagonal entries obey Eq.~\eqref{eq:sm_adj} directly.
Since each $(1,2)$ diagonal exceeds $27/40-K_0 x^2$ near $x=0$ for some $K_0>0$, choosing $27K/40>K_0$ and $4K\delta^2<1$ bounds the $(1,2)$ block below by a positive multiple of $x^2\id$ on the support of $\chi_\delta$, while the diagonal bounds suffice outside.
These lower bounds and Eq.~\eqref{eq:sm_Z_C8} imply
\begin{equation}
\av{\hat{v}^2} + \int R_3(x) w_0 f_0(x)\,\dd x + \av{\hat{x}^2 \hat{Q}} = O(\eta^{-1}).
\label{eq:sm_Wmoments}
\end{equation}

Equation~\eqref{eq:sm_Wmoments} bounds the population at any fixed distance from the origin, but the factor $x^2$ gives little information near zero. Here the two superpositions $(\chi_1+\chi_2)/\sqrt2$ and $(\chi_1-\chi_2)/\sqrt2$ have different return paths. With $\chi_0$ first and $\chi_3$ last, they form the middle columns of $\hat{\mathcal U}$. At zero field the projectors $\hat\Pi_B,\hat\Pi_D,\hat\Pi_3$ select $\ket1,\ket3,\ket2$, respectively. Only the first returns directly, $\hat G(0)=3\hat\Pi_B(0)$. Since $\hat P\Sm\hat Q$ varies by $O(|x|)$, $\hat\Pi_B\le c_1\hat G+c_2x^2\hat Q$ for $c_{1,2}>0$. Equations~\eqref{eq:sm_Wground} and \eqref{eq:sm_Wmoments} imply $\av{\hat\Pi_B}=O(\epsilon)$.
The two combinations mix coherently. In the $(B,D)$ block, $\hat h_{BD}=e\id+x^2k\hat\sigma_x$, with $e=(\varepsilon_1+\varepsilon_2)/2$ and $k=(\varepsilon_1-\varepsilon_2)/(2x^2)$, $k(0)=-2\sqrt3$. Here $\hat\sigma_x$ exchanges components and $\hat\sigma_y$ has off-diagonals $-i,i$.

If the total excited weight $M=\av{\hat Q}$ exceeded order $\epsilon$, a sequence would have $M/\epsilon\to\infty$. Write $[\hat O]_j$ for the unnormalized expectation on $j=B,D,3$ in $\hat{\mathcal U}^\dagger\hat\rho_{\rm ss}\hat{\mathcal U}$, and $m_j=[\id]_j$, so $m_3=w_3$ and $m_B=o(M)$. The factor $\eta x^2$ in the mixing can remain large even near zero. The bounded weight $\hat T$ assigns less weight to high photon numbers, while $\hat J$ measures how cavity rotation redistributes fluctuations between quadratures. For $\hat a=\hat x/\sqrt{2\epsilon}+\sqrt{\epsilon/2}\,\partial_x$ and the excited block $\hat h_E$ with $\hat h_E'=x\hat F_E(x)$ and bounded $\hat F_E$,
\begin{equation}
\begin{aligned}
\hat{\mathsf{X}} &= \sqrt{\frac{2}{\epsilon}}\,\hat{x} = \hat{a}+\hat{a}^\dagger, \qquad
\hat{\mathsf{Y}} = i(\hat{a}^\dagger-\hat{a}), \qquad
\hat{T} = (1+\hat{a}^\dagger \hat{a})^{-1}, \\
\hat{J} &= \frac{1}{2}(\hat{\mathsf{X}}\hat{T}\hat{\mathsf{Y}}+\hat{\mathsf{Y}}\hat{T}\hat{\mathsf{X}}), \qquad
[\hat{h}_E,\hat{\mathsf{Y}}] = i\epsilon\hat{\mathsf{X}}\hat{F}_E, \qquad
[\hat{h}_E,\hat{T}] = -\frac{1}{4}\hat{T}\{\hat{\mathsf{Y}},[\hat{h}_E,\hat{\mathsf{Y}}]\}\hat{T}.
\end{aligned}
\label{eq:sm_TJ_def}
\end{equation}
For $\hat{O}\in\{\hat{T},\hat{J},\id\}$, the free cavity generator $\hat{\mathcal{C}}\hat{O}=i[\hat{a}^\dagger \hat{a},\hat{O}]+2b\D^*[\hat{a}]\hat{O}$ and commutators with $\hat{a},\hat{a}^\dagger$ are bounded.
Explicitly, $\hat{J}=i(\hat{a}^\dagger \hat{T} \hat{a}^\dagger-\hat{a}\hat{T}\hat{a})$ has upward element $i\sqrt{(n+1)/(n+2)}$ from Fock state $n$ so $\|\hat{J}\|\le 2$, $\D^*[\hat{a}]\hat{J}$ has entry $-i/\sqrt{(n+1)(n+2)}$ from $n$ to $n+2$, and $\hat{\mathcal{C}}\hat{T}$ is diagonal with entries $2b/(n+1)$ ($n\ge 1$) and $0$ ($n=0$).
On the excited subspace, the cavity generator, the transformed spin commutator and the zero-field collective jump suffice to order $o(M)$. Two errors require estimates. The cavity derivative acts on the changing spin basis, and the collective jump also connects that basis to the ground state.
For each column $u$ of $\hat{\mathcal U}$, the drift $\{\hat{v},u'\}/2+(b\epsilon/2)u''$ has state norm $O(\epsilon^{1/2})$ by Eq.~\eqref{eq:sm_Wmoments}, giving cavity product-rule error $O(\epsilon^{1/2}\sqrt{M}+\epsilon)=o(M)$. Collective-jump variations on excited states and ground-to-excited amplitudes both have norm $O(\epsilon^{1/2})$ by Eq.~\eqref{eq:sm_Wmoments} and $\|\xi\|^2\le R_3$. For a smooth bounded $1\times3$ block $\hat{A}_0(x)$ connecting the ground and excited components in the anticommutator, set $\hat{A}_1=\hat{A}_0[i(\varepsilon_0\id-\hat{h}_E)]^{-1}$, whose derivatives are bounded by the ground gap. In stationarity for $\hat{A}_1 \hat{O}$, the spin commutator gives $\eta \hat{A}_0 \hat{O}+i\eta \hat{A}_1[\hat{h}_E,\hat{O}]$. Since products of one $\hat{T}$ with at most two quadratures are bounded (matrix elements grow as $\sqrt{n+1}$), Eq.~\eqref{eq:sm_TJ_def} gives $\|[\hat{h}_E,\hat{T}]\|+\|[\hat{h}_E,\hat{J}]\|=O(\epsilon)$ and hence $\av{\hat{A}_0\hat{O}}=O(\eta^{-1})$.

At zero field $\hat{\Pi}_B,\hat{\Pi}_3,\hat{\Pi}_D$ select $\ket1,\ket2,\ket3$ in order. The squared amplitudes $3,4,3$ give
\[
\D^*[\Sm]\hat{\Pi}_3 = 3\hat{\Pi}_D-4\hat{\Pi}_3, \;
\D^*[\Sm]\hat{\Pi}_B =4\hat{\Pi}_3-3\hat{\Pi}_B, \;
\D^*[\Sm](\hat{\Pi}_B+\hat{\Pi}_D) = 4\hat{\Pi}_3-3\hat{\Pi}_B-3\hat{\Pi}_D, \;
\D^*[\Sm]\hat{\Pi}_D =-3\hat{\Pi}_D.
\]
On $\hat\Pi_3$, unweighted balance gives $3m_D-4m_3=o(M)$. Since $m_B=o(M)$, any excess must split as $m_D/M\to4/7$ and $m_3/M\to3/7$. The weight must escape every finite photon cutoff: $\hat T=(1+\hat a^\dagger\hat a)^{-1}$ has a positive lower bound on every finite Fock subspace. In the $\hat T$ balance on $\hat\Pi_B$, terms on $B$ are $O(m_B)$ and cross terms are $O(\sqrt{m_BM})$ since $\eta x^2 k\hat T=\gamma_b^2 k\hat{\mathsf X}^2\hat T$ is bounded. Thus the incoming term requires $[\hat T]_3=o(M)$. The diagonal of $\hat{\mathcal C}\hat T$ decays, so $[\hat{\mathcal C}\hat T]_3=o(M)$. Balance on $\hat\Pi_3$ now gives $[\hat T]_D=o(M)$. Thus on either component bounded banded operators with decaying diagonals have expectation $o(M)$.

To constrain $\hat{\mathsf X}$ on $D$, test $\hat{\sigma}_y \hat{T}$ on $(B,D)$, where the zero-field collective term $-3d_{\mathrm{col}}\hat{\sigma}_y \hat{T}$ is off diagonal and $o(M)$. Using $\|(k-k(0))\hat{Q}\|_\rho=O(\epsilon^{1/2})$ and decaying $\{\hat{\mathsf X}^2,\hat{T}\}-2\hat{\mathsf X} \hat{T}\hat{\mathsf X}$, stationarity gives $2\gamma_b^2 k(0)[\hat{\mathsf X} \hat{T}\hat{\mathsf X}]_D=o(M)$ and thus $[\hat{\mathsf X} \hat{T}\hat{\mathsf X}]_D=o(M)$. Since $\hat{\mathsf X} \hat{T}\hat{\mathsf X}+\hat{\mathsf Y} \hat{T}\hat{\mathsf Y}=2(\hat{a}\hat{T}\hat{a}^\dagger+\hat{a}^\dagger \hat{T}\hat{a})\to4$ on the diagonal, the dark weight concentrates in $\hat{\mathsf Y}$, with $[\hat{\mathsf Y} \hat{T}\hat{\mathsf Y}]_D=4m_D+o(M)$.

Free cavity rotation rules out this $\hat{\mathsf Y}$ concentration because $i[\hat{a}^\dagger \hat{a},\hat{J}]=\hat{\mathsf Y} \hat{T}\hat{\mathsf Y}-\hat{\mathsf X} \hat{T}\hat{\mathsf X}$ rotates $\hat{\mathsf Y}$ into $\hat{\mathsf X}$ at an $O(1)$ rate. Testing $\hat{J}$ on $\hat{\Pi}_B+\hat{\Pi}_D$ pairs $\hat{\mathcal C} \hat{J}=(\hat{\mathsf Y} \hat{T}\hat{\mathsf Y}-\hat{\mathsf X} \hat{T}\hat{\mathsf X})+2b\D^*[\hat{a}]\hat{J}$ (decaying $\D^*[\hat{a}]\hat{J}$) with $d_{\mathrm{col}}(4[\hat{J}]_3-3[\hat{J}]_B-3[\hat{J}]_D)$. Its spin commutator stays $o(M)$ after multiplying by $\eta$. The off-diagonal part involves $B$, while for the diagonal part ($e'=xF_e$) Eq.~\eqref{eq:sm_TJ_def} gives $[e,\hat{J}]$ terms proportional to $\epsilon\hat{\mathsf X}\hat{T}\hat{\mathsf X}F_e$, $\epsilon\hat{\mathsf X}\hat{T}\{\hat{\mathsf Y},\hat{\mathsf X}F_e\}\hat{T}\hat{\mathsf Y}$, and adjoints. On $D$, $\hat{\mathsf X}\hat{T}\hat{\mathsf X}$ and $\hat{\mathsf Y}\hat{T}\hat{\mathsf X}$ have norm $o(\sqrt M)$ from $[\hat{\mathsf X}\hat{T}\hat{\mathsf X}]_D=o(M)$, as does $\hat{\mathsf X}\hat{T}\hat{\mathsf Y}$ since $\hat{\mathsf X}\hat{T}\hat{\mathsf Y}-\hat{\mathsf Y}\hat{T}\hat{\mathsf X}$ decays. Summing these balances gives
\begin{equation}
0 = 4m_D + d_{\mathrm{col}}\bigl(4[\hat{J}]_3 - 3[\hat{J}]_B - 3[\hat{J}]_D\bigr) + o(M), \qquad
1 - w_0 = w_1 + w_2 + w_3 = O(\eta^{-1}).
\label{eq:sm_contra}
\end{equation}
Using $\|\hat{J}\|\le2$, $m_B=o(M)$, and the unweighted relation $4m_3=3m_D+o(M)$ bounds the magnitude of the collective term by $d_{\mathrm{col}}\|\hat{J}\|(4m_3+3m_D)+o(M)\le 12d_{\mathrm{col}}m_D+o(M)$, leaving $4m_D\le 3m_D/5+o(M)$ at $d_{\mathrm{col}}=1/20$, in contradiction with $m_D/M\to4/7$.
This establishes the second relation in Eq.~\eqref{eq:sm_contra} across both the degeneracy neighborhood and the displaced wells, and positivity gives $\int|\widetilde{\rho}_{12}(x,x)|\,\dd x\le\sqrt{w_1 w_2}=O(\eta^{-1})$, controlling Eq.~\eqref{eq:sm_cross}.

The excited branches contribute $O(1)$ photons. The lowest packet sets the leading coefficient. On its scale $a_\eta=\eta^{-1/8}$ take $c_b=1+b^2=5/4$ and $\hat{\mathcal F}=2x\id+\hat F=\partial_x(\hat h+x^2\id)$. The slow coordinate $\hat X=\hat x+\hat v/(2b)$ of Sec.~V differs from $\hat{\mathsf X}$. For real $u\in C_c^\infty(\mathbb R)$ write $\hat u_s=u(\hat X/a_\eta)$ and $\hat u_x=u(\hat x/a_\eta)$, with the same convention for derivatives. The exact adjoint equation and its stationary average give
\begin{equation}
\hat{\mathcal{L}}^* \hat{u}_s = -\frac{\gamma_b^2}{2ba_\eta}\{\hat{\mathcal{F}},\hat{u}_s'\}
+ \frac{\gamma_b^2 c_b}{4b\eta a_\eta^2} \hat{u}_s'', \qquad
\operatorname{Re}\av{\hat{\mathcal{F}} \hat{u}_s'} = \frac{c_b}{4}a_\eta^7\av{\hat{u}_s''}.
\label{eq:sm_Wslow}
\end{equation}
The stationary force in Eq.~\eqref{eq:sm_Wslow} is of order $a_\eta^7$. To this accuracy the slow coordinate can be replaced by position only after separating the spin blocks. For $g\in C_c^\infty(\mathbb R)$ and a smooth matrix $\hat C(x)$ with bounded derivative, Fourier decomposition and $\|\hat v\|_\rho=O(a_\eta^4)$ from Eq.~\eqref{eq:sm_Wmoments} give $\|\hat g_s-\hat g_x\|_\rho=O(a_\eta^3)$ and $\|[\hat C(x),\hat g_s]\|=O(a_\eta^7)$.
Split $\hat{\mathcal{F}}=\hat{P}R_3'+\hat{Q}\hat{\mathcal{F}}\hat{Q}+\hat{\mathcal{F}}_\times$ with $\hat{\mathcal{F}}_\times=\hat{P}\hat{\mathcal{F}}\hat{Q}+\hat{Q}\hat{\mathcal{F}}\hat{P}$.
By Eqs.~\eqref{eq:sm_Wmoments} and \eqref{eq:sm_contra}, both $\|\hat{Q}\hat{\mathcal{F}}\hat{Q}\|_\rho$ and $\|\hat{Q}\hat{g}_s\|_\rho$ are $O(a_\eta^4)$, so the excited block contributes $O(a_\eta^8)$.
For $\hat{\mathcal{F}}_\times$, define the purely imaginary $\hat{P}$--$\hat{Q}$ off-diagonal matrix $\hat{Y}_\times$ by $i[\hat{h},\hat{Y}_\times]=\hat{\mathcal{F}}_\times$.
Because the ground gap is strictly positive and grows linearly at infinity, $\hat{Y}_\times$ has bounded derivatives and $\hat{Y}_\times\hat{\mathcal{F}}$ is bounded.
Stationarity of $\hat{Y}_\times \hat{g}_s$ yields $\eta\operatorname{Re}\av{\hat{\mathcal{F}}_\times \hat{g}_s}=\frac{\gamma_b^2}{2ba_\eta}\operatorname{Re}\av{\hat{Y}_\times\{\hat{\mathcal{F}},\hat{g}_s'\}}+O(1)$, where commuting $\hat{\mathcal{F}}$ through $\hat{g}_s'$ costs $O(a_\eta^7)$, replacing $\hat{g}_s'$ by $\hat{g}_x'$ costs $O(a_\eta^3)$, the $\hat{P}$ diagonal of $\hat{Y}_\times\hat{\mathcal{F}}$ is purely imaginary, and $\hat{Q}$ terms are $O(\sqrt{\av{\hat{Q}}})=O(a_\eta^4)$, proving $\operatorname{Re}\av{\hat{\mathcal{F}}_\times \hat{g}_s}=O(a_\eta^8)$.
Finally, $(R_3')^2/R_3$ is globally bounded and $O(x^6)$ near $0$.
Inside the cutoff $\chi_\delta$, replacing $\hat{g}_s$ by $\hat{g}_x$ in $\av{\hat{P}R_3'\hat{g}_s}$ costs $O(\delta^3 a_\eta^7)$ by Cauchy--Schwarz.
Outside $\chi_\delta$, commuting $(1-\chi_\delta)\hat{P}$ through $\hat{g}_s$ with $\|\hat{P}R_3'\|_\rho=O(a_\eta^4)$ and $\|(1-\chi_\delta)\hat{P}\|_\rho=O_\delta(a_\eta^4)$ costs $O_\delta(a_\eta^8)$.
Sending $\eta\to\infty$ and then $\delta\to 0$ replaces $\operatorname{Re}\av{\hat{\mathcal{F}}\hat{u}_s'}$ by $\av{\hat{P}R_3'\hat{u}_x'}$ up to $o(a_\eta^7)$.
For $z=x/a_\eta$, the bound $R_3\ge c x^8$ for some $c>0$ near $0$ and boundedness of $x^2/R_3$ outside a neighborhood make the ground-branch measures $w_0 f_0(x)\,\dd x$ tight with uniformly integrable second moments, while the excited mass and second moment in $z$ vanish.
Dividing Eq.~\eqref{eq:sm_Wslow} by $a_\eta^7$ and using $R_3'(x)=2x^7/9+O(x^9)$ yields $\int[(c_b/4)u''(z)-(2/9)z^7 u'(z)]\,\dd\pi(z)=0$ for every subsequential limit $\pi$.
Because a nonzero constant probability current forces opposite signs in the two tails, the unique probability solution has zero current and density $p_{\mathrm{lim}}(z)=\exp(-4z^8/45)/\int_{\mathbb{R}}\exp(-4s^8/45)\,\dd s$.
Stationarity of $\hat{x}^2$ gives $\av{\{\hat{x},\hat{v}\}}=-b\epsilon$. With Eqs.~\eqref{n} and \eqref{eq:sm_Wmoments},
\begin{equation}
\begin{aligned}
n_{\mathrm{ss}} &= \eta\av{\hat{x}^2} + \frac{\av{\hat{v}^2}}{2\epsilon} - \frac{c_b}{2}
= \eta\int x^2 w_0 f_0(x)\,\dd x + O(1), \\
\lim_{\eta\to\infty}\eta^{-3/4}n_{\mathrm{ss}}
&= \int z^2 p_{\mathrm{lim}}(z)\,\dd z
= \left(\frac{45}{4}\right)^{1/4}\frac{\Gamma(3/8)}{\Gamma(1/8)}
\simeq 0.57623,
\end{aligned}
\label{eq:sm_Wlimit}
\end{equation}
in agreement with the single-branch result in Eq.~\eqref{pref} at $C_8$ and $b=1/2$. Collective relaxation thus preserves both the exponent and the leading photon number at these rates, despite the zero-field degeneracy of the excited branches.

\section{Steady-state photon numbers and branch populations}
\label{sec:sm_open_num}

A basis adapted to the lowest branch can miss displaced packets carrying $O(\eta)$ photons. Small populations also require accurate local spin projections. We use $b=1/2$, $\kc=\wc$ and $\gamma_b^2=5\E_1/48$ throughout. The stationary drift $p_s=bx$ sets the orientation of the squeezed basis $\hat a=e^{i\arctan b}(\cosh r_s\,\hat c+\sinh r_s\,\hat c^\dagger)$. We form $\hat n$ in QuTiP 5.3.0~\cite{qutip} before truncation to $N_{\rm osc}$ states.

\subsection{Single-branch reference and the full master equation}
\label{subsec:sm_open_single}
\label{subsec:sm_open_full}

The reference $n_0$ excludes interbranch transitions. Its Hamiltonian in cavity units is $\hat n+\eta\varepsilon_0(\hat x)$. To resolve the nonlinear dependence on position, we evaluate $\varepsilon_0(\hat x)$ in the position eigenbasis of $2N_{\rm osc}$ oscillator states before projection onto $N_{\rm osc}$ states.
Across $j=\log_2(\eta/128)=0,1,2,3$ ($\eta=128,256,512,1024$), we choose $(N_{\mathrm{osc}},r_s)=(60+4j,0.545+0.065j)$ at $C_4$, $(72+6j,0.845+0.09j)$ at $C_6$, and $(92+10j,0.965+0.09j)$ at $C_8$.
Relative changes in $n_0$ compared with $(N_{\mathrm{osc}}-16,r_s-0.025)$ stay below $1.24\times 10^{-9}$ at all twelve parameter sets.
The eigenvalues in Eq.~\eqref{eq:sm_hmat} give $\Phi_{j,b}$ and the displaced minima in Sec.~\ref{subsec:sm_loss_minima}.

A jump reverses parity on both sides of the density matrix. The two diagonal parity blocks therefore exchange weight while retaining coherences within each block. For Eq.~\eqref{eq:sm_master} we fix one diagonal entry to remove the normalization freedom, solve by sparse LU factorization or shifted Arnoldi iteration for the rate scan, then symmetrize and normalize to unit trace. The basis parameters $(N_{\rm osc},r_s)$ are listed below. The exception at $C_8$, $\eta=256$, $\kr/\wc=0.05$ uses $(500,0)$.
\begin{center}
\begin{tabular}{ccccc}\toprule
$\eta$ &128&256&512&1024\\\midrule
$C_4$&$(80,0)$&$(100,0)$&$(128,0)$&$(88,0.48)$\\
$C_6$&$(132,0)$&$(176,0)$&$(244,0)$&$(148,0.80)$\\
$C_8$&$(252,0)$&$(480,0)$&$(204,0.90)$&$(184,1.05)$\\\bottomrule
\end{tabular}
\end{center}

At each critical point we compare $n_0$ with $n_{\rm ss}$ at the indicated $\kr/\wc$. The slope uses all four frequency ratios in Eq.~\eqref{fit}. Parentheses give one residual standard error.
\begin{center}
\begin{tabular}{clrrrrc}\toprule
Point & Signal & 128 & 256 & 512 & 1024 & Slope\\\midrule
$C_4$ & $n_0$ & 3.42568 & 4.95337 & 7.11791 & 10.18201 & 0.52377(246)\\
 & $n_{\rm ss}\ (0)$ & 0.96223 & 1.33228 & 1.86523 & 2.62557 & 0.48300(381)\\
 & $n_{\rm ss}\ (0.05)$ & 3.34090 & 4.87288 & 7.04165 & 10.10936 & 0.53233(362)\\\midrule
$C_6$ & $n_0$ & 9.79230 & 15.54535 & 24.63328 & 38.99950 & 0.66453(63)\\
 & $n_{\rm ss}\ (0)$ & 16.95413 & 32.30616 & 61.92125 & 118.96293 & 0.93710(191)\\
 & $n_{\rm ss}\ (0.05)$ & 10.33515 & 16.31137 & 25.67770 & 40.35451 & 0.65501(97)\\\midrule
$C_8$ & $n_0$ & 23.94465 & 39.81933 & 66.25999 & 110.36566 & 0.73482(37)\\
 & $n_{\rm ss}\ (0)$ & 40.46900 & 76.04428 & 136.20975 & 253.01709 & 0.87740(899)\\
 & $n_{\rm ss}\ (0.05)$ & 24.79964 & 40.95251 & 67.58600 & 111.67356 & 0.72355(23)\\
\bottomrule
\end{tabular}
\end{center}

At $C_8$, $n_{\rm ss}/n_0$ increases with $\eta$ for $\kr=0$ but decreases toward one for $\kr/\wc=0.05$. Without collective decay the displaced packets make the slope particularly sensitive to truncation. At $\eta=256$, $174$ squeezed states ($r_s=0.72$) give $74.308$ photons versus $76.04428$ for $480$ bare states. With $(312,0)$, $(464,0)$, $(256,0.62)$ and $(288,0.77)$ the four-point slope changes from $0.87740$ to $0.89113$. The change exceeds the regression error $0.00899$.

\begin{figure}[htbp]
\centering
\includegraphics[width=0.88\linewidth]{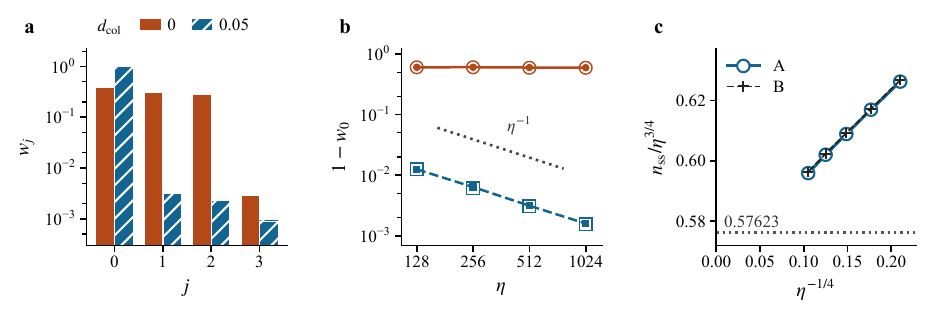}
\caption{Dissipative confinement at $C_8$ ($b=1/2$, $\gamma=\gamma_b$). (a) Branch populations at $\eta=256$ for $d_{\rm col}=0$ (orange) and $0.05$ (blue). (b) Total excited weight at the same rates. Filled symbols indicate the largest $N_{\rm osc}$ at each rate and frequency ratio. Open symbols show the other truncations. The dotted line illustrates the $\eta^{-1}$ dependence of the bound in Eq.~\eqref{eq:sm_contra} at $d_{\rm col}=0.05$, with arbitrary normalization. (c) Scaled photon number for sequences A and B at $d_{\rm col}=0.05$. The horizontal line marks the limit in Eq.~\eqref{eq:sm_Wlimit}.}
\label{fig:smrates}
\end{figure}

Photon counts alone are less sensitive to a small excited population. At each position node we diagonalize $\hat D+x\hat F$ and project $\hat\rho_{\rm ss}$ onto its eigenvectors. Increasing the grid from $N_{\rm osc}+64$ to $N_{\rm osc}+128$ nodes changes each $w_j$ by less than $1.1\times10^{-14}$. Oscillator truncation has a larger effect. At $\eta=256$ and $d_{\rm col}=0.05$, changing $(500,0)$ to $(172,0.68)$ lowers $1-w_0$ by $4.11\%$ but $n_{\rm ss}$ by only $0.067\%$.
At $\eta=256$, $464$ bare states ($d_{\rm col}=0$) and $500$ bare states ($d_{\rm col}=0.05$) show collective decay reducing $w_1$ from $0.311505$ to $0.003211$, $w_2$ from $0.288099$ to $0.002266$, and $1-w_0$ from $0.602545$ to $0.006382$ [Fig.~\ref{fig:smrates}(a)]. Across $\eta=128$--$1024$ and all truncations in Fig.~\ref{fig:smrates}(b), $1-w_0$ remains in $0.589$--$0.603$ for $d_{\rm col}=0$, while at $d_{\rm col}=0.05$ it falls from $0.01251$ ($\eta=128$) to $0.003073$--$0.003146$ ($\eta=512$) and $0.001546$--$0.001598$ ($\eta=1024$).

The slope can change in opposite directions at different critical points. In the two-branch approximation $\bar n_0\simeq n_0$ gives $n_{\rm ss}/n_0\simeq1+w_1(\bar n_1/n_0-1)$. Depleting branch $1$ raises this ratio for $\bar n_1<n_0$ at $C_4$ and lowers it for $\bar n_1>n_0$ at $C_6,C_8$. At $C_8$ and $\eta=1024$, raising $\kr/\wc$ from $0$ to $0.05$ lowers the ratio from $2.293$ to $1.012$.
For $\eta=256,512,1024$ Eq.~\eqref{fit} has one residual degree of freedom. Equal log spacing gives the slope difference $[\log(n_{\rm ss}/n_0)|_{1024}-\log(n_{\rm ss}/n_0)|_{256}]/\log4$. Stronger depletion at the upper endpoint favors a maximum at $C_4$ and minima at $C_6,C_8$. The sampled extrema occur at $\kr/\wc=1.81\times10^{-4}$, $1.22\times10^{-3}$ and $5.90\times10^{-4}$, respectively. The shift vanishes when both ratios tend to one. The regression error excludes cutoff effects.

\subsection{Large Frequency Ratios at \texorpdfstring{$C_8$}{C8}}
\label{subsec:sm_open_large}

To check the $C_8$ exponent and coefficient in Eq.~\eqref{eq:sm_Wlimit} separately, we extend the full model at $d_{\rm col}=0.05$ to $\eta=8192$ in two squeezed bases A and B. The scalar reference ends at $\eta=1024$. The effective slope $\nu_{\rm eff}$ uses $\eta=256,512,1024$. The bases at $\eta=512$ differ from $(204,0.90)$ above, so each sequence uses its own adjacent values for $\nu_{\rm loc}(\eta)=\log_2[n_{\rm ss}(\eta)/n_{\rm ss}(\eta/2)]$.
\begin{center}
\begin{tabular}{rccc@{\hskip 1.5em}ccc}\toprule
&\multicolumn{3}{c}{Sequence A}&\multicolumn{3}{c}{Sequence B}\\
\cmidrule(lr){2-4}\cmidrule(lr){5-7}
$\eta$ & $(N_{\rm osc},r_s)$ & $n_{\rm ss}$ & $\nu_{\rm loc}$ & $(N_{\rm osc},r_s)$ & $n_{\rm ss}$ & $\nu_{\rm loc}$\\\midrule
512 & $(144,0.86)$ & 67.40349 & --- & $(168,0.80)$ & 67.45203 & ---\\
1024 & $(184,1.05)$ & 111.67356 & 0.72839 & $(208,0.99)$ & 111.73108 & 0.72810\\
2048 & $(222,1.24)$ & 185.36016 & 0.73104 & $(246,1.20)$ & 185.45510 & 0.73104\\
4096 & $(270,1.34)$ & 308.21980 & 0.73363 & $(304,1.29)$ & 308.41002 & 0.73378\\
8192 & $(324,1.50)$ & 513.11551 & 0.73532 & $(372,1.44)$ & 513.46418 & 0.73541\\
\bottomrule
\end{tabular}
\end{center}

At $\eta=1024$ and $d_{\rm col}=0.05$, bare cutoffs $560$ and $704$ give $109.01883$ and $110.25604$ photons, $2.38\%$ and $1.27\%$ below A. For $512\le\eta\le8192$ the two squeezed sequences agree within $0.073\%$ in $n_{\rm ss}$ and within $0.0003$ in local slope. The top four states carry less than $1.47\times10^{-5}$ probability.
Convergence is slow: across a packet of width $\ell_{\rm d}$ the $x^{10}$ term gives a relative correction of order $\ell_{\rm d}^2\propto\eta^{-1/4}$ [Eq.~\eqref{moments}], the horizontal scale in Fig.~\ref{fig:smrates}(c). At $\eta=8192$ the slopes $0.73532$ (A) and $0.73541$ (B) approach $3/4$ from below. The scaled photon numbers $n_{\rm ss}/\eta^{3/4}$ are $0.59590$ and $0.59630$, still above the limit $0.57623$.

\pdfbookmark[1]{Supplemental references}{supprefs}
\begingroup
\renewcommand{\refname}{Supplemental references}

\endgroup


\begingroup
\small
\begin{thebibliography}{99}
\setlength{\itemsep}{2pt plus 1pt}
\bibitem{griffiths1970} {{{R.~B.}\ {Griffiths}},\ }{{Thermodynamics near the two-fluid critical mixing point in ${}^{3}${He}--${}^{4}${He}},\ }\href{https://doi.org/10.1103/PhysRevLett.24.715}{{{Phys. Rev. Lett.}\ }\textbf{{24}},\ {715} ({1970})}.

\bibitem{kovacs2022} {{{I.~A.}\ {Kov{\'a}cs}},\ }{{Quantum multicritical point in the two- and three-dimensional random transverse-field {Ising} model},\ }\href{https://doi.org/10.1103/PhysRevResearch.4.013072}{{{Phys. Rev. Research}\ }\textbf{{4}},\ {013072} ({2022})}.

\bibitem{chang1974} {{{T.~S.}\ {Chang}}, {{G.~F.}\ {Tuthill}},\ and\ {{H.~E.}\ {Stanley}},\ }{{Re\-normalization-group calculations of exponents for critical points of higher order},\ }\href{https://doi.org/10.1103/PhysRevB.9.4882}{{{Phys. Rev. B}\ }\textbf{{9}},\ {4882} ({1974})}.

\bibitem{krinsky1975} {{{S.}~{Krinsky}}\ and\ {{D.}~{Mukamel}},\ }{{Spin-$3/2$ {Ising} model for tricritical points in ternary fluid mixtures},\ }\href{https://doi.org/10.1103/PhysRevB.11.399}{{{Phys. Rev. B}\ }\textbf{{11}},\ {399} ({1975})}.

\bibitem{zhu2020} {{{H.-J.}\ {Zhu}}, {{K.}~{Xu}}, {{G.-F.}\ {Zhang}},\ and\ {{W.-M.}\ {Liu}},\ }{{Finite-component multicriticality at the superradiant quantum phase transition},\ }\href{https://doi.org/10.1103/PhysRevLett.125.050402}{{{Phys. Rev. Lett.}\ }\textbf{{125}},\ {050402} ({2020})}.

\bibitem{xu2021} {{{Y.}~{Xu}}, {{D.}~{Fallas~Padilla}},\ and\ {{H.}~{Pu}},\ }{{Multicriticality and quantum fluctuation in a generalized {Dicke} model},\ }\href{https://doi.org/10.1103/PhysRevA.104.043708}{{{Phys. Rev. A}\ }\textbf{{104}},\ {043708} ({2021})}.

\bibitem{prasad2019} {{{V.~V.}\ {Prasad}}, {{A.}~{Campa}}, {{D.}~{Mukamel}},\ and\ {{S.}~{Ruffo}},\ }{{Ensemble inequivalence in the {Blume-Emery-Griffiths} model near a fourth-order critical point},\ }\href{https://doi.org/10.1103/PhysRevE.100.052135}{{{Phys. Rev. E}\ }\textbf{{100}},\ {052135} ({2019})}, Erratum, \href{https://doi.org/10.1103/PhysRevE.104.039901}{{{Phys. Rev. E}\ }\textbf{{104}},\ {039901} ({2021})}.

\bibitem{riedel1972} {{{E.~K.}\ {Riedel}}\ and\ {{F.~J.}\ {Wegner}},\ }{{Tricritical exponents and scaling fields},\ }\href{https://doi.org/10.1103/PhysRevLett.29.349}{{{Phys. Rev. Lett.}\ }\textbf{{29}},\ {349} ({1972})}.

\bibitem{mondal2025} {{{S.}~{Mondal}}, {{A.}~{Sahoo}}, {{U.}~{Sen}},\ and\ {{D.}~{Rakshit}},\ }{{Multicritical quantum sensors driven by symmetry breaking},\ }\href{https://doi.org/10.1103/18jh-9zc4}{{{Phys. Rev. B}\ }\textbf{{112}},\ {235165} ({2025})}.

\bibitem{kim2002} {{{D.}~{Kim}}, {{B.}~{Revaz}}, {{B.~L.}\ {Zink}}, {{F.}~{Hellman}}, {{J.~J.}\ {Rhyne}},\ and\ {{J.~F.}\ {Mitchell}},\ }{{Tricritical point and the doping dependence of the order of the ferromagnetic phase transition of {La$_{1-x}$Ca$_x$MnO$_3$}},\ }\href{https://doi.org/10.1103/PhysRevLett.89.227202}{{{Phys. Rev. Lett.}\ }\textbf{{89}},\ {227202} ({2002})}.

\bibitem{tokunaga2015} {{{Y.}~{Tokunaga}}, {{D.}~{Aoki}}, {{H.}~{Mayaffre}}, {{S.}~{Kr{\"a}mer}}, {{M.-H.}\ {Julien}}, {{C.}~{Berthier}}, {{M.}~{Horvati{\'c}}}, {{H.}~{Sakai}}, {{S.}~{Kambe}},\ and\ {{S.}~{Araki}},\ }{{Reentrant superconductivity driven by quantum tricritical fluctuations in {URhGe}: Evidence from {${}^{59}$Co} {NMR} in {URh$_{0.9}$Co$_{0.1}$Ge}},\ }\href{https://doi.org/10.1103/PhysRevLett.114.216401}{{{Phys. Rev. Lett.}\ }\textbf{{114}},\ {216401} ({2015})}.

\bibitem{friedemann2018} {{{S.}~{Friedemann}}, {{W.~J.}\ {Duncan}}, {{M.}~{Hirschberger}}, {{T.~W.}\ {Bauer}}, {{R.}~{K{\"u}chler}}, {{A.}~{Neubauer}}, {{M.}~{Brando}}, {{C.}~{Pfleiderer}},\ and\ {{F.~M.}\ {Grosche}},\ }{{Quantum tricritical points in {NbFe$_2$}},\ }\href{https://doi.org/10.1038/nphys4242}{{{Nat. Phys.}\ }\textbf{{14}},\ {62} ({2018})}.

\bibitem{wu2024} {{{Z.}~{Wu}}, {{C.}~{Hu}}, {{T.}~{Wang}}, {{Y.}~{Chen}}, {{Y.}~{Li}}, {{L.}~{Zhao}}, {{X.-Y.}\ {L\"u}},\ and\ {{X.}~{Peng}},\ }{{Experimental quantum simulation of multicriticality in closed and open {Rabi} model},\ }\href{https://doi.org/10.1103/PhysRevLett.133.173602}{{{Phys. Rev. Lett.}\ }\textbf{{133}},\ {173602} ({2024})}.

\bibitem{sun2026spectra} {{{X.}~{Sun}}, {{Y.}~{Le}}, {{S.}~{Naus}}, {{R.~B.-S.}\ {Tsai}}, {{L.~R.~B.}\ {Picard}}, {{S.}~{Murciano}}, {{M.}~{Knap}}, {{J.}~{Alicea}},\ and\ {{M.}~{Endres}},\ }{{Observation of conformal field theory spectra in a quantum simulator},\ }\href{https://doi.org/10.1038/s41586-026-10904-x}{{{Nature}\ }\textbf{{657}},\ {98} ({2026})}.

\bibitem{braak2011} {{{D.}~{Braak}},\ }{{Integrability of the {Rabi} model},\ }\href{https://doi.org/10.1103/PhysRevLett.107.100401}{{{Phys. Rev. Lett.}\ }\textbf{{107}},\ {100401} ({2011})}.

\bibitem{niemczyk2010} {{{T.}~{Niemczyk}}, {{F.}~{Deppe}}, {{H.}~{Huebl}}, {{E.~P.}\ {Menzel}}, {{F.}~{Hocke}}, {{M.~J.}\ {Schwarz}}, {{J.~J.}\ {Garc\'ia-Ripoll}}, {{D.}~{Zueco}}, {{T.}~{H\"ummer}}, {{E.}~{Solano}}, {{A.}~{Marx}},\ and\ {{R.}~{Gross}},\ }{{Circuit quantum electrodynamics in the ultrastrong-coupling regime},\ }\href{https://doi.org/10.1038/nphys1730}{{{Nat. Phys.}\ }\textbf{{6}},\ {772} ({2010})}.

\bibitem{forndiaz2010} {{{P.}~{Forn-D{\'i}az}}, {{J.}~{Lisenfeld}}, {{D.}~{Marcos}}, {{J.~J.}\ {Garc{\'i}a-Ripoll}}, {{E.}~{Solano}}, {{C.~J. P.~M.}\ {Harmans}},\ and\ {{J.~E.}\ {Mooij}},\ }{{Observation of the {Bloch-Siegert} shift in a qubit-oscillator system in the ultrastrong coupling regime},\ }\href{https://doi.org/10.1103/PhysRevLett.105.237001}{{{Phys. Rev. Lett.}\ }\textbf{{105}},\ {237001} ({2010})}.

\bibitem{yoshihara2017} {{{F.}~{Yoshihara}}, {{T.}~{Fuse}}, {{S.}~{Ashhab}}, {{K.}~{Kakuyanagi}}, {{S.}~{Saito}},\ and\ {{K.}~{Semba}},\ }{{Superconducting qubit--oscillator circuit beyond the ultrastrong-coupling regime},\ }\href{https://doi.org/10.1038/nphys3906}{{{Nat. Phys.}\ }\textbf{{13}},\ {44} ({2017})}.

\bibitem{langford2017} {{{N.~K.}\ {Langford}}, {{R.}~{Sagastizabal}}, {{M.}~{Kounalakis}}, {{C.}~{Dickel}}, {{A.}~{Bruno}}, {{F.}~{Luthi}}, {{D.~J.}\ {Thoen}}, {{A.}~{Endo}},\ and\ {{L.}~{DiCarlo}},\ }{{Experimentally simulating the dynamics of quantum light and matter at deep-strong coupling},\ }\href{https://doi.org/10.1038/s41467-017-01061-x}{{{Nat. Commun.}\ }\textbf{{8}},\ {1715} ({2017})}.

\bibitem{zheng2023cats} {{{R.-H.}\ {Zheng}}, {{W.}~{Ning}}, {{Y.-H.}\ {Chen}}, {{J.-H.}\ {L{\"u}}}, {{L.-T.}\ {Shen}}, {{K.}~{Xu}}, {{Y.-R.}\ {Zhang}}, {{D.}~{Xu}}, {{H.}~{Li}}, {{Y.}~{Xia}}, {{F.}~{Wu}}, {{Z.-B.}\ {Yang}}, {{A.}~{Miranowicz}}, {{N.}~{Lambert}}, {{D.}~{Zheng}}, {{H.}~{Fan}}, {{F.}~{Nori}},\ and\ {{S.-B.}\ {Zheng}},\ }{{Observation of a superradiant phase transition with emergent cat states},\ }\href{https://doi.org/10.1103/PhysRevLett.131.113601}{{{Phys. Rev. Lett.}\ }\textbf{{131}},\ {113601} ({2023})}.

\bibitem{bakemeier2012} {{{L.}~{Bakemeier}}, {{A.}~{Alvermann}},\ and\ {{H.}~{Fehske}},\ }{{Quantum phase transition in the {Dicke} model with critical and noncritical entanglement},\ }\href{https://doi.org/10.1103/PhysRevA.85.043821}{{{Phys. Rev. A}\ }\textbf{{85}},\ {043821} ({2012})}.

\bibitem{hwang2015} {{{M.-J.}\ {Hwang}}, {{R.}~{Puebla}},\ and\ {{M.~B.}\ {Plenio}},\ }{{Quantum phase transition and universal dynamics in the {Rabi} model},\ }\href{https://doi.org/10.1103/PhysRevLett.115.180404}{{{Phys. Rev. Lett.}\ }\textbf{{115}},\ {180404} ({2015})}.

\bibitem{hwang2016} {{{M.-J.}\ {Hwang}}\ and\ {{M.~B.}\ {Plenio}},\ }{{Quantum phase transition in the finite {Jaynes-Cummings} lattice systems},\ }\href{https://doi.org/10.1103/PhysRevLett.117.123602}{{{Phys. Rev. Lett.}\ }\textbf{{117}},\ {123602} ({2016})}.

\bibitem{felicetti2020} {{{S.}~{Felicetti}}\ and\ {{A.}~{Le~Boit{\'e}}},\ }{{Universal spectral features of ultrastrongly coupled systems},\ }\href{https://doi.org/10.1103/PhysRevLett.124.040404}{{{Phys. Rev. Lett.}\ }\textbf{{124}},\ {040404} ({2020})}.

\bibitem{zhang2021} {{{Y.-Y.}\ {Zhang}}, {{Z.-X.}\ {Hu}}, {{L.}~{Fu}}, {{H.-G.}\ {Luo}}, {{H.}~{Pu}},\ and\ {{X.-F.}\ {Zhang}},\ }{{Quantum phases in a quantum {Rabi} triangle},\ }\href{https://doi.org/10.1103/PhysRevLett.127.063602}{{{Phys. Rev. Lett.}\ }\textbf{{127}},\ {063602} ({2021})}.

\bibitem{liu2017} {{{M.}~{Liu}}, {{S.}~{Chesi}}, {{Z.-J.}\ {Ying}}, {{X.}~{Chen}}, {{H.-G.}\ {Luo}},\ and\ {{H.-Q.}\ {Lin}},\ }{{Universal scaling and critical exponents of the anisotropic quantum {Rabi} model},\ }\href{https://doi.org/10.1103/PhysRevLett.119.220601}{{{Phys. Rev. Lett.}\ }\textbf{{119}},\ {220601} ({2017})}.

\bibitem{chen2020squeezed} {{{X.-Y.}\ {Chen}}, {{Y.-Y.}\ {Zhang}}, {{L.}~{Fu}},\ and\ {{H.}~{Zheng}},\ }{{Generalized coherent-squeezed-state expansion for the super-radiant phase transition},\ }\href{https://doi.org/10.1103/PhysRevA.101.033827}{{{Phys. Rev. A}\ }\textbf{{101}},\ {033827} ({2020})}.

\bibitem{lv2018} {{{D.}~{Lv}}, {{S.}~{An}}, {{Z.}~{Liu}}, {{J.-N.}\ {Zhang}}, {{J.~S.}\ {Pedernales}}, {{L.}~{Lamata}}, {{E.}~{Solano}},\ and\ {{K.}~{Kim}},\ }{{Quantum simulation of the quantum {Rabi} model in a trapped ion},\ }\href{https://doi.org/10.1103/PhysRevX.8.021027}{{{Phys. Rev. X}\ }\textbf{{8}},\ {021027} ({2018})}.

\bibitem{cai2021} {{{M.-L.}\ {Cai}}, {{Z.-D.}\ {Liu}}, {{W.-D.}\ {Zhao}}, {{Y.-K.}\ {Wu}}, {{Q.-X.}\ {Mei}}, {{Y.}~{Jiang}}, {{L.}~{He}}, {{X.}~{Zhang}}, {{Z.-C.}\ {Zhou}},\ and\ {{L.-M.}\ {Duan}},\ }{{Observation of a quantum phase transition in the quantum {Rabi} model with a single trapped ion},\ }\href{https://doi.org/10.1038/s41467-021-21425-8}{{{Nat. Commun.}\ }\textbf{{12}},\ {1126} ({2021})}.

\bibitem{chen2021nmr} {{{X.}~{Chen}}, {{Z.}~{Wu}}, {{M.}~{Jiang}}, {{X.-Y.}\ {L{\"u}}}, {{X.}~{Peng}},\ and\ {{J.}~{Du}},\ }{{Experimental quantum simulation of superradiant phase transition beyond no-go theorem via antisqueezing},\ }\href{https://doi.org/10.1038/s41467-021-26573-5}{{{Nat. Commun.}\ }\textbf{{12}},\ {6281} ({2021})}.

\bibitem{lu2024} {{{Y.-Q.}\ {Lu}}\ and\ {{Y.-Y.}\ {Zhang}},\ }{{Quantum tricriticality in a generalized quantum {Rabi} system},\ }\href{https://doi.org/10.1088/1367-2630/ad503c}{{{New J. Phys.}\ }\textbf{{26}},\ {063010} ({2024})}.

\bibitem{xu2019} {{{Y.}~{Xu}}\ and\ {{H.}~{Pu}},\ }{{Emergent universality in a quantum tricritical {Dicke} model},\ }\href{https://doi.org/10.1103/PhysRevLett.122.193201}{{{Phys. Rev. Lett.}\ }\textbf{{122}},\ {193201} ({2019})}.

\bibitem{wang2025} {{{Y.-Z.}\ {Wang}}, {{T.}~{Ye}},\ and\ {{Q.-H.}\ {Chen}},\ }{{Quantum tricritical point induced by staggered qubit biases in a two-qubit quantum {Rabi} model},\ }\href{https://doi.org/10.1088/1572-9494/ade761}{{{Commun. Theor. Phys.}\ }\textbf{{77}},\ {125702} ({2025})}.

\bibitem{ying2021} {{{Z.-J.}\ {Ying}},\ }{{Symmetry-breaking patterns, tricriticalities, and quadruple points in the quantum {Rabi} model with bias and nonlinear interaction},\ }\href{https://doi.org/10.1103/PhysRevA.103.063701}{{{Phys. Rev. A}\ }\textbf{{103}},\ {063701} ({2021})}.

\bibitem{kirton2017} {{{P.}~{Kirton}}\ and\ {{J.}~{Keeling}},\ }{{Suppressing and restoring the {Dicke} superradiance transition by dephasing and decay},\ }\href{https://doi.org/10.1103/PhysRevLett.118.123602}{{{Phys. Rev. Lett.}\ }\textbf{{118}},\ {123602} ({2017})}.

\bibitem{fallaspadilla2023} {{{D.}~{{Fallas Padilla}}}\ and\ {{H.}~{Pu}},\ }{{Tricritical {Dicke} model with and without dissipation},\ }\href{https://doi.org/10.1103/PhysRevA.108.033706}{{{Phys. Rev. A}\ }\textbf{{108}},\ {033706} ({2023})}.

\bibitem{nagy2011} {{{D.}~{Nagy}}, {{G.}~{Szirmai}},\ and\ {{P.}~{Domokos}},\ }{{Critical exponent of a quantum-noise-driven phase transition: The open-system {Dicke} model},\ }\href{https://doi.org/10.1103/PhysRevA.84.043637}{{{Phys. Rev. A}\ }\textbf{{84}},\ {043637} ({2011})}.

\bibitem{hwang2018} {{{M.-J.}\ {Hwang}}, {{P.}~{Rabl}},\ and\ {{M.~B.}\ {Plenio}},\ }{{Dissipative phase transition in the open quantum {Rabi} model},\ }\href{https://doi.org/10.1103/PhysRevA.97.013825}{{{Phys. Rev. A}\ }\textbf{{97}},\ {013825} ({2018})}.

\bibitem{soriente2018} {{{M.}~{Soriente}}, {{T.}~{Donner}}, {{R.}~{Chitra}},\ and\ {{O.}~{Zilberberg}},\ }{{Dissipation-induced anomalous multicritical phenomena},\ }\href{https://doi.org/10.1103/PhysRevLett.120.183603}{{{Phys. Rev. Lett.}\ }\textbf{{120}},\ {183603} ({2018})}.

\bibitem{li2024spin} {{{J.}~{Li}}, {{R.}~{Fazio}}, {{Y.}~{Wang}},\ and\ {{S.}~{Chesi}},\ }{{Spin fluctuations in the dissipative phase transitions of the quantum {Rabi} model},\ }\href{https://doi.org/10.1103/PhysRevResearch.6.043250}{{{Phys. Rev. Research}\ }\textbf{{6}},\ {043250} ({2024})}.

\bibitem{dicke1954} {{{R.~H.}\ {Dicke}},\ }{{Coherence in spontaneous radiation processes},\ }\href{https://doi.org/10.1103/PhysRev.93.99}{{{Phys. Rev.}\ }\textbf{{93}},\ {99} ({1954})}.

\bibitem{SM} See the \hyperref[sec:sm_model]{Supplemental Material} for the \hyperref[sec:sm_model]{symmetric-sector reduction}, the minimality proof, \hyperref[subsec:sm_boundaries]{phase boundaries}, the \hyperref[subsec:sm_gen_factor]{generalized square factorization}, \hyperref[sec:sm_scaling]{finite-frequency scaling and fits}, the \hyperref[subsec:sm_Wproof]{four-branch proof of dissipative confinement}, and \hyperref[sec:sm_open_num]{numerical checks}.
\end{thebibliography}
\endgroup


\small
\begin{thebibliography}{S99}
\setlength{\itemsep}{2pt plus 1pt}
\bibitem[S1]{zhu} H.-J. Zhu \textit{et al.}, \href{https://doi.org/10.1103/PhysRevLett.125.050402}{Phys. Rev. Lett. \textbf{125}, 050402 (2020)}.
\bibitem[S2]{malhado} J. P. Malhado, M. J. Bearpark, and J. T. Hynes, \href{https://doi.org/10.3389/fchem.2014.00097}{Front. Chem. \textbf{2}, 97 (2014)}.
\bibitem[S3]{su} Z. Su \textit{et al.}, \href{https://doi.org/10.1103/7hln-mngg}{Phys. Rev. E \textbf{113}, 054121 (2026)}.
\bibitem[S4]{hpp} M.-J. Hwang, R. Puebla, and M. B. Plenio, \href{https://doi.org/10.1103/PhysRevLett.115.180404}{Phys. Rev. Lett. \textbf{115}, 180404 (2015)}.
\bibitem[S5]{liu} M. Liu \textit{et al.}, \href{https://doi.org/10.1103/PhysRevLett.119.220601}{Phys. Rev. Lett. \textbf{119}, 220601 (2017)}.
\bibitem[S6]{garg} A. Garg, \href{https://doi.org/10.1119/1.19458}{Am. J. Phys. \textbf{68}, 430 (2000)}.
\bibitem[S7]{lindblad} G. Lindblad, \href{https://doi.org/10.1007/BF01608499}{Commun. Math. Phys. \textbf{48}, 119 (1976)}.
\bibitem[S8]{bocquet} L. Bocquet, \href{https://doi.org/10.1119/1.18507}{Am. J. Phys. \textbf{65}, 140 (1997)}.
\bibitem[S9]{hwang} M.-J. Hwang, P. Rabl, and M. B. Plenio, \href{https://doi.org/10.1103/PhysRevA.97.013825}{Phys. Rev. A \textbf{97}, 013825 (2018)}, \href{https://arxiv.org/abs/1708.08175}{arXiv:1708.08175}, Eqs.~(1) and (57).
\bibitem[S10]{li} J. Li \textit{et al.}, \href{https://doi.org/10.1103/PhysRevResearch.6.043250}{Phys. Rev. Research \textbf{6}, 043250 (2024)}.
\bibitem[S11]{qutip} N. Lambert \textit{et al.}, \href{https://doi.org/10.1016/j.physrep.2025.10.001}{Phys. Rep. \textbf{1153}, 1 (2026)}.
\end{thebibliography}
\end{document}